\pdfoutput=1
\documentclass[aps,pra,reprint,superscriptaddress,amsmath,amssymb,floatfix]{revtex4-2}
\usepackage{graphicx}
\graphicspath{{figures/}}
\usepackage{bm}
\usepackage{booktabs}
\usepackage{amsthm}
\usepackage{xcolor}
\usepackage[colorlinks=true,linkcolor=blue,citecolor=blue,urlcolor=blue]{hyperref}
\usepackage{orcidlink}
\newcommand{\ee}{\mathrm{e}}
\newcommand{\ii}{\mathrm{i}}
\newcommand{\dd}{\mathrm{d}}
\newtheoremstyle{runin}{\topsep}{\topsep}{\normalfont}{}{\itshape}{.}{0.5em}{}
\theoremstyle{runin}
\newtheorem{lemma}{Lemma}
\newtheorem{proposition}{Proposition}
\newcommand{\nTJFF}{1.23}%
\newcommand{\nTJFHmin}{14.05}%
\newcommand{\nTLinewidth}{1.121}%
\newcommand{\nTRecordT}{1.703}%
\newcommand{\nTTarget}{0.0578}%
\newcommand{\nTBlockMax}{1{,}488}%
\newcommand{\nTRefShift}{\ensuremath{2.28\times10^{-5}}}%
\newcommand{\nTRho}{0.9006}%
\newcommand{\nNOneExact}{0.6486}%
\newcommand{\nNOneTrotter}{0.6496}%
\newcommand{\nNOnePlainEight}{0.6508}%
\newcommand{\nNFirstTen}{0.727}%
\newcommand{\nNFFonly}{0.587}%
\newcommand{\nNHHonly}{0.322}%
\newcommand{\nNBoth}{0.0040}%
\newcommand{\nNRecord}{0.0221}%
\newcommand{\nNRecordLines}{68}%
\newcommand{\nNRecordPairs}{28}%
\newcommand{\nNRecordCZmin}{407}%
\newcommand{\nNRecordCZmax}{493}%
\newcommand{\nNRecordCZmean}{456.22}%
\newcommand{\nNPlainThreeCode}{0.4979}%
\newcommand{\nNPlainThreeBest}{0.3997}%
\newcommand{\nNBestStored}{0.2573}%
\newcommand{\nNBestStoredCZ}{1{,}403}%
\newcommand{\nNTenRecord}{0.0206}%
\newcommand{\nNTenE}{0.0156}%
\newcommand{\nNTenJoined}{0.0070}%
\newcommand{\nNLabelRms}{0.0002}%
\newcommand{\nNLabelMax}{0.0015}%
\newcommand{\nNExactRemovalWeak}{0.004}%
\newcommand{\nNExactRemovalMethylLow}{0.010}%
\newcommand{\nNExactRemovalMethylHigh}{0.034}%
\newcommand{\nNSpinsNonDiag}{8}%
\newcommand{\nRDate}{1 December 2026}%
\newcommand{\nRQubits}{108, 109, 110, 118, 119, 126, 127, 128, 129, 130, 131, 132, 133, 137, 138, 151}%
\newcommand{\nRQubitShared}{13}%
\newcommand{\nRCZMin}{415}%
\newcommand{\nRCZMax}{477}%
\newcommand{\nRCZMean}{444.6}%
\newcommand{\nRDurMin}{28.4}%
\newcommand{\nRDurMax}{36.4}%
\newcommand{\nRDelay}{20}%
\newcommand{\nRExecPass}{2{,}538{,}000}%
\newcommand{\nRExecAll}{10{,}152{,}000}%
\newcommand{\nRChargePass}{176.12}%
\newcommand{\nRChargeAll}{704.50}%
\newcommand{\nRErrFour}{0.2083}%
\newcommand{\nRErrFourSE}{0.0046}%
\newcommand{\nRErrPassOne}{0.2544}%
\newcommand{\nRErrPassTwo}{0.2375}%
\newcommand{\nRErrPassThree}{0.2350}%
\newcommand{\nRErrPassFour}{0.2335}%
\newcommand{\nRErrNoFitOne}{0.455}%
\newcommand{\nRErrNoFitOneSpread}{0.009}%
\newcommand{\nRErrNoFitOneShots}{0.003}%
\newcommand{\nRErrNoFitPrior}{0.2156}%
\newcommand{\nRErrNoFitPriorShots}{0.0043}%
\newcommand{\nRErrNoFitPriorSpread}{0.0050}%
\newcommand{\nRErrNoFitOnePassOne}{0.4647}%
\newcommand{\nRErrNoFitOnePassTwo}{0.4420}%
\newcommand{\nRErrNoFitOnePassThree}{0.4823}%
\newcommand{\nRErrNoFitOnePassFour}{0.4506}%
\newcommand{\nRErrNoFitPriorPassOne}{0.2574}%
\newcommand{\nRErrNoFitPriorPassTwo}{0.2375}%
\newcommand{\nRErrNoFitPriorPassThree}{0.2520}%
\newcommand{\nRErrNoFitPriorPassFour}{0.2378}%
\newcommand{\nRErrFloor}{0.197}%
\newcommand{\nRErrSixteen}{0.200}%
\newcommand{\nRKeptFiveSE}{0.0040}%
\newcommand{\nRKeptFiveSpread}{0.014}%
\newcommand{\nRKeptPredicted}{0.574}%
\newcommand{\nRLines}{9}%
\newcommand{\nRLinesPass}{7}%
\newcommand{\nRPassFactor}{1.070}%
\newcommand{\nRSplitNeeded}{380}%
\newcommand{\nRSplitPassSecond}{343}%
\newcommand{\nRFactor}{1.8575}%
\newcommand{\nMErr}{0.1669}%
\newcommand{\nMErrNoNoise}{0.164}%
\newcommand{\nMErrNoFitOne}{0.372}%
\newcommand{\nMErrNoFitPrior}{0.184}%
\newcommand{\nMErrNoFitOneSE}{0.006}%
\newcommand{\nMErrNoFitPriorSE}{0.009}%
\newcommand{\nMDevDist}{0.1065}%
\newcommand{\nMDevDistSE}{0.0060}%
\newcommand{\nMCosine}{0.87}%
\newcommand{\nMVar}{0.78}%
\newcommand{\nMVarFirst}{0.40}%
\newcommand{\nMCorr}{0.79}%
\newcommand{\nMSpinCorrModel}{0.85}%
\newcommand{\nMSpinCorrDevice}{0.26}%
\newcommand{\nMPoints}{86}%
\newcommand{\nMLevelRatio}{0.84}%
\newcommand{\nMShareCZ}{0.52}%
\newcommand{\nMPlaceMax}{6}%
\newcommand{\nMQubitMax}{18}%
\newcommand{\nTSincBound}{1.22}%
\newcommand{\nTSincAt}{0.715}%
\newcommand{\nLKeptHighTwoFiftyExact}{196.7}%
\newcommand{\nLKeptHighTwoFiftyTrotPaper}{90.0}%
\newcommand{\nLKeptHighFiveHundredExact}{356.7}%
\newcommand{\nLKeptHighFiveHundredTrotPaper}{96.7}%
\newcommand{\nLKeptHighThousandExact}{716.7}%
\newcommand{\nLKeptHighThousandTrotPaper}{196.7}%
\newcommand{\nLKeptHighTwoThousandExact}{930.0}%
\newcommand{\nLKeptHighTwoThousandTrotPaper}{356.7}%
\newcommand{\nLKeptTwoTwoFiftyExact}{233.3}%
\newcommand{\nLKeptTwoTwoFiftyTrotPaper}{90.0}%
\newcommand{\nLKeptTwoFiveHundredExact}{390.0}%
\newcommand{\nLKeptTwoFiveHundredTrotPaper}{180.0}%
\newcommand{\nLKeptTwoThousandExact}{603.3}%
\newcommand{\nLKeptTwoThousandTrotPaper}{213.3}%
\newcommand{\nLKeptTwoTwoThousandExact}{1013.3}%
\newcommand{\nLKeptTwoTwoThousandTrotPaper}{300.0}%
\newcommand{\nLKeptOneTwoFiftyExact}{213.3}%
\newcommand{\nLKeptOneTwoFiftyTrotPaper}{106.7}%
\newcommand{\nLKeptOneFiveHundredExact}{426.7}%
\newcommand{\nLKeptOneFiveHundredTrotPaper}{116.7}%
\newcommand{\nLKeptOneThousandExact}{716.7}%
\newcommand{\nLKeptOneThousandTrotPaper}{330.0}%
\newcommand{\nLKeptOneTwoThousandExact}{930.0}%
\newcommand{\nLKeptOneTwoThousandTrotPaper}{603.3}%
\newcommand{\nLRatioMin}{1.5}%
\newcommand{\nLRatioMax}{3.6}%
\newcommand{\nLRatioMinCell}{1.54}%
\newcommand{\nLRatioMaxCell}{3.64}%
\newcommand{\nLRatioMinCellBudget}{2{,}000}%
\newcommand{\nLRatioMaxCellBudget}{1{,}000}%
\newcommand{\nLRatioMinCellField}{1}%
\newcommand{\nLRatioMaxCellField}{11.75}%
\newcommand{\nLRatioPaperDesignMin}{1.54}%
\newcommand{\nLRatioPaperDesignMax}{3.69}%
\newcommand{\nLLeadMin}{5}%
\newcommand{\nLSecondOrderLead}{0}%
\newcommand{\nLStepsExact}{3}%
\newcommand{\nLStepsTrotBest}{8}%
\newcommand{\nLZZExact}{246}%
\newcommand{\nLZZTrotBest}{656}%
\newcommand{\nLRotRatio}{2.7}%
\newcommand{\nLNearTarget}{51}%
\newcommand{\nLNearTargetOf}{180}%
\newcommand{\nLSingleSeed}{1.007}%
\newcommand{\nLLabelRatioHigh}{0.069}%
\newcommand{\nLLabelRatioTwo}{2.37}%
\newcommand{\nLLabelRatioQuarter}{33.5}%
\newcommand{\nLLowFieldFactor}{36}%
\newcommand{\nLBudgetCZMin}{498}%
\newcommand{\nLBudgetCZMax}{4{,}319}%
\newcommand{\nNLinesExact}{13}%
\newcommand{\nNSplitExact}{2}%
\newcommand{\nNLinesOneExact}{4}%
\newcommand{\nNSplitOneExact}{0}%
\newcommand{\nNLinesOneTrotter}{4}%
\newcommand{\nNSplitOneTrotter}{0}%
\newcommand{\nNLinesPlainThreeBest}{2}%
\newcommand{\nNSplitPlainThreeBest}{0}%
\newcommand{\nNLinesRecord}{13}%
\newcommand{\nNSplitRecord}{2}%
\newcommand{\nNPlainThreeBuiltCZMin}{410}%
\newcommand{\nRKeptBand}{0.456--0.684}%
\newcommand{\nRSplitPass}{1}%
\newcommand{\nNOneStepTrace}{0.649}%
\newcommand{\nNOneStepTraceUnity}{0.7271}%
\newcommand{\nNPlainLowest}{0.2573}%
\newcommand{\nNPlainLowestSteps}{8}%
\newcommand{\nLKeptHighTwoFiftyTrotBest}{96.7}%
\newcommand{\nLKeptHighTwoFiftyLead}{8}%
\newcommand{\nLKeptHighFiveHundredTrotBest}{106.7}%
\newcommand{\nLKeptHighFiveHundredLead}{14}%
\newcommand{\nLKeptHighThousandTrotBest}{196.7}%
\newcommand{\nLKeptHighThousandLead}{15}%
\newcommand{\nLKeptHighTwoThousandTrotBest}{356.7}%
\newcommand{\nLKeptHighTwoThousandLead}{11}%
\newcommand{\nLKeptTwoTwoFiftyTrotBest}{90.0}%
\newcommand{\nLKeptTwoTwoFiftyLead}{11}%
\newcommand{\nLKeptTwoFiveHundredTrotBest}{180.0}%
\newcommand{\nLKeptTwoFiveHundredLead}{9}%
\newcommand{\nLKeptTwoThousandTrotBest}{213.3}%
\newcommand{\nLKeptTwoThousandLead}{12}%
\newcommand{\nLKeptTwoTwoThousandTrotBest}{356.7}%
\newcommand{\nLKeptTwoTwoThousandLead}{12}%
\newcommand{\nLKeptOneTwoFiftyTrotBest}{106.7}%
\newcommand{\nLKeptOneTwoFiftyLead}{8}%
\newcommand{\nLKeptOneFiveHundredTrotBest}{126.7}%
\newcommand{\nLKeptOneFiveHundredLead}{14}%
\newcommand{\nLKeptOneThousandTrotBest}{356.7}%
\newcommand{\nLKeptOneThousandLead}{8}%
\newcommand{\nLKeptOneTwoThousandTrotBest}{603.3}%
\newcommand{\nLKeptOneTwoThousandLead}{5}%
\newcommand{\nLNearMoved}{9}%
\newcommand{\nLNearMovedOf}{24}%
\newcommand{\nNFormulaDiffThree}{0.051}%
\newcommand{\nNFormulaDiffFour}{0.196}%
\newcommand{\nNOrderSpreadThree}{0.098}%
\newcommand{\nNOrderSpreadFour}{0.301}%
\newcommand{\nMAer}{0.17.2}%
\newcommand{\nMSpins}{16}%
\newcommand{\nTField}{11.75}%
\newcommand{\nRQubitCount}{16}%
\newcommand{\nRTimePoints}{511}%
\newcommand{\nRLinesTotal}{13}%
\newcommand{\nNBlockMax}{16}%
\newcommand{\nTAlphaStrong}{0.505}%
\newcommand{\nTAlphaWeak}{0.0237}%
\newcommand{\nTSpectralWidth}{300}%
\newcommand{\nTPoints}{512}%
\newcommand{\nTFullHamMax}{\ensuremath{2.4\times10^{-6}}}%
\newcommand{\nTFullHamCircuits}{52}%
\newcommand{\nRRefStates}{8}%
\newcommand{\nRRefSpecErr}{0.0037}%
\newcommand{\nRRefStateErr}{0.004}%
\newcommand{\nRRefDevKept}{0.100}%
\newcommand{\nTBeta}{6}%
\newcommand{\nRLineErrors}{3}%
\newcommand{\nRSplitDraws}{400}%
\newcommand{\nNRandomStates}{3}%
\newcommand{\nNLinesTotal}{71}%
\newcommand{\nNPairsTotal}{31}%
\newcommand{\nNStoredPlain}{26}%
\newcommand{\nNTenCZ}{308}%
\newcommand{\nNLabelProtons}{8}%
\newcommand{\nNOneExactUnity}{0.7269}%
\newcommand{\nNPlainOneCZ}{135}%
\newcommand{\nNOneTrotterUnity}{0.7283}%
\newcommand{\nNPlainThreeCodeUnity}{0.5612}%
\newcommand{\nNPlainThreeCodeCZ}{484}%
\newcommand{\nNPlainThreeBestUnity}{0.4033}%
\newcommand{\nNRecordUnity}{0.0221}%
\newcommand{\nRGroups}{135}%
\newcommand{\nREarlyK}{1, 2, 11, 12, 13}%
\newcommand{\nRCircuitsPass}{1{,}022}%
\newcommand{\nRWeightExp}{3}%
\newcommand{\nRTimePointsLast}{511}%
\newcommand{\nRJobsPass}{6}%
\newcommand{\nRErrFloorSE}{0.005}%
\newcommand{\nRPassesSixteen}{16}%
\newcommand{\nRKeptChi}{36}%
\newcommand{\nRPeakLeft}{-82.9}%
\newcommand{\nRPeakRight}{65.0}%
\newcommand{\nRPasses}{4}%
\newcommand{\nRShotsRow}{500}%
\newcommand{\nRRowsMin}{2}%
\newcommand{\nRRowsMax}{14}%
\newcommand{\nNWeakGates}{8}%
\newcommand{\nNMethylGates}{12}%
\newcommand{\nMErrSE}{0.0054}%
\newcommand{\nMSignalCut}{0.1}%
\newcommand{\nMVarRange}{0.71--0.83}%
\newcommand{\nMShareCZRange}{0.46--0.58}%
\newcommand{\nMSourcePoints}{16}%
\newcommand{\nMShareCZNoKOne}{0.57}%
\newcommand{\nTPairDnuMax}{1.52}%
\newcommand{\nLStates}{3}%
\newcommand{\nTPairDnuHigh}{1.44--1.52}%
\newcommand{\nTPairDnuMid}{0.31--0.34}%
\newcommand{\nTPairDnuLow}{29}%
\newcommand{\nLTargetFraction}{0.10}%
\newcommand{\nLGridDenom}{8}%
\newcommand{\nLZZPerStep}{82}%
\newcommand{\nLBudgetTwoFifty}{250}%
\newcommand{\nLBudgetFiveHundred}{500}%
\newcommand{\nLBudgetThousand}{1{,}000}%
\newcommand{\nLBudgetTwoThousand}{2{,}000}%
\newcommand{\nTFieldTwo}{2}%
\newcommand{\nTFieldOne}{1}%
\newcommand{\nLNearTargetPct}{2}%
\newcommand{\nLRecordJ}{136.7}%
\newcommand{\nLStepsWindowFirst}{8}%
\newcommand{\nLCells}{72}%
\newcommand{\nNPlainThreePal}{0.4144}%
\newcommand{\nNPlainThreeSplit}{0.4309}%
\newcommand{\nNPlainFourCode}{0.3235}%
\newcommand{\nNPlainFourPal}{0.5617}%
\newcommand{\nNPlainFourPalg}{0.5195}%
\newcommand{\nNPlainFourSplit}{0.2605}%
\newcommand{\nNTrotThree}{0.5473}%
\newcommand{\nNTrotFour}{0.5198}%
\newcommand{\nLStepsMax}{24}%
\newcommand{\nTFieldQuarter}{0.25}%
\newcommand{\nLPartsMin}{5}%
\newcommand{\nLPartsMax}{17}%
\newcommand{\nNGates}{42}%
\newcommand{\nNFHGates}{10}%
\newcommand{\nNCandAErr}{0.145}%
\newcommand{\nNCoreStates}{8}%
\newcommand{\nNCoreG}{23.97}%
\newcommand{\nNCoreEH}{28.34}%
\newcommand{\nNCoreKappa}{0.533}%
\newcommand{\nNCoreRotation}{115.52}%
\newcommand{\nNCoreDetune}{0.54}%
\newcommand{\nNCoreCoupling}{1.04}%
\newcommand{\nNCoreCZ}{48}%
\newcommand{\nNCoreExactness}{\ensuremath{2.1\times10^{-12}}}%
\newcommand{\nNCoreLogicalCZ}{219--239}%
\newcommand{\nRSeeds}{16}%
\newcommand{\nRValY}{20}%
\newcommand{\nRValDiff}{\ensuremath{5.7\times10^{-11}}}%
\newcommand{\nNLineThresholdPct}{2}%
\newcommand{\nNLineTolerance}{0.4}%
\newcommand{\nNPairLimit}{1.3}%
\newcommand{\nNTenEBefore}{0.025}%
\newcommand{\nNCandALines}{25}%
\newcommand{\nNCandAPairs}{4}%
\newcommand{\nNCandACZ}{372}%
\newcommand{\nNCandACZMin}{334}%
\newcommand{\nNCandACZMax}{400}%
\newcommand{\nNCandBErr}{0.026}%
\newcommand{\nNCandBLines}{58}%
\newcommand{\nNCandBPairs}{22}%
\newcommand{\nNCandBCZ}{407}%
\newcommand{\nNCandBCZMin}{352}%
\newcommand{\nNCandBCZMax}{440}%
\newcommand{\nNCandCErr}{0.025}%
\newcommand{\nNCandCLines}{66}%
\newcommand{\nNCandCPairs}{28}%
\newcommand{\nNCandCCZ}{448}%
\newcommand{\nNCandCCZMin}{394}%
\newcommand{\nNCandCCZMax}{491}%
\newcommand{\nNCandEErr}{0.0188}%
\newcommand{\nNCandELines}{67}%
\newcommand{\nNCandEPairs}{27}%
\newcommand{\nNCandECZ}{764}%
\newcommand{\nNCandECZMin}{715}%
\newcommand{\nNCandECZMax}{801}%
\newcommand{\nNCandFErr}{0.025}%
\newcommand{\nNCandFLines}{59}%
\newcommand{\nNCandFPairs}{22}%
\newcommand{\nNCandFCZ}{703}%
\newcommand{\nNCandFCZMin}{657}%
\newcommand{\nNCandFCZMax}{729}%
\newcommand{\nNCandBPrimeErr}{0.027}%
\newcommand{\nNCandBPrimeLines}{58}%
\newcommand{\nNCandBPrimePairs}{22}%
\newcommand{\nNCandBPrimeCZ}{558}%
\newcommand{\nNCandBPrimeCZMin}{517}%
\newcommand{\nNCandBPrimeCZMax}{594}%
\newcommand{\nNBlocks}{45}%
\newcommand{\nNBlockLargest}{6{,}864}%
\newcommand{\nNRemovalStates}{2}%
\newcommand{\nRPredPoints}{32}%
\newcommand{\nRLawCZ}{342 and 385}%
\newcommand{\nRKeptRef}{0.57}%
\newcommand{\nRProtonWires}{14}%
\newcommand{\nRBootBlock}{25}%
\newcommand{\nRBootN}{2{,}000}%
\newcommand{\nRBootLowOne}{9}%
\newcommand{\nRBootLowFour}{4}%
\newcommand{\nRKeptPasses}{0.5706, 0.5928, 0.5277, 0.5772}%
\newcommand{\nRPassThreeFactor}{0.930}%
\newcommand{\nRPassThreeFactorSE}{0.013}%
\newcommand{\nTestTwirl}{0.920}%
\newcommand{\nTestTwirlSE}{0.021}%
\newcommand{\nTestDelay}{0.927}%
\newcommand{\nTestDelayLong}{250}%
\newcommand{\nTestStart}{10}%
\newcommand{\nTestDrift}{15--20}%
\newcommand{\nRChargeDry}{0.001}%
\newcommand{\nMCtrlPoints}{5}%
\newcommand{\nMCtrl}{1.003}%
\newcommand{\nMCtrlSE}{0.003}%
\newcommand{\nMTraj}{1{,}024}%
\newcommand{\nMRatio}{0.83}%
\newcommand{\nMRatioSE}{0.03}%
\newcommand{\nMSpecRms}{0.026}%
\newcommand{\nMSpecMax}{13}%
\newcommand{\nMErrNoRO}{0.166}%
\newcommand{\nMFactorRatio}{0.86}%
\newcommand{\nMVarNull}{0.03}%
\newcommand{\nMSlope}{0.87}%
\newcommand{\nMSlopeSE}{0.12}%
\newcommand{\nMTrueShare}{0.70--0.90}%
\newcommand{\nMVarFirstRange}{0.25--0.49}%
\newcommand{\nMVarSecond}{0.76}%
\newcommand{\nMDevLevel}{0.423}%
\newcommand{\nMDevLevelSE}{0.012}%
\newcommand{\nMModLevel}{0.509}%
\newcommand{\nMModLevelSE}{0.011}%
\newcommand{\nMShareIdle}{0.30}%
\newcommand{\nMShareOne}{0.22}%
\newcommand{\nMShareCZNoKThirtyFive}{0.48}%
\newcommand{\nMFlip}{85--87}%
\newcommand{\nMOneCZ}{1.7}%
\newcommand{\nMSigSixteen}{0.035}%
\newcommand{\nMSigSeventeen}{0.079}%
\newcommand{\nMNegSixteen}{9}%
\newcommand{\nMWeight}{1.87--1.91}%
\newcommand{\nMWeightSpread}{2.5}%
\newcommand{\nMCostMin}{0.17}%
\newcommand{\nMCostMax}{0.70}%
\newcommand{\nMEarlyForty}{40}%
\newcommand{\nMSignDiff}{0.015}%
\newcommand{\nMLateKept}{0.35--0.68}%
\newcommand{\nMCostFactor}{4}%
\newcommand{\nLStepsLadder}{3, 6, 12 and 24}%
\newcommand{\nLZZPerStepSecond}{148}%
\newcommand{\nLStepsLadderSecond}{1, 3, 6 and 13}%
\newcommand{\nLActiveJ}{1}%
\newcommand{\nLAliasMargin}{0.15}%
\newcommand{\nLStepRange}{2}%
\newcommand{\nLTargetTwo}{0.0458}%
\newcommand{\nLTargetOne}{0.0334}%
\newcommand{\nLStepsSecondOneT}{3}%
\newcommand{\nLKeptOneFiveHundredTrotSecond}{163.3}%
\newcommand{\nLFitAbsMin}{0.9935}%
\newcommand{\nLFitAbsMax}{1.0033}%
\newcommand{\nLRecordJm}{29}%
\newcommand{\nLStepsWindowFail}{13}%
\newcommand{\nLStepsWindowAll}{16}%
\newcommand{\nLLeadSecondHigh}{0, 8, 15 and 21}%
\newcommand{\nLLeadSecondTwo}{0, 8, 7 and 11}%
\newcommand{\nLLeadSecondOne}{0, 3, 13 and 10}%
\newcommand{\nLSingleSeedTwo}{1.39}%
\newcommand{\nLCamphorJ}{0.5}%
\newcommand{\nRKeptDof}{3}%
\newcommand{\nRKElevenWeight}{12}%
\newcommand{\nMSpecRmsNoise}{0.017--0.021}%
\newcommand{\nMLevelRatioMeans}{0.83}%
\newcommand{\nMShareCZNoKOneLow}{0.51}%
\newcommand{\nMWPointA}{11}%
\newcommand{\nMWWeightA}{1.90}%
\newcommand{\nMWCostA}{0.22}%
\newcommand{\nMWPointB}{34}%
\newcommand{\nMWWeightB}{1.91}%
\newcommand{\nMWCostB}{0.34}%
\newcommand{\nMWPointC}{18}%
\newcommand{\nMWWeightC}{1.87}%
\newcommand{\nMWCostC}{0.51}%
\newcommand{\nMWPointD}{16}%
\newcommand{\nMWWeightD}{1.87}%
\newcommand{\nMWPointE}{17}%
\newcommand{\nMWWeightE}{1.91}%
\newcommand{\nMSignDiffRange}{-0.079--0.086}%
\newcommand{\nTBlockFull}{6{,}864}%
\newcommand{\nNBothAll}{0.0038}%
\newcommand{\nTRefTimeBound}{40}%
\newcommand{\nTRefCores}{8}%
\newcommand{\nNCoreResidual}{\ensuremath{4.5\times10^{-15}}}%
\newcommand{\nNCoreClassTwo}{8}%
\newcommand{\nNCircFloorPct}{1}%
\newcommand{\nTFigSixDnuTauMax}{4}%
\newcommand{\nTFigSixAlphaSmall}{0.05}%
\newcommand{\nTFigSixAlphaLarge}{0.5}%
\newcommand{\nLStepsHighTwoFiftyAny}{2}%
\newcommand{\nLStepsHighFiveHundredAny}{5}%
\newcommand{\nLPairsHomo}{24}%
\newcommand{\nLPairsHetero}{10}%
\newcommand{\nLZZPerCircuitSecond}{6}%
\newcommand{\nLAliasMarginNarrow}{0.10}%
\newcommand{\nLBandMargin}{0.10}%
\newcommand{\nLFitMovedSteps}{4}%
\newcommand{\nTAvgAlphaMax}{0.85}%
\newcommand{\nTestPhaseBeforeFirst}{11--33}%
\newcommand{\nTestPhaseAfterFirst}{6}%
\newcommand{\nTestPhaseAfterSecond}{3}%
\newcommand{\nLCircRatioHigh}{0.37}%
\newcommand{\nLCircRatioFour}{0.68}%
\newcommand{\nLCircRatioTwo}{2.3}%
\newcommand{\nLCircRatioOne}{8.4}%
\newcommand{\nLLabelRatioFour}{0.57}%
\newcommand{\nLLabelRatioOne}{8.93}%
\newcommand{\nTAlphaMethylTwo}{0.14}%
\newcommand{\nTAlphaMethylOne}{0.28}%
\newcommand{\nTFieldFour}{4}%
\newcommand{\nTFieldOneHalf}{1.5}%
\newcommand{\nTFieldOneQuarter}{1.25}%
\newcommand{\nLEthylGateCZ}{1{,}109}%
\newcommand{\nTestPhaseBeforeSecondPlus}{\ensuremath{+24}}%
\newcommand{\nTestPhaseBeforeSecondMinus}{\ensuremath{-10}}%
\newcommand{\nLFieldStates}{32}%
\newcommand{\nLNoiseFloorMin}{0.09}%
\newcommand{\nLNoiseFloorMax}{0.17}%
\newcommand{\nLCircVsModelHigh}{0.37}%
\newcommand{\nLCircVsModelFour}{0.40}%
\newcommand{\nLCircVsModelTwo}{0.49}%
\newcommand{\nLCircVsModelOne}{0.73}%
\newcommand{\nLDynRatioTwo}{0.20}%
\newcommand{\nLDynRatioOne}{0.70}%
\newcommand{\nLDynBlockMax}{64}%
\newcommand{\nLEthylGateTime}{0.5}%
\newcommand{\nLLowFieldStates}{16}%
\newcommand{\nLLowFieldSteps}{96}%
\newcommand{\nLLowFieldStepsBelow}{64}%
\newcommand{\nLLowFieldRatioSteps}{0.93}%
\newcommand{\nLLowFieldRatioBelow}{1.41}%
\newcommand{\nRKeptFiveRound}{0.567}%
\newcommand{\nRKeptPassOne}{0.571}%
\newcommand{\nRKeptPassTwo}{0.593}%
\newcommand{\nRKeptPassThree}{0.528}%
\newcommand{\nRKeptPassFour}{0.577}%
\newcommand{\nRSplitFixed}{1}%
\newcommand{\nRLinesPassOne}{3}%
\newcommand{\nRLinesPassTwo}{5}%
\newcommand{\nRLinesPassThree}{5}%
\newcommand{\nRLinesPassFour}{4}%
\newcommand{\nRSplitPassOne}{1}%
\newcommand{\nRSplitPassTwo}{1}%
\newcommand{\nRSplitPassThree}{0}%
\newcommand{\nRSplitPassFour}{2}%
\newcommand{\nMErrDraws}{2{,}000}%
\newcommand{\nQiskitVersion}{2.6.2}%
\newcommand{\nRLineDepth}{0.05}%
\newcommand{\nSErrBOne}{0.6464}%
\newcommand{\nSErrBOneSE}{0.0039}%
\newcommand{\nSErrBTwo}{0.4326}%
\newcommand{\nSErrBTwoSE}{0.0070}%
\newcommand{\nSErrRepeat}{0.2134}%
\newcommand{\nSErrRepeatSE}{0.0098}%
\newcommand{\nSDeltaBOne}{0.4330}%
\newcommand{\nSDeltaBOneSE}{0.0103}%
\newcommand{\nSDeltaBTwo}{0.2192}%
\newcommand{\nSDeltaBTwoSE}{0.0122}%
\newcommand{\nSKeptRepeat}{0.600}%
\newcommand{\nSKeptRepeatSE}{0.011}%
\newcommand{\nSKeptBOne}{0.910}%
\newcommand{\nSKeptBOneSE}{0.010}%
\newcommand{\nSKeptBTwo}{0.746}%
\newcommand{\nSKeptBTwoSE}{0.009}%
\newcommand{\nSFirstMean}{0.2401}%
\newcommand{\nSFirstSd}{0.0097}%
\newcommand{\nSDayDiff}{0.0267}%
\newcommand{\nSDayLimit}{0.0413}%
\newcommand{\nSModelRepeat}{0.1669}%
\newcommand{\nSModelRepeatSE}{0.0054}%
\newcommand{\nSModelBOne}{0.6468}%
\newcommand{\nSModelBOneSE}{0.0035}%
\newcommand{\nSModelDeltaBOne}{0.480}%
\newcommand{\nSModelDeltaBOneSE}{0.006}%
\newcommand{\nSModelBTwo}{0.4160}%
\newcommand{\nSModelBTwoSE}{0.0041}%
\newcommand{\nSModelDeltaBTwo}{0.249}%
\newcommand{\nSModelDeltaBTwoSE}{0.007}%
\newcommand{\nSNoiselessBOne}{0.6485}%
\newcommand{\nSLines}{6}%
\newcommand{\nSLinesTotal}{13}%
\newcommand{\nSLinesFiveShare}{73}%
\newcommand{\nSSplit}{2}%
\newcommand{\nSSplitResLeft}{396}%
\newcommand{\nSSplitResRight}{400}%
\newcommand{\nSCZRepeatMin}{415}%
\newcommand{\nSCZRepeatMean}{444.6}%
\newcommand{\nSCZRepeatMax}{477}%
\newcommand{\nSCZBOneMin}{137}%
\newcommand{\nSCZBOneMean}{137}%
\newcommand{\nSCZBOneMax}{137}%
\newcommand{\nSCZBTwoMin}{410}%
\newcommand{\nSCZBTwoMean}{410}%
\newcommand{\nSCZBTwoMax}{410}%
\newcommand{\nSJobs}{18}%
\newcommand{\nSCharge}{460.57}%
\newcommand{\nSRecalJob}{3}%
\newcommand{\nSShotsRow}{500}%
\newcommand{\nSExecAll}{7{,}614{,}000}%
\newcommand{\nSDate}{6 December 2026}%
\newcommand{\nSErrNoFitOneRepeat}{0.4249}%
\newcommand{\nSErrNoFitOneRepeatSE}{0.0073}%
\newcommand{\nSErrNoFitOneBOne}{0.6838}%
\newcommand{\nSErrNoFitOneBOneSE}{0.0045}%
\newcommand{\nSErrNoFitOneBTwo}{0.4628}%
\newcommand{\nSErrNoFitOneBTwoSE}{0.0055}%
\newcommand{\nSLinesBOne}{3}%
\newcommand{\nSLinesNoiselessBOne}{4}%
\newcommand{\nSLinesBTwo}{0}%
\newcommand{\nSLinesNoiselessBTwo}{2}%
\newcommand{\nSInflate}{1.086}%
\newcommand{\nSThreshold}{3}%
\newcommand{\nSDrawSets}{100}%
\newcommand{\nSKeptEstRepeat}{0.587}%
\newcommand{\nSErrNoFitPriorRepeat}{0.2137}%
\newcommand{\nSErrNoFitPriorRepeatSE}{0.0092}%
\newcommand{\nSKeptEstBOne}{0.859}%
\newcommand{\nSErrNoFitPriorBOne}{0.7412}%
\newcommand{\nSErrNoFitPriorBOneSE}{0.0052}%
\newcommand{\nSKeptEstBTwo}{0.608}%
\newcommand{\nSErrNoFitPriorBTwo}{0.4948}%
\newcommand{\nSErrNoFitPriorBTwoSE}{0.0092}%
\newcommand{\nRPPasses}{5}%
\newcommand{\nRPErr}{0.1996}%
\newcommand{\nRPErrSE}{0.0041}%
\newcommand{\nRPErrSEFifty}{0.0042}%
\newcommand{\nRPKeptEarly}{0.573}%
\newcommand{\nRPKeptEarlySE}{0.004}%
\newcommand{\nRPKeptEarlySpread}{0.013}%
\newcommand{\nRPChiEarly}{44}%
\newcommand{\nRPKeptAll}{0.517}%
\newcommand{\nRPKeptAllSE}{0.003}%
\newcommand{\nRPKeptAllSpread}{0.011}%
\newcommand{\nRPChiDof}{4}%
\newcommand{\nRPLines}{9}%
\newcommand{\nRPLinesSeeds}{6}%
\newcommand{\nRPSplitLeft}{400}%
\newcommand{\nRPSplitRight}{399}%
\newcommand{\nRPSplitRightFour}{350}%
\newcommand{\nRPMaxima}{65}%
\newcommand{\nRPMaximaChance}{27}%
\newcommand{\nRPPairsResolved}{27}%
\newcommand{\nRPPairsConfirmed}{14}%
\newcommand{\nRPFloor}{0.191}%
\newcommand{\nRPFloorExpect}{0.206}%
\newcommand{\nRPPassFactorFive}{1.089}%
\newcommand{\nRPPassFactorFiveSE}{0.014}%
\newcommand{\nRPPassFactorFiveMin}{0.914}%
\newcommand{\nRPErrPassFive}{0.2134}%
\newcommand{\nRPErrPassFiveSE}{0.0090}%
\newcommand{\nRPKeptPassFive}{0.600}%
\newcommand{\nRPExec}{12{,}690{,}000}%
\newcommand{\nLRatioQuarterMin}{1.4}%
\newcommand{\nLRatioQuarterMax}{4.0}%
\newcommand{\nLRatioQuarterMinCell}{1.41}%
\newcommand{\nLRatioQuarterMaxCell}{3.98}%
\newcommand{\nLRatioTargetLowMin}{1.5}%
\newcommand{\nLRatioTargetLowMax}{3.7}%
\newcommand{\nLRatioTargetHighMin}{1.5}%
\newcommand{\nLRatioTargetHighMax}{3.6}%
\newcommand{\nLRatioTargetCellsMoved}{5}%
\newcommand{\nRPLambda}{1.085}%
\newcommand{\nRPLambdaFlat}{1.009}%
\newcommand{\nRPLambdaEdge}{1.24}%
\newcommand{\nRPLinesLambda}{9}%
\newcommand{\nRPSplitLeftLambda}{400}%
\newcommand{\nRPSplitRightLambda}{397}%
\newcommand{\nRPLineRatioA}{3.86}%
\newcommand{\nRPLineRatioB}{3.72}%
\newcommand{\nRPLineRatioAf}{3.56}%
\newcommand{\nRPLineRatioBf}{3.43}%
\newcommand{\nRPLineA}{-58.80}%
\newcommand{\nRPLineB}{-48.41}%
\newcommand{\nRErrNoSignal}{0.894}%
\newcommand{\nTFieldNine}{9.39}%
\newcommand{\nTFieldSeven}{7.05}%
\newcommand{\nLEthylCoreCZ}{1{,}072}%
\newcommand{\nLEthylTimeShort}{0.1}%
\newcommand{\nLEthylTimeLong}{1}%
\newcommand{\nRWeightFalseSqrt}{5.9}%
\newcommand{\nRWeightFalseWin}{7.7}%
\newcommand{\nRBandLow}{0.8}%
\newcommand{\nRBandHigh}{1.2}%
\newcommand{\nRFiveWeight}{0.73}%
\newcommand{\nRBootBlocksJob}{20}%
\newcommand{\nRBootBlockAlt}{50}%
\newcommand{\nRPFloorPairFiveMinOut}{0.175}%
\newcommand{\nRPFloorPairFiveMaxOut}{0.194}%
\newcommand{\nRPFloorPairFourMinOut}{0.185}%
\newcommand{\nRPFloorPairFourMaxOut}{0.210}%
\newcommand{\nRPPassGainsOut}{0.931--1.052}%
\newcommand{\nRPPassFactorThreeSE}{0.012}%
\newcommand{\nRLinesFourSeedsMin}{7}%
\newcommand{\nRLinesFourSeedsMax}{9}%
\newcommand{\nTFieldCrossHigh}{3.36}%
\newcommand{\nTFieldCrossLow}{3.08}%
\newcommand{\nLCircRatioCrossHigh}{0.89}%
\newcommand{\nLCircRatioCrossLow}{1.04}%
\newcommand{\nLRedRatioCrossHigh}{0.887}%
\newcommand{\nLRedRatioCrossLow}{1.027}%
\newcommand{\nLowFieldHigh}{3.36}%
\newcommand{\nLowFieldLow}{1.5}%
\newcommand{\nLowErrHigh}{0.210}%
\newcommand{\nLowErrHighSE}{0.009}%
\newcommand{\nLowErrLow}{0.226}%
\newcommand{\nLowErrLowSE}{0.009}%
\newcommand{\nLowErrMethyl}{0.375}%
\newcommand{\nLowErrMethylSE}{0.017}%
\newcommand{\nLowNoiselessHigh}{0.050}%
\newcommand{\nLowNoiselessLow}{0.161}%
\newcommand{\nLowNoiselessMethyl}{0.027}%
\newcommand{\nLowTargetHigh}{0.056}%
\newcommand{\nLowTargetLow}{0.040}%
\newcommand{\nLowNoiselessRatioLow}{4.04}%
\newcommand{\nLowKeptHigh}{0.582}%
\newcommand{\nLowKeptHighSE}{0.009}%
\newcommand{\nLowKeptAllHigh}{0.564}%
\newcommand{\nLowKeptEstHigh}{0.573}%
\newcommand{\nLowKeptLow}{0.598}%
\newcommand{\nLowKeptLowSE}{0.008}%
\newcommand{\nLowKeptAllLow}{0.583}%
\newcommand{\nLowKeptEstLow}{0.575}%
\newcommand{\nLowKeptMethyl}{0.279}%
\newcommand{\nLowKeptMethylSE}{0.009}%
\newcommand{\nLowKeptAllMethyl}{0.254}%
\newcommand{\nLowKeptEstMethyl}{0.285}%
\newcommand{\nLowKeptSpinZeroHigh}{0.487}%
\newcommand{\nLowKeptSpinOneHigh}{0.678}%
\newcommand{\nLowKeptSpinZeroLow}{0.520}%
\newcommand{\nLowKeptSpinOneLow}{0.676}%
\newcommand{\nLowKeptSpinZeroMethyl}{0.124}%
\newcommand{\nLowKeptSpinOneMethyl}{0.447}%
\newcommand{\nLowCZHighMin}{415}%
\newcommand{\nLowCZHighMax}{477}%
\newcommand{\nLowCZMethylMin}{991}%
\newcommand{\nLowCZMethylMax}{1{,}128}%
\newcommand{\nLowCZRatio}{2.44}%
\newcommand{\nLowDiffAbs}{0.150}%
\newcommand{\nLowDiffSE}{0.019}%
\newcommand{\nLowSynthScans}{400}%
\newcommand{\nLowSynthCloserPre}{190}%
\newcommand{\nLowSynthCloserMeas}{254}%
\newcommand{\nLowLinesHigh}{6}%
\newcommand{\nLowLinesHighOf}{23}%
\newcommand{\nLowLinesSynthHigh}{10.9}%
\newcommand{\nLowLinesSynthHighMin}{5}%
\newcommand{\nLowLinesSynthHighMax}{17}%
\newcommand{\nLowLinesLow}{10}%
\newcommand{\nLowLinesLowOf}{13}%
\newcommand{\nLowLinesSynthLow}{9.2}%
\newcommand{\nLowLinesMethyl}{1}%
\newcommand{\nLowLinesSynthMethyl}{5.7}%
\newcommand{\nLowDoubletLeftAbs}{76.4}%
\newcommand{\nLowDoubletRight}{71.3}%
\newcommand{\nLowDoubletResamples}{400}%
\newcommand{\nLowDoubletSynthLeft}{312}%
\newcommand{\nLowDoubletSynthRight}{331}%
\newcommand{\nLowDoubletNullLeft}{0}%
\newcommand{\nLowDoubletNullRight}{0}%
\newcommand{\nLowJobs}{18}%
\newcommand{\nLowCircuits}{3{,}066}%
\newcommand{\nLowBatchesMin}{4}%
\newcommand{\nLowBatchesMax}{28}%
\newcommand{\nLowCharge}{604}%
\newcommand{\nLowResidHigh}{2.38}%
\newcommand{\nLowResidLow}{1.89}%
\newcommand{\nLowResidMethyl}{2.10}%
\newcommand{\nLowSynthErrLow}{0.201}%
\newcommand{\nLowSynthErrLowSD}{0.007}%
\newcommand{\nLowSynthErrMethyl}{0.260}%
\newcommand{\nLowSynthErrMethylSD}{0.013}%
\newcommand{\nLowSynthDiffAbs}{0.057}%
\newcommand{\nLowSynthDiffSD}{0.014}%
\newcommand{\nLadMethylRatioOneHalf}{0.71}%
\newcommand{\nLadMethylRatioOneQuarter}{1.44}%
\newcommand{\nLadEthylRatioOne}{0.89}%
\newcommand{\nLadEthylRatioMiss}{1.14}%
\newcommand{\nLadFieldMiss}{0.84}%
\newcommand{\nLadFieldLow}{0.71}%
\newcommand{\nLadEthylCZMin}{4{,}240}%
\newcommand{\nLadEthylCZMax}{4{,}368}%
\newcommand{\nLadMethylZ}{8}%
\newcommand{\nLadEthylZ}{2}%
\newcommand{\nLowFixedOneHigh}{0.4123}%
\newcommand{\nLowFixedOneHighSE}{0.0065}%
\newcommand{\nLowFixedEstHigh}{0.2123}%
\newcommand{\nLowFixedEstHighSE}{0.0084}%
\newcommand{\nLowFixedOneLow}{0.3942}%
\newcommand{\nLowFixedOneLowSE}{0.0064}%
\newcommand{\nLowFixedEstLow}{0.2431}%
\newcommand{\nLowFixedEstLowSE}{0.0090}%
\newcommand{\nLowFixedOneMethyl}{0.6739}%
\newcommand{\nLowFixedOneMethylSE}{0.0070}%
\newcommand{\nLowFixedEstMethyl}{0.3837}%
\newcommand{\nLowFixedEstMethylSE}{0.0175}%
\newcommand{\nLowLinesNullHighExact}{0.0025}%
\newcommand{\nLowLinesNullLowExact}{0.005}%
\newcommand{\nLowLinesNullMethylExact}{0.0025}%
\newcommand{\nLowRunMinutes}{14}%
\newcommand{\nLadMethylBlockMax}{16}%
\newcommand{\nLadEthylGateCZOld}{1{,}108}%
\newcommand{\nLadQiskitVersion}{2.3.0}%
\newcommand{\nRLineFloor}{0.02}%
\newcommand{\nRLineNeighbour}{0.01}%
\newcommand{\nLadEthylBasisCZ}{36}%
\newcommand{\nTFieldHalf}{0.5}%
\newcommand{\nTFieldTwoSix}{2.59}%
\newcommand{\nLowRhoHigh}{0.8967}%
\newcommand{\nLowRhoLow}{0.8956}%
\newcommand{\nLowErrNoSignal}{0.889}%
\newcommand{\nRFitModPassTwo}{1.7517}%
\newcommand{\nRFitArgPassTwo}{$-0.07^\circ$}%
\newcommand{\nLowSpinShareMin}{0.5002}%
\newcommand{\nLowSpinShareMax}{0.5014}%
\newcommand{\nLowSpinStates}{32}%
\newcommand{\nMNbrCorr}{+0.27}%
\newcommand{\nMNbrCorrTwo}{+0.30}%
\newcommand{\nMNbrCorrOne}{+0.19}%
\newcommand{\nMNbrShuf}{3.4\%}%
\newcommand{\nMNbrShufTwo}{1.6\%}%
\newcommand{\nMNbrShufOne}{9\%}%
\newcommand{\nMWSigA}{0.243}%
\newcommand{\nMWSigB}{0.203}%
\newcommand{\nMWSigC}{0.255}%
\newcommand{\nMNbrShufN}{2{,}000}%
\newcommand{\nTOuterSep}{1.05}%
\newcommand{\nLowSynthUnresolvedPre}{210}%
\newcommand{\nLowSynthUnresolvedMeas}{146}%
\newcommand{\nLowSynthErrHigh}{0.139}%
\newcommand{\nFCLineMin}{4.9}%
\newcommand{\nFCLineMax}{12.6}%
\newcommand{\nFCTrials}{600}%
\newcommand{\nFCTrialsEarlier}{450}%
\newcommand{\nFCTrialsNull}{150}%
\newcommand{\nFCLimit}{0.005}%
\newcommand{\nLowSynthScansHigh}{4{,}000}%
\newcommand{\nLowSynthErrHighSD}{0.006}%
\newcommand{\nFCEarlierLines}{11}%
\newcommand{\nFCSplitFalse}{3}%
\newcommand{\nFCSplitTrials}{2{,}600}%
\newcommand{\nFCSplitEdge}{1.1}%
\newcommand{\nMShareCZNoKEighteenLow}{0.498}%
\newcommand{\nLDebiasedCrossHigh}{0.888}%
\newcommand{\nLDebiasedCrossLow}{1.034}%
\newcommand{\nLDebiasedSD}{0.008}%
\newcommand{\nNTenLines}{69}%
\newcommand{\nNTenLinesTotal}{71}%
\newcommand{\nNTenPairs}{28}%
\newcommand{\nNTenPairsTotal}{30}%
\newcommand{\nLowNoiselessStates}{32}%
\newcommand{\nLowNoiselessFloorMin}{0.005}%
\newcommand{\nLowNoiselessFloorMax}{0.006}%
\newcommand{\nRLinesSynthHigh}{12.8}%
\newcommand{\nRKeptSynthHigh}{0.55}%
\newcommand{\nRLinesSynthLow}{8.0}%
\newcommand{\nRKeptSynthLow}{0.27}%
\newcommand{\nRLinesLimitLow}{3.03}%
\newcommand{\nRLinesLimitHigh}{3.05}%
\newcommand{\nLowRankMargin}{0.05}%
\newcommand{\nLowRankDiff}{0.0177}%
\newcommand{\nRKeptAllFour}{0.509}%
\newcommand{\nLowRankTimePoints}{32}%
\newcommand{\nLKeptHighTwoFiftyAvg}{196.7}%
\newcommand{\nLKeptHighFiveHundredAvg}{356.7}%
\newcommand{\nLKeptHighThousandAvg}{656.7}%
\newcommand{\nLKeptHighTwoThousandAvg}{1013.3}%
\newcommand{\nLKeptTwoTwoFiftyAvg}{253.3}%
\newcommand{\nLKeptTwoFiveHundredAvg}{356.7}%
\newcommand{\nLKeptTwoThousandAvg}{603.3}%
\newcommand{\nLKeptTwoTwoThousandAvg}{1013.3}%
\newcommand{\nLKeptOneTwoFiftyAvg}{213.3}%
\newcommand{\nLKeptOneFiveHundredAvg}{390.0}%
\newcommand{\nLKeptOneThousandAvg}{716.7}%
\newcommand{\nLKeptOneTwoThousandAvg}{930.0}%
\newcommand{\nLAvgEqual}{7}%
\newcommand{\nLAvgLonger}{2}%
\newcommand{\nLAvgShorter}{3}%
\newcommand{\nLAvgCells}{12}%
\newcommand{\nLAvgDiffGrid}{1}%
\newcommand{\nNRecordSampling}{0.011}%
\newcommand{\nNRecordTrace}{0.019}%
\newcommand{\nNRecordTraceSD}{0.0014}%
\newcommand{\nMLocQubits}{4}%
\newcommand{\nMLocSlices}{2}%
\newcommand{\nMLocSliceCount}{8}%
\newcommand{\nMLocSlicePct}{60}%
\newcommand{\nMLocBootPct}{5}%
\newcommand{\nNProcCX}{1{,}381--1{,}403}%
\newcommand{\nNCandEAsBuiltErr}{0.026}%
\newcommand{\nNCandEAsBuiltLines}{68}%
\newcommand{\nNCandEAsBuiltPairs}{28}%
\newcommand{\nNCandEStatesLower}{7}%
\newcommand{\nNCandEPairedDiff}{0.0017}%
\newcommand{\nNCandEPairedDiffSE}{0.0003}%
\newcommand{\nNCandOthersHigher}{5}%
\newcommand{\nNDropLogicalCZ}{44}%
\newcommand{\nNDropCZMin}{332}%
\newcommand{\nNDropCZMax}{407}%
\newcommand{\nNDropCZMean}{373.0}%
\newcommand{\nNDropCZDiffMean}{71.6}%
\newcommand{\nEarlierErr}{0.7347}%
\newcommand{\nEarlierOwnStateErr}{0.7497}%
\newcommand{\nMKeptR}{0.666}%
\newcommand{\nMKeptRSE}{0.010}%
\newcommand{\nMKeptA}{0.914}%
\newcommand{\nMKeptASE}{0.013}%
\newcommand{\nMKeptB}{0.789}%
\newcommand{\nMKeptBSE}{0.016}%
\newcommand{\nMKeptDiff}{0.123}%
\newcommand{\nMKeptDiffSE}{0.019}%
\newcommand{\nMKeptRLater}{0.673}%
\newcommand{\nMKeptRLaterSE}{0.010}%
\newcommand{\nMKeptALater}{0.929}%
\newcommand{\nMKeptALaterSE}{0.006}%
\newcommand{\nMKeptBLater}{0.822}%
\newcommand{\nMKeptBLaterSE}{0.007}%
\newcommand{\nMKeptDiffLater}{0.149}%
\newcommand{\nMKeptDiffLaterSE}{0.012}%
\newcommand{\nMKeptARepeat}{0.906}%
\newcommand{\nMKeptARepeatSE}{0.007}%
\newcommand{\nMKeptBRepeat}{0.814}%
\newcommand{\nMKeptBRepeatSE}{0.008}%
\newcommand{\nSKeptDiff}{0.146}%
\newcommand{\nSKeptDiffSE}{0.014}%
\newcommand{\nMTrajFew}{256}%
\newcommand{\nNCandECZMean}{764.07}%
\newcommand{\nMDropSigCut}{0.15}%
\newcommand{\nMDropKeptEarly}{0.66--0.71}%
\newcommand{\nMDropLastEarlyK}{13}%
\newcommand{\nMDropKeptLate}{0.34--0.52}%
\newcommand{\nMDropKeptSixteen}{0.73}%
\newcommand{\nMDropKeptRoutingLate}{0.44}%
\newcommand{\nNTenProc}{0.0018}%
\newcommand{\nMIdleStretchHigh}{13}%
\newcommand{\nMIdleStretchLow}{10}%

\newcommand{\numword}[1]{\ifcase#1\relax zero\or one\or two\or three\or four\or five\or six\or seven\or eight\or nine\or ten\else #1\fi}
\newcommand{\Numword}[1]{\ifcase#1\relax Zero\or One\or Two\or Three\or Four\or Five\or Six\or Seven\or Eight\or Nine\or Ten\else #1\fi}

\newcommand{\SMlocation}{the Supplemental Material, which follows this list,}

\begin{document}
\raggedbottom

\title{One-step circuits with gates for strongly coupled spins: a 16-spin fluorine NMR spectrum on 16 superconducting qubits}

\author{Artemiy Burov\,\orcidlink{0009-0000-0421-2009}}
\affiliation{School of Life Sciences, University of Applied Sciences Northwestern Switzerland (FHNW), CH-4132 Muttenz, Switzerland}
\affiliation{\'{E}cole Polytechnique F\'{e}d\'{e}rale de Lausanne (EPFL), CH-1015 Lausanne, Switzerland}
\author{Cl\'{e}ment Javerzac\,\orcidlink{0000-0002-6816-1391}}
\email[Contact author: ]{clement.javerzac@fhnw.ch}
\affiliation{School of Life Sciences, University of Applied Sciences Northwestern Switzerland (FHNW), CH-4132 Muttenz, Switzerland}
\affiliation{\'{E}cole Polytechnique F\'{e}d\'{e}rale de Lausanne (EPFL), CH-1015 Lausanne, Switzerland}
\affiliation{MatterDecoder, CH-3008 Bern, Switzerland}

\date{\today}

\begin{abstract}
We compute the fluorine-19 nuclear magnetic resonance spectrum of \textit{anti}-3,5-difluoroheptane, a 16-spin system at 11.75~T, on 16 superconducting qubits, with circuits of one step per time point.
For the thermal-state signal of this molecule, a single Trotter step, or a single step that evolves each coupled pair exactly, reproduces only the weak-coupling multiplet.
We construct a one-step circuit with gates for the strongly coupled spins: each strongly coupled proton pair evolves exactly, conditioned on the spins that couple unequally to its two protons, and the fluorine--fluorine flip-flop is kept only between degenerate levels.
Without noise the circuit reproduces nearly all peaks of the exact spectrum at about 450 two-qubit gates.
We describe which parts of the construction follow from the chemical shifts and couplings and which were chosen by comparison with the exact spectrum.
The spectrum measured on the device shows more than half of the isolated lines of the exact spectrum and resolves a doublet splitting caused by the fluorine--fluorine coupling.
Two baseline circuits with fewer two-qubit gates give larger errors, without noise and in a device scan run in the same jobs as the circuit.
We also report device scans at two lower fields.
In a noiseless comparison with several first-order steps per time point, steps that evolve each coupled pair exactly stay accurate over longer acquisition times than Trotter steps with the same budget of two-qubit rotations.

\end{abstract}

\maketitle

\begin{figure*}[tb]
\includegraphics[width=0.95\textwidth]{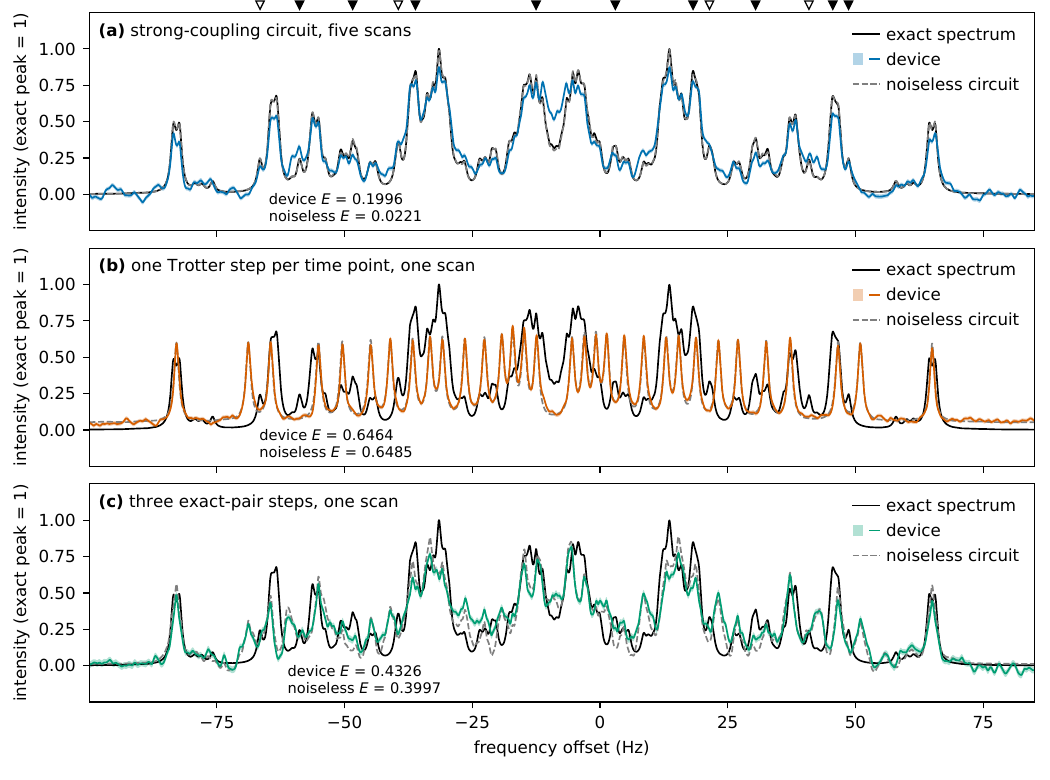}
\caption{Device spectra against the exact spectrum and the noiseless spectra of the same circuits: (a) the strong-coupling circuit, mean of all \numword{\nRPPasses} scans (complete runs of all circuits); the fifth scan was added after its result was known, and scans 1 to 4 alone give $E = \nRErrFour$; (b) one Trotter step per time point and (c) three exact-pair steps per time point in the grouped palindromic order of the factors (every second step reversed, pair factors sorted by kind; Sec.~\ref{sec:multistep:order}), one scan each, in the jobs of scan~5.
Bands: one bootstrap standard deviation over shots within jobs. Labels: the error $E$ [Eq.~\eqref{eq:E}] of the device and of the noiseless spectrum, the latter a mean over \numword{\nRRefStates} random initial states (uncertainties in Secs.~\ref{sec:device:spectrum} and \ref{sec:device:session}).
Triangles above (a): the \numword{\nRLinesTotal} isolated lines of the line test (Sec.~\ref{sec:system:measure}), filled where the test detects the line in scans 1 to 4; with all \numword{\nRPPasses} scans it detects the same lines.
Shots: \nRPExec{} in (a), \nRExecPass{} in each of (b) and (c).
Each device and noiseless spectrum is scaled by the complex factor fitted for its $E$, so the panels do not show how much signal each circuit lost; spectra are in units of the exact spectrum's largest peak.}
\label{fig:device}
\end{figure*}

\section{Introduction}\label{sec:intro}

Nuclear magnetic resonance (NMR) spectra have been computed on quantum devices.
Seetharam \textit{et al.} computed the zero-field spectrum of the methyl group of acetonitrile on four qubits of a trapped-ion device~\cite{Seetharam2023}.
Khedri \textit{et al.} computed spectra of small organic molecules by Trotterized time evolution on superconducting and trapped-ion devices, with an analysis of the effect of noise~\cite{Khedri2024}.
Burov \textit{et al.} computed high-field proton spectra of molecules with up to 11 spins with one repetition of the Lie-Trotter formula and compared them with measured spectra~\cite{Burov2024}.
Later work computed spectra of systems of up to 34 spins with one Trotter step per time point, among them the 16-spin fluorine spectrum of the difluoroheptane studied here~\cite{Burov2025large}.
It compared the device spectrum of this molecule with a classical simulation of the spectral region of interest, and it scored device signals against a noiseless simulation of the same circuits for one other system only.
Stadler \textit{et al.} ran up to 70 Trotter steps of a reduced 21-spin model of a diphosphane on a trapped-ion device and compared the proton spectrum with classical reference calculations~\cite{Stadler2026}.

In a frame turning with each spin's offset, only the flip-flop term of a homonuclear pair with unequal offsets depends on time, rotating at the pair's offset difference (Sec.~\ref{sec:multistep:pair}).
A product-formula step can treat that term in one of three ways compared here.
It can follow the term exactly.
The factor of each coupled pair is then the pair's exact propagator over the step in that frame.
Bosse \textit{et al.} call this step THRIFT~\cite{Bosse2025THRIFT}; we call it the exact-pair step.
It can average the term over the step.
This is their first-order Magnus formula~\cite{Bosse2025THRIFT}; we call it the averaged step.
Or it can sample the term once, at the middle of the step.
In the frame turning with the offsets this is the first-order Trotter formula; we call it the Trotter step.

With one step per time point the exact-pair and Trotter steps give the same spectrum.
Every homonuclear pair factor stands at one end of the circuit and drops out of the trace signal (the signal of the high-temperature thermal state).
What remains is the weak-coupling fluorine multiplet of the fluorine--proton couplings alone, with error $E=\nNOneStepTrace$ [Eq.~\eqref{eq:E}] against the exact spectrum (Sec.~\ref{sec:onestep:multiplet}; Supplemental Material (SM)~\cite{SupplementalMaterial}, Appendix~\ref{app:onestep-proof:one}).
For the signal of one product state, computed in Refs.~\cite{Burov2024,Burov2025large}, the exact-pair step does not return this multiplet in general (SM, Appendix~\ref{supp:onestep:start}).
What one step misses is carried by the fluorine--fluorine coupling together with the strongly coupled protons, so a one-step circuit has to spend its gates there.

We build such a circuit for the $^{19}$F spectrum of \textit{anti}-3,5-difluoroheptane.
It has exact gates for its strongly coupled proton pairs and an F--F gate restricted to degenerate levels; we call it the strong-coupling circuit (Sec.~\ref{sec:onestep:circuit}).
Without noise its error is \nNRecord{} at \nRCZMin{} to \nRCZMax{} two-qubit gates per circuit compiled for the device.
Section~\ref{sec:onestep:recipe} shows how the pair gates follow from the chemical shifts and couplings, and which choices, in the F--F gate and in the order of the gates, relied on scoring against the exact spectrum.

At \nTField~T the circuit ran on \nRQubitCount{} qubits of the superconducting processor \texttt{ibm\_boston}~\cite{IBMQuantum2026} at all \nRTimePoints{} time points $t > 0$ of the free-induction decay (FID; Fig.~\ref{fig:device}, Sec.~\ref{sec:device}).
A scan is one run of the circuits of all time points.
For four scans the analysis was fixed before the data were taken; they give $E=\nRErrFour\pm\nRErrFourSE$, where the uncertainty is one bootstrap standard deviation over shots.
They detect \numword{\nRLines} of the \nRLinesTotal{} isolated lines of the exact spectrum (lines defined in Sec.~\ref{sec:system:measure}; \numword{\nRLinesFourSeedsMin} with four of five other sets of bootstrap draws, and \numword{\nRLinesPass} when the uncertainties include the spread between scans, a test defined after the data; Sec.~\ref{sec:device:spectrum}) and resolve the doublet of \numword{\nRSplitFixed} of the two outermost peaks.
Two baseline circuits ran in the jobs of a fifth scan and gave larger errors than that scan of the strong-coupling circuit.
We also report scans at \nLowFieldHigh~T and \nLowFieldLow~T.

Section~\ref{sec:multistep} compares, without noise, several first-order steps per time point.
At \nTField, \nTFieldTwo{} and \nTFieldOne~T and budgets of \nLBudgetTwoFifty{} to \nLBudgetTwoThousand{} two-qubit rotations before routing, exact-pair steps stay accurate over longer acquisition times than the best first-order Trotter circuit simulated within the same budget.

The paper treats one molecule.
Its spectrum is classically computable (Sec.~\ref{sec:system:signal}), and the strong-coupling circuit's own signal is nearly that of a circuit that is classically computable in small symmetry blocks (Sec.~\ref{sec:onestep:circuit}; SM, Appendix~\ref{app:circuit:gates}).
We claim neither a quantum advantage nor classical hardness; the work is a step on a path toward the quantum simulation of NMR.
The form of the strong-coupling circuit was found with the exact answer at hand, scored without noise (Sec.~\ref{sec:onestep:recipe}); the exact-pair and averaged steps are prior work~\cite{Bosse2025THRIFT}.

\section{Spin system, signal and error measure}
\label{sec:system}

\subsection{Molecule and couplings}
\label{sec:system:molecule}

We compute the $^{19}$F spectrum of \textit{anti}-3,5-difluoroheptane at $B_0 = \nTField$~T, with one qubit per spin.
The two $^{19}$F and 14 $^{1}$H spins carry the offsets and couplings of the SPINACH example~\cite{Hogben2011Spinach} (SM, Appendix~\ref{supp:shifts}), which like Ref.~\cite{Burov2025large} names the molecule \textit{anti}-3,4-difluoroheptane.
The coupling pattern of the example is that of the 3,5 isomer, with one CH$_2$ group between the two CHF groups.
Both CHF protons and both fluorines couple to the two protons of this CH$_2$ group, and no coupling is listed between the two CHF protons.
Reference~\cite{Poole2024} measured the proton and fluorine spectra of the \textit{anti} and \textit{syn} isomers of 3,5-difluoroheptane and fitted their shifts and couplings with SPINACH simulations.
Its simulation scripts are part of the SPINACH example set.
The chemical shifts and couplings of the example agree with the values fitted to the measured spectra in that work, to the decimals that its Supporting Information gives (Tables S9 and S10).
The one exception is the coupling between the methyl protons and the neighboring CH$_2$ protons, which is not listed there.
The two fluorines are isochronous; $J_{\mathrm{FF}} = \nTJFF$~Hz is small against every nonzero fluorine--proton coupling, the smallest being \nTJFHmin~Hz.
For a homonuclear pair the coupling ratio is $\alpha_{ij} = |J_{ij}/\Delta\nu_{ij}|$, with $\Delta\nu_{ij} = \nu_i - \nu_j$ the offset difference.
Three proton pairs are strongly coupled: the central CH$_2$ protons, isochronous and coupled unequally to the two fluorines, and the two protons of each outer CH$_2$ group ($\alpha = \nTAlphaStrong$).
All other coupled proton pairs with unequal offsets, including the pairs that involve a CHF proton or a methyl proton, have $\alpha \le \nTAlphaWeak$.

\subsection{Hamiltonian and signal}
\label{sec:system:signal}

In the rotating frame of each isotope the Hamiltonian is
\begin{align}
H &= H_Z + H_J, \qquad H_Z = 2\pi \sum_i \nu_i\, I_i^{z}, \label{eq:hamiltonian}\\
H_J &= 2\pi \sum_{i<j}^{\mathrm{homo}} J_{ij}\, \mathbf{I}_i\cdot\mathbf{I}_j
    + 2\pi \sum_{i<j}^{\mathrm{hetero}} J_{ij}\, I_i^{z} I_j^{z}, \nonumber
\end{align}
with offsets $\nu_i$ and couplings $J_{ij}$ in hertz.
Heteronuclear couplings keep only their $I_i^zI_j^z$ part, as in SPINACH's liquid-state model; homonuclear couplings are kept in full.
We sample the FID
\begin{equation}
F(t_k) = \operatorname{Tr}\!\big[I_-\, U(t_k)^\dagger\, I_+\, U(t_k)\big], \qquad U(t) = \ee^{-\ii Ht},
\label{eq:fid}
\end{equation}
with $I_\pm$ the total $^{19}$F raising and lowering operators, at $t_k = k\Delta t$, $k = 0,\dots,N_t-1$, with $\Delta t = 1/\nTSpectralWidth$~s, $N_t = \nTPoints$, normalized to $F(0)$.
The acquisition time of the computed FID is $T = (N_t-1)\Delta t = \nTRecordT$~s.
The trace in Eq.~\eqref{eq:fid} is the signal of the high-temperature thermal state.

The exact reference $r_k$ is Eq.~\eqref{eq:fid} for this Hamiltonian, computed by exact diagonalization of its symmetry blocks, not SPINACH output.
Its largest symmetry block, of fixed total fluorine and total proton $z$, has \nTBlockFull{} states, \nTBlockMax{} when the equivalent protons of each methyl group are combined, so the spectrum is classically computable.
With the heteronuclear flip-flops kept, the reference at \nTField~T changes by \nTRefShift{} in $E$ [Eq.~\eqref{eq:E}, $c = 1$], and the errors of \nTFullHamCircuits{} circuits of this molecule other than the strong-coupling circuit by at most \nTFullHamMax{} (SM, Appendix~\ref{app:circuit:compile}).

A device cannot start in the thermal state.
Every proton starts along $+x$ or $-x$, drawn per shot by a measurement at the start of the circuit, which we call the start measurement (SM, Appendix~\ref{app:protocol:circuits}).
Averaged over shots, this is the fully mixed proton state (SM, Appendix~\ref{app:onestep-proof:start}).
The fluorines start along $+x$ in one batch of shots and along $-x$ in a paired batch (SM, Appendix~\ref{app:protocol:circuits}).
The measured value of each batch enters the signal multiplied by its preparation sign, so a constant read-out offset cancels.
All circuits of the device scans conserve the total $z$ component of the two fluorines, so without noise each batch, with its sign, gives a signal proportional to Eq.~\eqref{eq:fid} with the circuit in place of $U$ (SM, Appendix~\ref{app:onestep-proof:start}).
The noiseless signal of a circuit estimates this trace from Haar-random pure initial states of all 16 spins.
For the strong-coupling circuit the mean is over \numword{\nRRefStates} states.
The finite number of states leaves a sampling uncertainty in this mean, estimated as \nRRefSpecErr{} rms in the spectrum, in units of the largest peak of the exact spectrum, and \nRRefStateErr{} per time point in the ratio of device to noiseless signal.

\subsection{Error measure}
\label{sec:system:measure}

We score an FID $F_k$, normalized to $F_0 = 1$, against $r_k$ by
\begin{equation}
E = \frac{\lVert \bm{a}\odot(\hat F - r)\rVert_2}{\lVert \bm{a}\odot r\rVert_2}, \qquad \hat F_0 = 1, \quad \hat F_{k\ge1} = c\,F_k,
\label{eq:E}
\end{equation}
with weights $a_k = h_k\,\ee^{-\beta k/(N_t-1)}$, $h_0 = \tfrac12$, $h_{k\ge1} = 1$ and $\beta = \nTBeta$, which set the linewidth $\Gamma = \beta/(\pi T) = \nTLinewidth$~Hz, where $\odot$ is the element-wise multiplication symbol.
Point 0, the normalization, is not scaled; the complex factor $c$ scales points 1 to $N_t-1$ and minimizes the numerator.
By Parseval's theorem $E$ is also the relative error of the apodized complex spectrum.
The error $E$ is 0 for the exact signal, and at \nTField~T an FID of shot noise alone gives $E=\nRErrNoSignal$ on average (SM, Appendix~\ref{app:protocol:errors}).

Because $c$ is fitted, a loss of signal amplitude common to all time points and a constant phase are absorbed by $c$.
Neither moves a line or changes a relative intensity, and in NMR the phase is removed by zero-order phasing.
The retained fraction measures the amplitude that the device keeps: it is the modulus of the complex factor that maps a circuit's noiseless signal onto its device signal, evaluated at the five time points $k=\nREarlyK$, which were fixed before the scans (SM, Appendix~\ref{app:protocol:errors}).
A value of 1 means that no signal is lost.
At equal shots the shot-noise contribution to $E$ grows as the retained fraction falls, so device values of $E$ for circuits with different retained fractions contain different noise contributions.

For scale, shifting every line of the exact spectrum by $\Gamma/10$ gives, to leading order in the shift, \nTTarget{} in $E$ with $c = 1$.
Sections~\ref{sec:multistep:lowfield} and \ref{sec:multistep} use this construction, recomputed for each field and acquisition length (SM, Appendix~\ref{app:ladder:scoring}), as their accuracy target.

Besides $E$, two tests fixed before the scans are applied to the measured FID: a line test and a splitting test.
We call tests and criteria fixed in writing before the data were taken pre-specified.
The line test counts each of the \nRLinesTotal{} isolated lines of the exact spectrum as detected when the device spectrum exceeds its values at the two valley positions of the exact spectrum beside the line by more than \nRLineErrors{} bootstrap standard deviations.
An isolated line is a maximum of the exact spectrum higher than \nRLineFloor{} of the largest peak, with no other maximum above \nRLineNeighbour{} of the largest peak within one linewidth, that stands at least \nRLineDepth{} of the largest peak above each neighboring valley.
A line that is not detected is not thereby shown to be merged or absent.
The two outermost peaks of the spectrum, which we call the outer peaks, are doublets in the exact spectrum.
The splitting test calls the splitting of an outer peak, a doublet in the exact spectrum, resolved when both maxima appear in the device spectrum and in at least \nRSplitNeeded{} of \nRSplitDraws{} redrawn FIDs, each drawn from normal distributions with the per-point bootstrap standard deviations, independently between time points.
Appendix~\ref{app:protocol:rules} of the SM gives the false-call rates of the two tests (the rates at which a test detects a line or resolves a splitting that the signal lacks).
The \nNLinesTotal{} peaks and \nNPairsTotal{} close peak pairs of Sec.~\ref{sec:onestep:circuit}, counted above \nNLineThresholdPct\% of the largest peak, are used to compare circuits without noise.
On the device they are counted without a pre-specified test.

\section{One step per time point and the strong-coupling circuit}
\label{sec:onestep}

\subsection{Weak-coupling multiplet from one step}
\label{sec:onestep:multiplet}

A product-formula step of length $\tau$ applies one two-qubit factor per homonuclear pair, then the heteronuclear $I^zI^z$ rotations, and the offset rotations close the circuit.
In the frame of Eq.~\eqref{eq:hamiltonian} the Trotter step of Sec.~\ref{sec:intro} is the product formula with a half-step $z$ rotation on each side of every step's two-qubit factors.
Its $z$ rotations are moved to the end of the circuit.
For the same Hamiltonian and order of factors it differs from the first-order Lie-Trotter formula of Refs.~\cite{Burov2024,Burov2025large} only by a half-step $z$ rotation at one end and its inverse at the other.
This difference leaves the trace signal of the two isochronous fluorines unchanged at the same gate count.
The circuits of those references order the factors differently (Sec.~\ref{sec:device:earlier}).
With $M$ steps per time point, $\tau = t_k/M$.

With $M = 1$ the exact-pair step gives exactly the weak-coupling $^{19}$F multiplet,
\begin{equation}
S^{(1)}(t) = \ee^{2\pi\ii\nu_{\mathrm{F}}t}\,\frac12\sum_{f=1,2}\ \prod_{h}\cos(\pi J_{fh}t),
\label{eq:multiplet}
\end{equation}
with $\nu_{\mathrm{F}}$ the fluorine offset and $J_{fh}$ the coupling of fluorine $f$ to proton $h$; neither the proton--proton couplings nor $J_{\mathrm{FF}}$ appear (SM, Appendix~\ref{app:onestep-proof:one}).
By cyclicity of the trace in Eq.~\eqref{eq:fid}, a factor that commutes with $I_\pm$ and stands at the start of the circuit drops out, and with one step every homonuclear pair factor stands there.
The conditions are: one step per time point; a start operator that is the identity on the protons, which the device's $\pm x$ proton states give on average (Sec.~\ref{sec:system:signal}); isochronous fluorines; fluorine--proton couplings of the form $I^zI^z$; pair factors on same-isotope pairs, with all fluorine--proton rotations on one side of them; and $J_{\mathrm{FF}}$ compiled as one two-spin factor at an end of the circuit, as both steps compile it.
Compiling only part of $J_{\mathrm{FF}}$ instead (its $I^zI^z$ part at an end of the circuit or inside the fluorine--proton layer, or its flip-flop part at an end) multiplies Eq.~\eqref{eq:multiplet} by $\cos(\pi J_{\mathrm{FF}}t)$ (SM, Appendix~\ref{app:onestep-proof:ff}).
The Trotter step meets the same conditions and gives the same multiplet.

Against the exact spectrum the trace signal of Eq.~\eqref{eq:multiplet} has $E = \nNOneStepTrace$ (\nNFirstTen{} with $c = 1$).
The circuits' noiseless signals estimate this trace from random initial states (Sec.~\ref{sec:system:signal}) and scatter around it [Fig.~\ref{fig:onestep}(b)]; one exact-pair step gives $E = \nNOnePlainEight$ from \numword{\nRRefStates} states.
These values lie far above the tenth-linewidth scale of Sec.~\ref{sec:system:measure}.

\subsection{Error left by one step: the F--F coupling and the strongly coupled protons}
\label{sec:onestep:misses}

We locate the missing part on a ten-spin model of the two fluorines and the eight protons coupled to them.
In this model the three strongly coupled proton pairs evolve in full, and every other coupling among the eight protons keeps only its $I^zI^z$ part.
Scored with $c = 1$ against the exact 16-spin signal, the weak-coupling multiplet has the error \nNFirstTen.
Scored the same way, adding only $J_{\mathrm{FF}}$ gives \nNFFonly, adding only the proton couplings gives \nNHHonly, and adding both gives \nNBoth.
With every coupling among the eight protons kept in full the last value is \nNBothAll.
Neither addition alone removes the gap, and both together do: the gap is carried jointly by $J_{\mathrm{FF}}$ and the three strongly coupled proton pairs, on which the two CHF protons act as static $z$ fields.

\subsection{The strong-coupling circuit}
\label{sec:onestep:circuit}

The strong-coupling circuit keeps one step per time point and replaces the pair factors of the strongly coupled groups by gates set from the chemical shifts and couplings of the molecule (Fig.~\ref{fig:circuit}; SM, Appendix~\ref{app:circuit:gates}, with the values listed in Appendix~\ref{supp:shifts}).
Appendix~\ref{app:circuit} of the SM begins with a table of the named circuits of this work.
Each strongly coupled proton pair evolves exactly over the time $t_k$ in the $z$ field of the control spins of its gate.
These controls are both fluorines and both CHF protons for the central pair, and its fluorine and its CHF proton for each outer pair.
We call the \numword{\nNWeakGates} couplings of the two CHF protons to their neighboring CH$_2$ protons the weak proton couplings; the methyl couplings are also weak by their coupling ratio but are counted separately.
They enter as exact-pair factors, and their $I^zI^z$ terms enter in part through the fields of the pair gates.
The weak flip-flop gates are the flip-flops of the weak proton couplings.
The circuit also has \nNMethylGates{} methyl gates, which are exact-pair factors of the methyl--outer CH$_2$ couplings.
We call the CHF protons and the protons of the outer CH$_2$ groups the six flanking protons.
The F--F flip-flop is kept only between exactly degenerate levels of the two fluorines and the central CH$_2$ pair, with the six flanking protons held fixed during the F--F gate.
In all other states $J_{\mathrm{FF}}$ acts through its $I^zI^z$ part.
Section~\ref{sec:onestep:recipe} states how this form was chosen.

\begin{figure}[tbp]
\centering
\includegraphics[width=0.95\columnwidth]{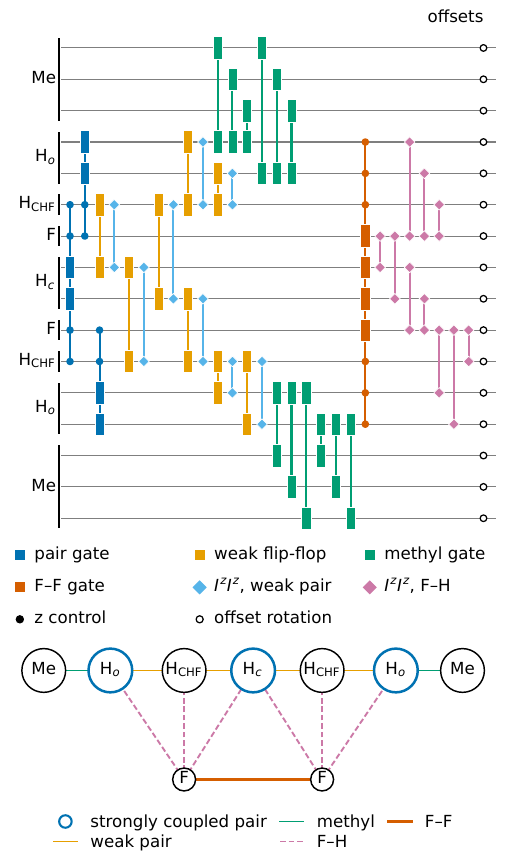}
\caption{The strong-coupling circuit for one time point $t_k$, read left to right; below it, the coupling network of the molecule. Boxes: gates on the qubits of the spins named on the left (F, fluorines; H$_c$, central CH$_2$ protons; H$_o$, outer CH$_2$ protons; H$_{\mathrm{CHF}}$, CHF protons; Me, methyl protons); filled dots: qubits read as $z$ controls. Of the \nNGates{} gates, the first three (three columns) evolve their pair over $t_k$ in the $z$ field of their controls; each of the \nNWeakGates{} weak proton couplings (CHF to neighboring CH$_2$ protons) follows as two gates on its two qubits (SM, Appendix~\ref{app:circuit:gates}), then the \nNMethylGates{} methyl gates, exact-pair factors of the methyl--outer CH$_2$ couplings. The fluorine--fluorine gate acts on ten qubits: it can flip F and H$_c$ (boxes) and reads the six flanking protons, H$_o$ and H$_{\mathrm{CHF}}$, as $z$ controls (dots; action in the text). The \nNFHGates{} fluorine--proton $I^zI^z$ rotations close the circuit, followed by offset rotations not counted among the gates.}
\label{fig:circuit}
\end{figure}

\begin{figure}[tbp]
\centering
\includegraphics[width=0.95\columnwidth]{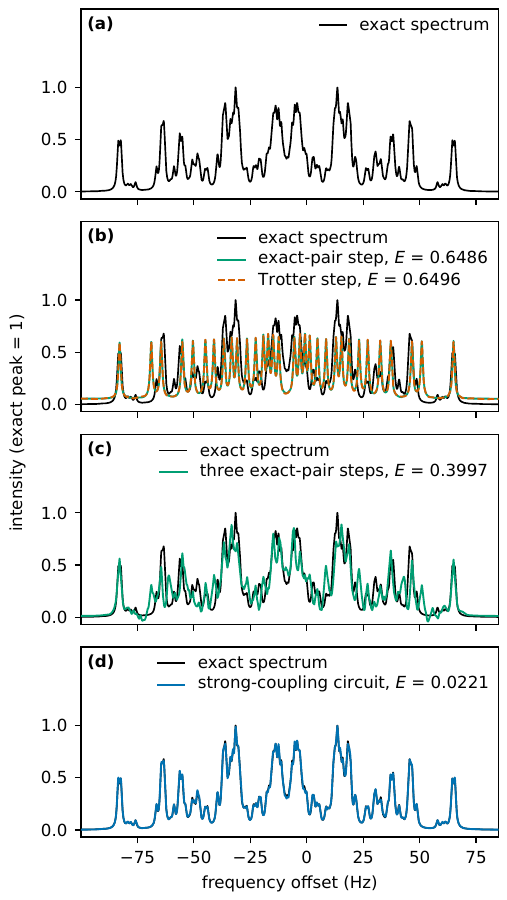}
\caption{$^{19}$F spectra without noise, each with the exact spectrum in black; $E$ is the error of Eq.~\eqref{eq:E}. Circuit signals estimate the trace from random initial states of all 16 spins (Sec.~\ref{sec:system:signal}). (a) Exact spectrum. (b) One exact-pair step and one Trotter step per time point, overlaid: both estimate the trace signal of the weak-coupling multiplet, Eq.~\eqref{eq:multiplet} ($E = \nNOneStepTrace$); the curves, means over \numword{\nNRandomStates} states, give $E = \nNOneExact$ and \nNOneTrotter. (c) Three exact-pair steps per time point in the grouped palindromic order of factors (Sec.~\ref{sec:multistep:order}), $E = \nNPlainThreeBest$. (d) The strong-coupling circuit, $E = \nNRecord$, reproduces \nNRecordLines{} of the \nNLinesTotal{} peaks of (a). Spectra: real part of the Fourier transform of the apodized FID (linewidth $\Gamma = \nTLinewidth$~Hz) against the offset from the $^{19}$F reference. Circuit curves show $\hat F$ of Eq.~\eqref{eq:E}: the fitted factor $c$ scales points 1 to $N_t-1$ and point 0 stays at 1, which lifts the spectral baseline where $|c| < 1$, as in (b).}
\label{fig:onestep}
\end{figure}

Without noise the strong-coupling circuit gives $E = \nNRecord$ (Fig.~\ref{fig:onestep}, Table~\ref{tab:errors}).
This value includes the sampling uncertainty of the mean over \numword{\nRRefStates} random initial states (Sec.~\ref{sec:system:signal}), \nNRecordSampling{} in quadrature on average, estimated from the spread of the single-state signals; with it removed, the error of the circuit's trace signal is estimated as \nNRecordTrace{} (jackknife standard deviation over the states \nNRecordTraceSD).
The circuit reproduces \nNRecordLines{} of the \nNLinesTotal{} peaks of the exact spectrum higher than \nNLineThresholdPct\% of its largest.
It resolves \nNRecordPairs{} of the \nNPairsTotal{} close peak pairs of the exact spectrum.
Each of its circuits run on the device has \nRCZMin{} to \nRCZMax{} two-qubit controlled-Z (CZ) gates (Sec.~\ref{sec:device:protocol}).
To compare the costs of the circuits of this section before the qubits of the device runs were chosen, we also routed them on another set of \nRQubitCount{} qubits of the device, which we call the second qubit set (SM, Appendix~\ref{app:circuit:compile}); there the strong-coupling circuit has \nNRecordCZmin{} to \nNRecordCZmax{} CZ gates per time point.
A peak counts as reproduced when the circuit's spectrum has a maximum above \nNCircFloorPct\% of the exact spectrum's largest peak within \nNLineTolerance~Hz of it, and a close peak pair, two neighboring peaks less than \nNPairLimit~Hz apart, counts as resolved when the circuit's spectrum has two separate maxima above that floor within \nNLineTolerance~Hz of them.

Without the gates of the strong-coupling circuit, the best exact-pair circuit with at most three steps per time point has three steps in the grouped palindromic order of the factors (Sec.~\ref{sec:multistep:order}) and gives $E = \nNPlainThreeBest$ at \nNPlainThreeBuiltCZMin{} CZ gates per time point on the device qubit set.
None of the \nNStoredPlain{} exact-pair circuits without these gates computed with up to eight steps, in the four orders of Sec.~\ref{sec:multistep:order}, comes below \nNBestStored{} (SM, Appendix~\ref{app:ladder:orders}).

The weak flip-flop gates and the methyl gates act on protons only; they follow from the chemical shifts and couplings and were in the circuit before their effect on the 16-spin signal was computed.
Without them, the circuit's noiseless signal changes by \nNLabelRms{} rms and at most \nNLabelMax{} over the FID (\numword{\nNRemovalStates} random initial states; differences of two FIDs normalized to 1 at $t = 0$, over the \nRTimePoints{} time points $t > 0$, without apodization or fitted factor, so not errors $E$).
Without noise, what the strong-coupling circuit adds to the weak-coupling multiplet therefore comes from its pair gates and its F--F gate.
We kept these gates on the device, at an average cost of \nNDropCZDiffMean{} CZ gates per circuit after routing on the device qubits (SM, Appendix~\ref{app:circuit:compile}), so that the circuit that ran acts on all 16 spins and has no spins with conserved $z$ components, a kind of circuit we excluded from the device (Sec.~\ref{sec:multistep:lowfield}).
In the circuit without these gates, which we call the conserved-$z$ circuit, \numword{\nNLabelProtons} protons keep their $z$ components: the two CHF protons and the six methyl protons.
We call them conserved-$z$ protons; they act on the other spins only as static $z$ fields (SM, Appendix~\ref{app:circuit:gates}).

\begin{table*}[tb]
\caption{Errors of the computed and measured $^{19}$F FIDs against the exact spectrum. $M$: product-formula steps per time point. Indented rows: the strong-coupling circuit under the noise model of Sec.~\ref{sec:limits}, built from the calibration data read before scan~1, and on the device (scans 1 to 4, the pre-specified analysis, and the mean of all \numword{\nRPPasses} scans). $E$: Eq.~\eqref{eq:E}, one complex factor $c$ fitted. Lines: isolated lines of the exact spectrum detected; splittings: splittings of the outer peaks resolved; noiseless entries (italics) count a line as detected when the spectrum is higher at the line than at both valley positions, device entries use the tests of Sec.~\ref{sec:system:measure}. CZ: two-qubit gates per circuit after routing on the device qubit set, range over time points. Appendix~\ref{app:protocol:errors} of the SM lists all rows with routings, errors for a fixed factor, retained fractions and single scans.}
\label{tab:errors}
\begin{ruledtabular}
\begin{tabular}{lccccc}
Circuit & $M$ & CZ, device qubits & $E$ & Lines (of \nNLinesExact) & Splittings (of \nNSplitExact) \\
\colrule
One step, exact-pair or Trotter\footnotemark[1] & 1 & \nSCZBOneMin & \nNOneStepTrace & \textit{\nNLinesOneExact} & \textit{\nNSplitOneExact} \\
Three exact-pair steps\footnotemark[2] & 3 & \nNPlainThreeBuiltCZMin & \nNPlainThreeBest & \textit{\nNLinesPlainThreeBest} & \textit{\nNSplitPlainThreeBest} \\
Strong-coupling circuit & 1 & \nRCZMin--\nRCZMax & \nNRecord & \textit{\nNLinesRecord} & \textit{\nNSplitRecord} \\
\quad noise model\footnotemark[3] & 1 & \nRCZMin--\nRCZMax & $\nMErr\pm\nMErrSE$ & -- & -- \\
\quad \textbf{device, scans 1 to 4}\footnotemark[4] & 1 & \textbf{\nRCZMin--\nRCZMax} & {\boldmath$\nRErrFour\pm\nRErrFourSE$} & \textbf{\nRLines} & \textbf{\nRSplitFixed} \\
\quad device, \nRPPasses{} scans\footnotemark[5] & 1 & \nRCZMin--\nRCZMax & $\nRPErr\pm\nRPErrSE$ & \nRPLines & 2 \\
\end{tabular}
\end{ruledtabular}
\footnotetext[1]{Value of the trace signal of Eq.~\eqref{eq:multiplet}, the same for both steps (SM, Appendix~\ref{app:onestep-proof:one}). The CZ count is that of the Trotter step as built for scan~5; the exact-pair step has one two-qubit unitary per pair as well.}
\footnotetext[2]{Grouped palindromic order of the factors, built on the device qubit set. The pair factors of the first step cannot change the noiseless trace signal (SM, Appendix~\ref{app:onestep-proof:several}).}
\footnotetext[3]{Uncertainty: spread over draws of independent noise per time point, with the standard deviations of the mean over noise trajectories (SM, Appendix~\ref{app:noise}).}
\footnotetext[4]{Pre-specified analysis (Sec.~\ref{sec:device:spectrum}). Uncertainty: one bootstrap standard deviation over shots within jobs, which leaves out changes between scans.}
\footnotetext[5]{Scans 1 to 4 and scan~5, which was pooled with them after its own result was known (Sec.~\ref{sec:device:protocol}); uncertainties as in note d.}
\end{table*}

\subsection{Construction of the strong-coupling circuit from the chemical shifts and couplings}
\label{sec:onestep:recipe}

Three elements of the strong-coupling circuit follow from the chemical shifts and couplings alone: which pairs are strongly coupled [stage (i) below], the pair gates with their controls, and the gates of the remaining proton couplings, though not their place in the circuit [stage (ii)].
The criteria of stages (i) and (ii) were written down after a search over conditioned one-step circuits, scored against the exact spectrum, had first found the pair gates.
Two elements do not follow from the chemical shifts and couplings alone: which flip-flops the F--F gate keeps [stage (iii)], and the order of the pair gates, the F--F gate and the fluorine--proton rotations.
The first was chosen among seven candidate gates by their scores without noise and their two-qubit-gate counts; the second was found in that search.

Under the conditions of Sec.~\ref{sec:onestep:multiplet} the pair factors of a one-step product-formula circuit stand at its start and drop out of the trace signal, and a factor applied last that maps $I_+$ onto a multiple of itself, such as the offset rotations, adds only a phase (SM, Appendix~\ref{app:onestep-proof:lemmas}); both properties were known before these gates were built.
A one-step circuit must therefore spend its two-qubit budget where Sec.~\ref{sec:onestep:misses} finds the error that one step leaves.

Stage (i) classifies every same-isotope pair by its coupling ratio $\alpha_{ij}$ of Sec.~\ref{sec:system:molecule}, infinite for isochronous pairs: pairs with ratios of order 1 are strongly coupled, pairs with small ratios weakly coupled.
Magnetically equivalent spins form one unit, because their internal coupling commutes with the Hamiltonian; an isochronous pair whose two spins couple unequally to some other spin is not magnetically equivalent and counts as strongly coupled.
Here the ratios separate, the smallest strong ratio being \nTAlphaStrong{} and the largest weak ratio \nTAlphaWeak, so no threshold is needed; one would be needed where the ratios do not separate.
The three CH$_2$ pairs are therefore strongly coupled, and the two CHF protons act on them as static $z$ fields.
The weakly coupled pairs are the weak proton couplings of Sec.~\ref{sec:onestep:circuit} and the \nNMethylGates{} couplings of methyl to outer CH$_2$ protons.
The two fluorines are isochronous and couple unequally to the CHF and CH$_2$ protons, so they are a strongly coupled pair as well; their gate is the subject of stage (iii).

Stage (ii) is the pair gates of Sec.~\ref{sec:onestep:circuit}.
Their controls are the spins that couple unequally to the two protons of the pair.
A control's $z$ value changes the difference of the fields on the pair, and this difference with the pair's coupling sets its zero-quantum evolution.
Because the gate conserves the $z$ components of its controls, it is a block of exact pair evolutions, one per control setting.
For an isolated pair in the field of static spins it is the exact propagator for any time $t_k$.
For each control, the mean of its couplings to the two protons commutes with the pair's evolution and is applied outside the gate as $I^zI^z$ terms; only the difference of the two couplings enters the gate.
For a pair $e = (i,j)$ the gate is, in the interaction frame of the pair's offsets,
\begin{equation}
\begin{split}
G_e(t_k) = \sum_{\bm\mu}\,&|\bm\mu\rangle\langle\bm\mu|\otimes\ee^{\ii H_Z^{(e)}t_k}\exp\Big\{-\ii t_k\Big[H_Z^{(e)} + H_e\\
&+ \pi\sum_l (J_{il}-J_{jl})\,\mu_l\,(I_i^z - I_j^z)\Big]\Big\},
\end{split}
\label{eq:pairgate}
\end{equation}
with $\bm\mu$ the $z$ values $\mu_l = \pm\tfrac12$ of the controls $l$, and with $H_Z^{(e)}$ and $H_e$ the offset terms of the two spins and their coupling term in Eq.~\eqref{eq:hamiltonian}.
Each fluorine--proton coupling of a CH$_2$ pair thus acts once: the difference of a fluorine's couplings to the two protons enters the pair gate, their mean the $I^zI^z$ rotations, and the F--F gate applies neither.
The methyl protons are not controls: they couple with equal constants to the two protons of an outer pair and leave the difference of the fields unchanged (SM, Appendix~\ref{app:circuit:gates}).
The remaining proton couplings enter as exact-pair factors, placed after the gates conditioned on the fluorines and before the gates that couple their spins to the fluorines, so that none stands at an end of the circuit, where it would drop out of the signal.
This placement is a choice made without comparison with the exact spectrum; the construction procedure described below places these gates at the start instead.

Stage (iii), the gate on the two fluorines, does not follow from the chemical shifts and couplings alone.
We call the two fluorines and the central CH$_2$ pair, with all couplings among them except $J_{\mathrm{FF}}$, the core.
The criterion of stage (iii) works on the core and keeps the flip-flop, of strength $J_{\mathrm{FF}} = \nTJFF$~Hz, only between exactly degenerate core levels.
We call this the exact-degeneracy criterion; it needs no adjustable threshold.
The F--F gate is
\begin{equation}
G_{\mathrm{FF}}(t_k) = \exp\big[-\ii t_k\big(2\pi J_{\mathrm{FF}}I_1^zI_2^z + V_0\big)\big],
\label{eq:ffgate}
\end{equation}
where 1 and 2 label the fluorines and $V_0$ is the part of their flip-flop $2\pi J_{\mathrm{FF}}(I_1^xI_2^x + I_1^yI_2^y)$ that connects exactly degenerate core levels, at fixed $z$ values of the six flanking protons.
The flanking protons detune the fluorine flip-flop through the differences of their couplings to the two fluorines.
By the symmetry of the spin system that exchanges the two halves of the chain, the difference of their fields on the two fluorines vanishes exactly when the flanking protons that this symmetry exchanges carry equal $z$ values, in \numword{\nNCoreStates} of the $2^6$ flanking-proton states (numerically it is at most \nNCoreResidual~Hz; SM, Appendix~\ref{app:circuit:ff}).
The next smallest detuning is \nNCoreDetune~Hz.
Among the pairs of levels that the gate leaves out are strongly mixed pairs, whose coupling of \nNCoreCoupling~Hz exceeds that detuning; they occur in \numword{\nNCoreClassTwo} other flanking-proton states.
Holding the flanking protons fixed is the criterion's approximation: the outer CH$_2$ pairs are strongly coupled, so the molecule does not conserve their $z$ components.

Guided by the scores, we conditioned the F--F gate on all six flanking protons instead of the two CHF protons only, and chose which flip-flops it keeps among seven candidates scored without noise at 16 spins, by the error with $c = 1$, the peaks and close peak pairs of Sec.~\ref{sec:onestep:circuit} and the two-qubit-gate count (SM, Appendix~\ref{app:circuit:history}).
We arrived at the circuit in the following order:
\begin{enumerate}
\item An earlier search scored conditioned one-step circuits against the exact spectrum and first found the pair gates and the remaining order of the gate list; one of its first circuits, with the F--F gate conditioned on the two CHF protons only, has the error \nNCandAErr{} with $c = 1$ without noise at 16 spins.
\item After these first scores and before the other candidate F--F gates were scored, we wrote down the construction procedure described below, to which the classification of stage (i) and the criterion for the controls of stage (ii) belong.
The idea that the F--F flip-flop acts where the proton states leave the two fluorines near resonance was written down before any candidate built on it was scored, and the exact-degeneracy criterion after other candidates had been scored against the exact spectrum.
\item When the gate was chosen, all seven candidates had been scored on the same \numword{\nRRefStates} random initial states.
The chosen gate had the lowest error, and no candidate reproduced more peaks or resolved more close peak pairs; for every one of these states taken alone, each of \numword{\nNCandOthersHigher} other candidates has a higher error than the chosen gate.
The remaining candidate also keeps the flip-flops whose coupling exceeds their detuning; we call this selection the extended criterion.
At that time it had been scored at 16 spins only in a first version, in which its fluorine offset rotations were misplaced; that version had the error \nNCandEAsBuiltErr{} and the same peak and pair counts as the chosen gate.
The version with these rotations placed correctly had then been scored on ten spins only, with the lower error given below.
We excluded the gate of the extended criterion because it reproduced no more peaks and resolved no more close peak pairs than the chosen gate, at about \nNTenCZ{} more routed CZ gates on average on the second qubit set (\nNCandECZMean{} against \nNRecordCZmean).
\item After the device runs we scored the version with the rotations placed correctly at 16 spins: its error is lower than that of the chosen gate, \nNCandEErr{} against \nNRecordUnity{} (comparison state by state: SM, Appendix~\ref{app:circuit:history}).
It reproduces \nNCandELines{} peaks and resolves \nNCandEPairs{} close peak pairs, against \nNRecordLines{} and \nNRecordPairs{} with the chosen gate, and its routed CZ counts are those of the first version.
\end{enumerate}
Against the exact signal of the ten spins of Sec.~\ref{sec:onestep:misses} with every coupling in full, the strong-coupling circuit has the error \nNTenRecord{} with $c = 1$, and two circuits with other gates give a lower one.
The first uses the gate of the extended criterion with its offset rotations placed correctly (\nNTenE).
The second uses an exact joint gate on the core with all six flanking protons at fixed $z$ values (\nNTenJoined), a gate that is not one of the seven candidates.
Neither reproduces more peaks or resolves more close peak pairs there.

Stages (i) and (ii) show that the same pair gates can be obtained from the chemical shifts and couplings alone.
The construction procedure gives every strongly coupled group of spins one exact gate, conditioned on the neighboring spins that couple unequally to the members of the group, and joins two groups in one gate when the field that one receives from the other is comparable to its own splittings.
Here the two fluorines, a strongly coupled pair by stage (i), are joined with the central CH$_2$ pair into one exact gate on the four spins of the core, $J_{\mathrm{FF}}$ included.
The circuit that ran differs from the procedure's circuit: it has the central-pair gate of stage (ii) and the fluorine gate of stage (iii) in place of the procedure's core gate.
The procedure's own one-step circuit was built: before routing, the best exact compilation found has \nNProcCX{} controlled-NOT gates, against the \nNCoreLogicalCZ{} CZ gates of the circuit that ran (SM, Appendix~\ref{app:circuit:compile}).
The two counts come from different compilations, the best exact compilation found against a gate-by-gate count, and from different sets of time points.
Without noise and restricted to the ten spins, the procedure's circuit has the error \nNTenProc{} with $c = 1$ against the exact ten-spin signal with all couplings, where the strong-coupling circuit has \nNTenRecord.
The circuit that ran gives up this accuracy for about a sixth of the gates.

The gates are exact evolutions of the strongly coupled groups, so the construction extends only to groups that can be solved classically.
The cost of a conditioned gate grows with the number of its controls.
Nothing in the construction bounds that number beyond the short range of the scalar couplings.
That range is known from chemistry.
The decompositions built for the core gate of that construction procedure, tested with six conditioning spins, are multiplexed over the states of the conditioning spins and about double in size with each further conditioning spin.
The classification itself depends on the field, because offset differences scale with it while couplings do not (Sec.~\ref{sec:multistep:lowfield}).

\subsection{One step per time point at lower field}
\label{sec:multistep:lowfield}

For this molecule, acquisition time and linewidth, the strong-coupling circuit meets the accuracy target of Sec.~\ref{sec:system:measure} without noise down to \nTFieldCrossHigh~T and misses it from \nTFieldCrossLow~T down (SM, Appendix~\ref{app:lowfield:noiseless}).
The error compared with the target here has no fitted factor: for a circuit it is the relative $L^2$ error $\varepsilon_{\mathrm{tr}}$ of the apodized mean signal of \nLFieldStates{} random initial states against the exact trace signal, and for a model the same error of the model's exact trace signal (SM, Appendices~\ref{app:ladder:scoring} and \ref{app:lowfield:noiseless}).
The strong-coupling circuit's gate list is the one fixed at \nTField~T, each gate evaluated with the offsets of the lower field and the couplings unchanged; so evaluated, it also ran on the device at \nLowFieldHigh{} and \nLowFieldLow~T (Sec.~\ref{sec:device:lowfield}).
As the field falls, the coupling ratio $\alpha$ of methyl to outer CH$_2$ protons grows from at most \nTAlphaWeak{} at \nTField~T to \nTAlphaMethylTwo{} at \nTFieldTwo~T and \nTAlphaMethylOne{} at \nTFieldOne~T.
At \nTFieldTwo~T the circuit's error is close to the error of an exactly solved model in which the CHF and methyl protons are conserved-$z$ protons; that error is \nLLabelRatioTwo{} times the target.
If the methyl protons of the model are not held as conserved-$z$ protons, its error at \nTFieldTwo~T is \nLDynRatioTwo{} times the target (SM, Appendix~\ref{app:lowfield:noiseless}).

The methyl-coupled variant is the strong-coupling circuit without its \nNWeakGates{} weak flip-flop gates and \nNMethylGates{} methyl gates.
In it, each outer CH$_2$-pair gate is replaced by an effective pair gate that is conditioned also on the $z$ states of the three methyl qubits and is built at each field (SM, Appendix~\ref{app:lowfield:noiseless}).
For each $z$ state of the methyl protons the pair evolves under the block of that state in the Hamiltonian of the pair and its methyl group, brought into blocks of fixed methyl $z$ components by an exact block diagonalization.
The gate leaves out the $I^zI^z$ part of the couplings to the methyl group, which is equal for the two protons and does not change the $^{19}$F signal.
Its eigenstates keep the methyl $z$ components fixed, so it also leaves out the mixing of methyl states by these couplings.
The variant conserves the $z$ components of \numword{\nLadMethylZ} protons, the two CHF protons and the six methyl protons.
Without noise it meets the target down to \nTFieldOneHalf~T.

We excluded two kinds of circuit from the device: product circuits, and circuits in which spins keep conserved $z$ components.
The signal of such a circuit is a product of the signals of smaller circuits or a sum over small symmetry blocks, so it splits into smaller independent problems.
We wanted the device to run a circuit that acts on all 16 spins as one problem (SM, Appendix~\ref{app:lowfield:noiseless}).
The methyl-coupled variant ran on the device as an exception to this exclusion (Sec.~\ref{sec:device:lowfield}).

\section{Experiment on the device}\label{sec:device}

\subsection{Protocol}\label{sec:device:protocol}
The strong-coupling circuit of Sec.~\ref{sec:onestep} ran on \nRQubitCount{} qubits of the superconducting processor \texttt{ibm\_boston} (IBM Heron~r3)~\cite{IBMQuantum2026}.
These qubits were the first of \nRGroups{} candidate groups ranked by the predicted no-error probability of the circuit, the product of the process fidelities of the error channels of its gates and idle periods.
The prediction used the device's calibration data read before the first scan (SM, Appendix~\ref{supp:protocol}).

A scan is one run of all \nRCircuitsPass{} circuits, with the X and Y read-outs (the real and imaginary parts of the fluorine signal) at every time point.
The circuits were assigned at random, anew in every scan, over \nRJobsPass{} jobs (batches of circuits submitted to the device queue) per scan in scans 1 to 4 and over \nSJobs{} jobs, shared with two baselines, in scan~5.
The measured FID is the mean of the scans.
Each circuit of scans 1 to 4 has \nRCZMin{} to \nRCZMax{} CZ gates.
Scans 1 to 4 took \nRExecAll{} shots in all, and the jobs of scan~5, shared by three circuits, \nSExecAll.
The circuits ran with decoupling pulses, without gate twirling and without read-out correction; Appendix~\ref{app:protocol:circuits} of the SM lists the settings and gives the reasons for leaving out twirling and read-out correction.

Scans 1 to 4 ran in one session and are the pre-specified analysis.
Scan~5 ran later on the same qubits with the same circuits.
The decisions to run further scans were taken with the results of the earlier scans in view, and we decided to pool all \numword{\nRPPasses} scans after the result of scan~5 was known (SM: chronology in Appendix~\ref{app:protocol:session}, changes of protocol in Appendix~\ref{app:protocol:rules}).
One change of the analysis protocol was made after scan~1 had been analyzed and before any data of scan~2: it kept the compiled circuits and the read-out mode of scan~1, added two diagnostics that enter no reported value and changed procedural steps, and changed no analysis and no threshold.
Analyses defined after the device data are marked as such where they are reported (Secs.~\ref{sec:device:spectrum}, \ref{sec:device:lowfield} and \ref{sec:limits}).
Unless stated otherwise, uncertainties are standard deviations of a block bootstrap over the shot index inside each job.
They cover shots within jobs, not changes of the device between jobs or scans, so the single-scan values and the standard deviation of the mean over scans are given as well.
On synthetic scans (the noiseless signal times one constant retained fraction, plus shot noise) the deviations of the signal from its true value were, in root mean square, \nRBootLowOne\% larger than the per-point bootstrap standard deviations for one scan and \nRBootLowFour\% larger for four (SM, Appendix~\ref{app:protocol:errors}); the one-scan value is the factor \nSInflate{} of Sec.~\ref{sec:device:session}.

\subsection{Device spectrum, error and line tests}\label{sec:device:spectrum}
Scans 1 to 4 give $E=\nRErrFour\pm\nRErrFourSE$, all \numword{\nRPPasses} scans [\nRPExec{} shots, Fig.~\ref{fig:device}(a)] give $E=\nRPErr\pm\nRPErrSE$, and the noiseless circuit gives \nNRecord.
Single scans give \nRErrPassOne, \nRErrPassTwo, \nRErrPassThree{} and \nRErrPassFour{} (scans 1 to 4) and \nRPErrPassFive{} (scan~5; SM, Appendix~\ref{app:protocol:session}).

The device retains a little more than half of the strong-coupling circuit's noiseless signal: the retained fraction is \nRKeptFiveRound~$\pm$~\nRKeptFiveSpread{} for scans 1 to 4 and \nRPKeptEarly~$\pm$~\nRPKeptEarlySpread{} for all \numword{\nRPPasses} scans, with the standard deviation of the mean over scans as uncertainty (SM, Appendix~\ref{app:protocol:errors}).
For each of scans 1 to 4 the retained fraction at the five time points lies inside the acceptance band \nRKeptBand{} fixed for it before the first scan; this is the first of the three pre-specified analyses (SM, Appendix~\ref{app:protocol:errors}).
Because the device loses nearly half of the signal, $E$ with the fixed factor $c=1$ is large: scans 1 to 4 give \nRErrNoFitOne~$\pm$~\nRErrNoFitOneSpread, with the standard deviation of the mean over scans as uncertainty (SM, Appendix~\ref{app:protocol:errors}).
We defined this value after the device data were taken (SM, Appendix~\ref{app:protocol:rules}).

Part of $E$ is common to independent scans and is not reduced by averaging more of them: for scans 1 to 4 it is \nRErrFloor~$\pm$~\nRErrFloorSE{} (an estimate defined after the device data; SM, Appendix~\ref{app:protocol:errors}).
Scan~5 retained more signal than any of scans 1 to 4 and had the lowest single-scan error, so part of the fall of $E$ from \nRErrFour{} to \nRPErr{} is due to this scan (SM, Appendix~\ref{app:protocol:errors}).

By the line test (Sec.~\ref{sec:system:measure}), scans 1 to 4 detect \nRLines{} of the \nRLinesTotal{} isolated lines (\nRLinesFourSeedsMin{} with four of five other sets of bootstrap draws, \nRLinesFourSeedsMax{} with the fifth).
All \numword{\nRPPasses} scans detect \nRPLines{} with each of \numword{\nRPLinesSeeds} sets of draws.
Appendix~\ref{app:protocol:counts} of the SM gives the lines near the threshold and the line counts of synthetic scans with shot noise only.

\begin{figure}[tbp]
\includegraphics[width=0.95\columnwidth]{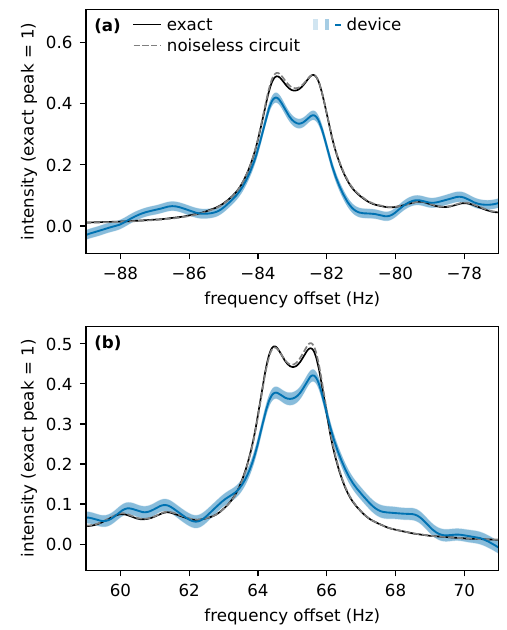}
\caption{The outer peaks of the device spectrum of all \numword{\nRPPasses} scans, at $\nRPeakLeft$~Hz (a) and \nRPeakRight~Hz (b), enlarged from Fig.~\ref{fig:device}(a); the two maxima of each exact doublet are \nTOuterSep~Hz apart.
Curves: exact spectrum; noiseless spectrum of the strong-coupling circuit; device spectrum with two bands that overlap at this scale, one bootstrap standard deviation over shots within jobs (inner) and that standard deviation times $\lambda=\nRPLambda$, from the spread between the scans (outer; SM, Appendix~\ref{app:protocol:spread}).
The splitting test resolves both doublets, in \nRPSplitLeft{} and \nRPSplitRight{} of \nRSplitDraws{} redrawn FIDs without $\lambda$ and in \nRPSplitLeftLambda{} and \nRPSplitRightLambda{} with it (threshold in Sec.~\ref{sec:system:measure}); scans 1 to 4, the pre-specified analysis, resolve (a) only, and (b) is resolved by scan 4 alone and by scan 5 alone, and by none of scans 1 to 3 alone.
Units and fitted factor as in Fig.~\ref{fig:device}.}
\label{fig:outer}
\end{figure}

The splitting test concerns the two outer peaks.
Each is a doublet in the exact spectrum, with maxima \nTOuterSep~Hz apart, and has one maximum when $J_{\mathrm{FF}}=\nTJFF$~Hz is set to zero and nothing else is changed.
The doublets therefore come from the fluorine--fluorine coupling.
Scans 1 to 4 resolve the splitting of the outer peak at $\nRPeakLeft$~Hz but not that at \nRPeakRight~Hz (\nRPSplitRightFour{} of \nRSplitDraws{} redrawn FIDs; threshold in Sec.~\ref{sec:system:measure}), which is no evidence that the peak is unsplit.
All \numword{\nRPPasses} scans resolve both (Fig.~\ref{fig:outer}).

The uncertainties of both tests leave out changes between scans.
After the data were taken we defined a variant of both tests in which all uncertainties are multiplied by a scan-to-scan factor $\lambda$, obtained from the spread between the scans; $\lambda=\nRPLambda$ (SM, Appendix~\ref{app:protocol:spread}).
With $\lambda$ all \numword{\nRPPasses} scans detect the same \nRPLinesLambda{} lines and resolve both splittings; scans 1 to 4, with the corresponding factor \nRPassFactor{} from their own spread, detect \nRLinesPass{} lines and resolve \numword{\nRSplitPass} splitting.
Without a pre-specified test, the device spectrum of all \numword{\nRPPasses} scans also reproduces \nRPMaxima{} of the \nNLinesTotal{} peaks of the exact spectrum, against \nRPMaximaChance{} expected by chance, and resolves \nRPPairsResolved{} of the \nNPairsTotal{} close peak pairs of the exact spectrum (SM, Appendix~\ref{app:protocol:counts}).

\subsection{Scan 5 and two baselines}\label{sec:device:session}
In the jobs of scan~5 two baselines ran with the strong-coupling circuit; we call them the one-step Trotter circuit and the three-step circuit.
The one-step Trotter circuit is one Trotter step per time point (Sec.~\ref{sec:onestep:multiplet}).
The three-step circuit is three exact-pair steps per time point in the grouped palindromic order of Sec.~\ref{sec:multistep:order}.
We chose it with the exact spectrum at hand: among the exact-pair circuits without the gates of the strong-coupling circuit and within that circuit's two-qubit gate count, it has the lowest noiseless error.
Both baselines were pre-specified.
They have fewer two-qubit gates than the strong-coupling circuit: \nSCZBOneMin{} CZ gates (one-step Trotter circuit) and \nSCZBTwoMin{} (three-step circuit) against \nSCZRepeatMin{} to \nSCZRepeatMax{} (SM, Appendix~\ref{app:protocol:circuits}).

Each circuit ran as one scan, in the same jobs and on the same qubits, which had been chosen for the strong-coupling circuit (SM, Appendix~\ref{app:protocol:session}), with equal shots per time point; each is scored with its own fitted complex factor.
The uncertainties of $E$ and of the differences $D$ defined below are multiplied by \nSInflate.
This factor was pre-specified for scan~5 from synthetic single scans (SM, Appendix~\ref{app:protocol:session}) and is distinct from the factor $\lambda$ of Sec.~\ref{sec:device:spectrum}.
On the device they give $E=\nSErrRepeat\pm\nSErrRepeatSE$, $\nSErrBOne\pm\nSErrBOneSE$ and $\nSErrBTwo\pm\nSErrBTwoSE$, with retained fractions of \nSKeptRepeat~$\pm$~\nSKeptRepeatSE, \nSKeptBOne~$\pm$~\nSKeptBOneSE{} and \nSKeptBTwo~$\pm$~\nSKeptBTwoSE{} (bootstrap standard deviations without the factor \nSInflate).
The one-step Trotter circuit's device $E$ equals its noiseless $E$, \nSNoiselessBOne, within the uncertainty.
At the five time points the three-step circuit retains more of its noiseless signal than the strong-coupling circuit, although it has only somewhat fewer two-qubit gates; the difference comes from the first time point (Sec.~\ref{sec:limits}).

The pre-specified comparison uses the difference $D$ of a baseline's $E$ and the strong-coupling circuit's, computed inside each bootstrap resample.
The strong-coupling circuit counts as closer when $D$ exceeds \nSThreshold{} times its uncertainty.
We find $D=\nSDeltaBOne\pm\nSDeltaBOneSE$ for the one-step Trotter circuit and $D=\nSDeltaBTwo\pm\nSDeltaBTwoSE$ for the three-step circuit, so by this comparison the strong-coupling circuit is closer to the exact spectrum than either baseline.
Each $D$ is the difference of two measured values of one scan and compares the circuits as they ran on the device.
The comparison applies under these conditions only and does not extend to other orders, step counts or molecules.
Figures~\ref{fig:device}(b) and \ref{fig:device}(c) show the baselines' spectra.
Appendices~\ref{app:protocol:session} and \ref{app:noise:baselines} of the SM give the full analysis of scan~5 and the retained fractions of the three circuits under the noise model.

\begin{figure*}[tbp]
\includegraphics[width=0.95\textwidth]{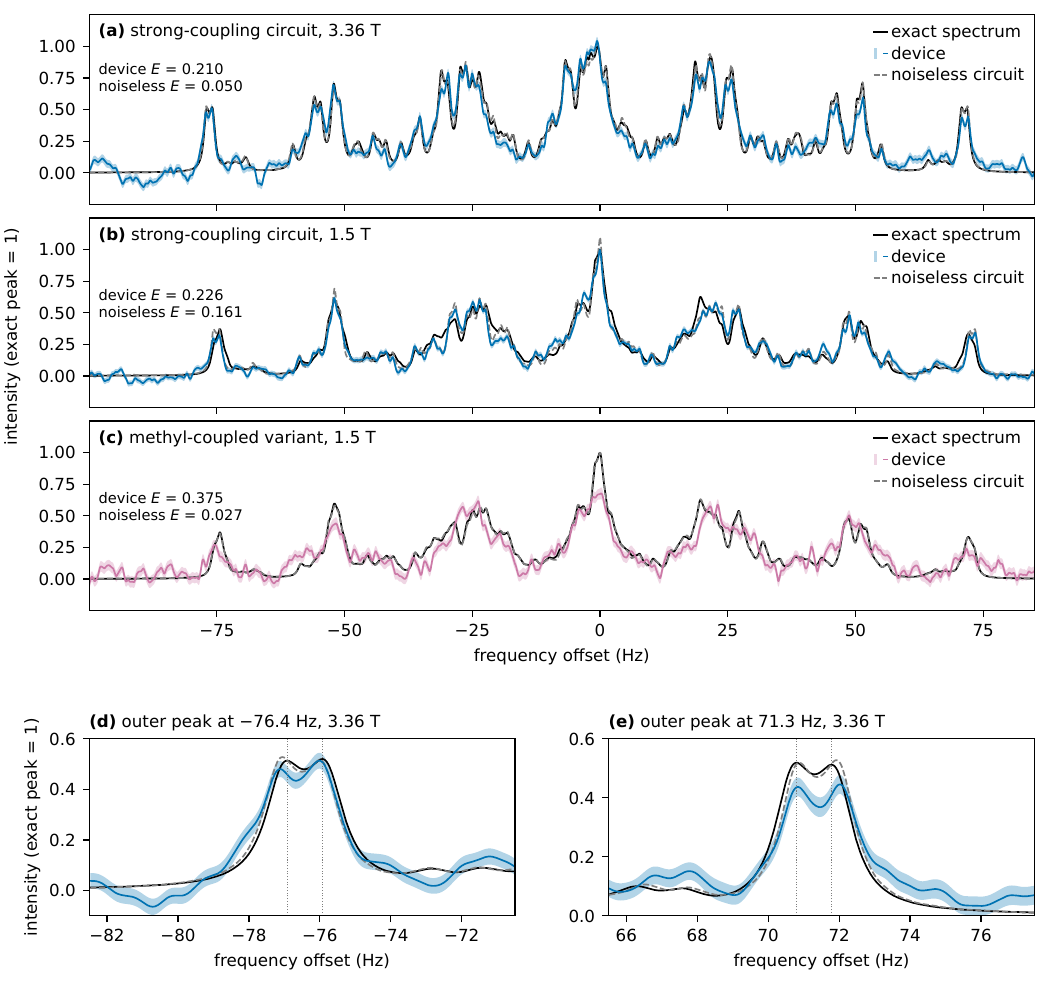}
\caption{Device spectra of the scans at lower field, one scan of each circuit: (a) the strong-coupling circuit at \nLowFieldHigh~T, (b) the same at \nLowFieldLow~T, (c) the methyl-coupled variant at \nLowFieldLow~T, which conserves the $z$ components of \numword{\nLadMethylZ} protons; (d), (e) the outer peaks of (a) at $-\nLowDoubletLeftAbs$~Hz and \nLowDoubletRight~Hz, enlarged, dotted lines marking the two maxima of each outer-peak doublet of the exact spectrum.
Curves: exact spectrum of the field; device spectrum (blue in (a), (b), (d), (e), reddish purple in (c)) with a band of one bootstrap standard deviation per frequency point over shots within jobs, without the factor \nSInflate; noiseless spectrum of the same circuit. Labels in (a) to (c): $E$ of the device (uncertainties in Table~\ref{tab:lowfield}) and of the noiseless spectrum; values at different fields are not compared. Each spectrum is scaled by its own fitted complex factor, so the panels do not show how much signal each circuit lost. Intensity in units of the largest exact peak, against the offset from the $^{19}$F reference frequency; linewidth of Sec.~\ref{sec:system:measure}.}
\label{fig:lowfield}
\end{figure*}

\subsection{Scans at \nLowFieldHigh~T and \nLowFieldLow~T}\label{sec:device:lowfield}

\begin{table*}[tb]
\caption{Scans at lower field: one scan each, one fitted complex factor, uncertainties without changes of the device between jobs. $E$: Eq.~\eqref{eq:E} against the exact spectrum of the circuit's field, on the device (bootstrap standard deviation over shots within jobs times \nSInflate) and without noise (mean signal of \nLowNoiselessStates{} random initial states of the circuit before compilation; sampling uncertainty \nLowNoiselessFloorMin{} to \nLowNoiselessFloorMax). $E$ of shot noise without signal at these fields is given in SM, Appendix~\ref{app:protocol:errors}. Retained fraction: device over noiseless signal of the same circuit at $k=\nREarlyK$; uncertainties in the text. CZ: two-qubit gates per circuit as compiled on the qubits of Sec.~\ref{sec:device:protocol}, range over the circuits.}
\label{tab:lowfield}
\begin{ruledtabular}
\begin{tabular}{p{0.30\textwidth}ccccc}
\raggedright Circuit & Field (T) & CZ gates & $E$, device & $E$, noiseless & Retained fraction \\
\colrule
\raggedright strong-coupling circuit (\nNGates{} gates) & \nLowFieldHigh & \nLowCZHighMin--\nLowCZHighMax & $\nLowErrHigh\pm\nLowErrHighSE$ & \nLowNoiselessHigh & \nLowKeptHigh \\
\raggedright strong-coupling circuit (\nNGates{} gates) & \nLowFieldLow & \nLowCZHighMin--\nLowCZHighMax & $\nLowErrLow\pm\nLowErrLowSE$ & \nLowNoiselessLow & \nLowKeptLow \\
\raggedright methyl-coupled variant\footnotemark[1] & \nLowFieldLow & \nLowCZMethylMin--\nLowCZMethylMax & $\nLowErrMethyl\pm\nLowErrMethylSE$ & \nLowNoiselessMethyl & \nLowKeptMethyl \\
\end{tabular}
\end{ruledtabular}
\footnotetext[1]{Described in Sec.~\ref{sec:multistep:lowfield}; it conserves the $z$ components of \numword{\nLadMethylZ} protons.}
\end{table*}

A further \nLowJobs{} jobs ran three circuits, one scan each, all three in every job, on the same qubits with the protocol of Sec.~\ref{sec:device:protocol} and equal shots per time point.
The circuits were the strong-coupling circuit at \nLowFieldHigh~T and at \nLowFieldLow~T and the methyl-coupled variant of Sec.~\ref{sec:multistep:lowfield} at \nLowFieldLow~T.
The fields, fixed before the run with the analysis (SM, Appendix~\ref{app:protocol:lowfield}), are the lowest computed fields at which the strong-coupling circuit and the variant, respectively, meet the accuracy target without noise.
The accuracy target, recomputed for each field (Sec.~\ref{sec:system:measure}), is \nLowTargetHigh{} at \nLowFieldHigh~T and \nLowTargetLow{} at \nLowFieldLow~T.
At \nLowFieldLow~T the strong-coupling circuit misses the target without noise: even with one fitted factor its $E$ is \nLowNoiselessRatioLow{} times the target.
The variant ran to test whether its gates also lower the device error; in synthetic scans with shot noise only, made before the run at the retained fractions estimated from calibration data, the comparison below found the variant closer in none of \nLowSynthScans{} scans (SM, Appendix~\ref{app:lowfield:device}).

At \nLowFieldLow~T the variant has the larger device error, $E=\nLowErrMethyl\pm\nLowErrMethylSE$ against $\nLowErrLow\pm\nLowErrLowSE$ (bootstrap standard deviations times \nSInflate), although without noise it has the lower one (Table~\ref{tab:lowfield}, Fig.~\ref{fig:lowfield}).
Each circuit is scored against the exact spectrum of its field (same 16-spin model), so values at different fields are not compared.
In each bootstrap resample, with the same draws for both circuits, $D$ is the variant's $E$ minus the strong-coupling circuit's.
The uncertainty $s$ of $D$ is its standard deviation over the resamples times the factor \nSInflate{} of Sec.~\ref{sec:device:session}.
By the pre-specified comparison the strong-coupling circuit is closer: $D=\nLowDiffAbs$ (from the unrounded errors) and $s=\nLowDiffSE$, so $D$ is more than \nSThreshold{} times $s$.
As in Sec.~\ref{sec:device:session}, $D$ compares the two measured errors of these scans only.
The variant retained \nLowKeptMethyl~$\pm$~\nLowKeptMethylSE{} of its noiseless signal and the strong-coupling circuit \nLowKeptLow~$\pm$~\nLowKeptLowSE{} at \nLowFieldLow~T (\nLowKeptHigh~$\pm$~\nLowKeptHighSE{} at \nLowFieldHigh~T).
The variant has \nLowCZRatio{} times the two-qubit gates of the strong-coupling circuit (mean over the \nRTimePoints{} time points).

In synthetic scans with shot noise only, the lower retained fraction of the variant alone can produce this outcome of the comparison; at the measured retained fractions it does not produce the size of the measured $D$.
At the five time points $k=\nREarlyK$ the variant retained \nLowKeptSpinZeroMethyl{} of its noiseless signal on one fluorine and \nLowKeptSpinOneMethyl{} on the other; the two fluorines are read on different qubits.
Without noise, by contrast, the two fluorines carry nearly equal halves of its signal (SM, Appendix~\ref{app:lowfield:device}).
In the device spectrum at \nLowFieldHigh~T both maxima of each outer-peak doublet of the exact spectrum are present [Figs.~\ref{fig:lowfield}(d) and \ref{fig:lowfield}(e)]; the false-call rates of the splitting test were estimated from synthetic scans with signal at \nTField~T only, so we do not report these doublets as resolved splittings.
Checks made after the pre-specified analysis reject, for all three device signals, the model of the synthetic scans, shot noise on a signal with one constant retained fraction (SM, Appendix~\ref{app:lowfield:device}).

\subsection{Earlier device spectra}\label{sec:device:earlier}
The device spectra of Refs.~\cite{Burov2024,Burov2025large} used one first-order Trotter step per time point; those of Refs.~\cite{Khedri2024,Stadler2026} used many Trotter steps of a fixed length, up to 81 in Ref.~\cite{Khedri2024} (on IBM Perth; 61 on IonQ Aria) and up to 70 in Ref.~\cite{Stadler2026}.
The circuits of Refs.~\cite{Burov2024,Burov2025large} differ from the Trotter step of this paper in the order of the factors and in evolving one pure product state where this paper computes the trace signal of Sec.~\ref{sec:system}; for the signal of one product state the exact-pair step does not return the weak-coupling multiplet in general (SM, Appendix~\ref{supp:onestep:start}).
Reference~\cite{Burov2025large} also keeps the full heteronuclear coupling where this paper keeps its secular part.
Without noise, the one-step circuit of Ref.~\cite{Burov2025large}, built with the chemical shifts and coupling constants of this paper, has $E=\nEarlierErr$ against the exact trace signal and $E=\nEarlierOwnStateErr$ against the exact signal of its own initial state.

\subsection{Noise-model comparison}\label{sec:limits}
We simulated the circuits run on the device at \nTField~T under a noise model built from the calibration data read before scan~1, with nothing fitted to the device data; the comparison was defined after the device data were taken.
For each CZ, $\sqrt{X}$ and X gate the model applies a depolarizing error and thermal relaxation whose total equals the calibrated gate error; every delay carries thermal relaxation, and the read-out errors enter as one factor per read-out qubit.
It leaves out coherent gate errors, crosstalk and ZZ coupling between neighboring qubits, leakage, drift, back-action of the start measurements and changes of the calibration between scans (SM, Appendix~\ref{app:noise:model}).
Processed exactly like the measured FID, the model's FID has $E=\nMErr\pm\nMErrSE$ (uncertainty from its finite number of noise trajectories), about four fifths of the $E$ of scans 1 to 4.
The two FIDs lie closer to each other than either lies to the exact spectrum.
With each FID scaled by the factor fitted for its $E$, the relative $L^2$ distance of the apodized model FID from the measured one is \nMDevDist~$\pm$~\nMDevDistSE{} (uncertainty from the model's noise trajectories and the device's shots), and the cosine between the residuals of the two FIDs from the exact signal is \nMCosine.
Both numbers include the FIDs' statistical noise (SM, Appendix~\ref{app:noise:all}).
On \nMSourcePoints{} time points chosen mostly for their large share of the device's squared error, the model was run with one error source switched off at a time.
Of the part of the loss that one fitted factor common to these time points does not remove, the CZ errors have the largest share.
The criteria fixed before these runs for a dominant error source, and for attributing the loss to single gates or qubits, are not met on these time points (SM, Appendix~\ref{app:noise:sources}).
For the strong-coupling circuit and the three-step circuit of scan~5, the model gives retained fractions at the five time points larger than those measured, on the calibration data read before scan~1 and on those of the day of scan~5.
Like the device, it gives the three-step circuit the larger one; in the model and on the device this difference comes from the first time point (SM, Appendix~\ref{app:noise:baselines}).

\section{Several steps per time point}

\begin{figure}[tbp]
\includegraphics[width=0.95\columnwidth]{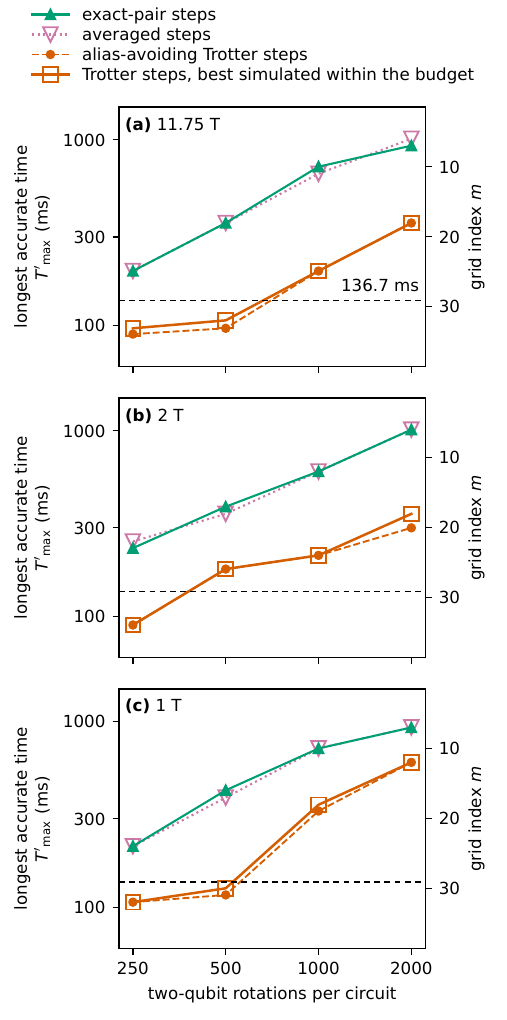}
\caption{At equal two-qubit rotation budget and without noise, first-order exact-pair steps meet the accuracy target over longer acquisition times than any first-order Trotter circuit simulated within the budget, at three fields.
$T'_{\max}$, the longest acquisition time at which the truncated FID and all shorter ones meet the target (Sec.~\ref{sec:multistep:kept}), against the budget of two-qubit rotations per circuit at (a)~\nTField~T, (b)~\nTFieldTwo~T and (c)~\nTFieldOne~T.
Curves: exact-pair steps; averaged steps (SM, Appendix~\ref{app:pair:steps}); alias-avoiding Trotter steps (SM, Appendix~\ref{app:ladder:designs}); Trotter steps, best simulated within the budget, the longest $T'_{\max}$ among the first-order Trotter circuits simulated with at most the budget's rotations.
The right axis gives the grid index $m$.
The dashed line, at \nLRecordJ~ms, marks the shortest acquisition time on the grid whose linewidth is at most the \nTJFHmin~Hz fluorine--proton coupling.}
\label{fig:ladder}
\end{figure}
\label{sec:multistep}

The strong-coupling circuit takes gates built for this molecule.
Product formulas with several steps per time point need no such construction; their two-qubit-gate count grows with the number of steps (Sec.~\ref{sec:multistep:kept}).
This section compares such product formulas with each other without noise (SM: derivations in Appendix~\ref{app:pair}, table in Appendix~\ref{app:ladder:best}).

\subsection{Pair errors and aliasing}
\label{sec:multistep:pair}

In the interaction frame of the offset term $H_Z$, the coupling of a homonuclear pair $e = (i,j)$ with offset difference $\Delta\nu = \nu_i - \nu_j$ reads
\begin{equation}
\begin{split}
\tilde H_e(t) &= \ee^{\ii H_Zt}H_e\ee^{-\ii H_Zt}\\
&= 2\pi J_{ij}\Big[I_i^{z}I_j^{z} + \tfrac12\big(\ee^{2\pi\ii\Delta\nu t}\, I_i^+I_j^- + \mathrm{h.c.}\big)\Big],
\end{split}
\label{eq:multistep:rot}
\end{equation}
with $H_Z$ and the pair's term $H_e$ of Eq.~\eqref{eq:hamiltonian}.
On the two states of zero total magnetization of a weakly coupled pair, a Trotter step has the eigenvalue phases $\pm\omega_{\mathrm{eff}}\tau$ up to a common phase, with
\begin{equation}
\cos(\omega_{\mathrm{eff}}\tau) = \cos(\pi\Delta\nu\,\tau)\cos(\pi J\tau)
\label{eq:multistep:cos}
\end{equation}
on the branch continuous in the coupling and equal to $\pi\Delta\nu\,\tau$ at $J = 0$ (SM, Appendix~\ref{app:pair:steps}).
As $\tau$ passes a multiple of $1/\Delta\nu$ (for $|J|\tau \le 1$), the displacement of the pair's lines jumps from $-|J|/2$ to $+|J|/2$ at first order in $J$: the Trotter step aliases the offset difference, as sampled steps do in other settings~\cite{Chinni2022,Kargi2025}.
The exact-pair step has no displacement on an isolated pair, and the averaged step does not alias at first order (SM, Appendix~\ref{app:pair:alias}).
At first order only coupled homonuclear pairs of unequal offsets alias, at steps $\tau = n/\Delta\nu$ that shrink as $1/B_0$; in the difluoroheptane these are proton pairs up to \nTPairDnuMax~kHz apart at \nTField~T, although the fluorine spectral width is small.

\subsection{Longest accurate acquisition times at three fields}
\label{sec:multistep:kept}

We score a product formula by its longest accurate acquisition time $T'_{\max}$.
The FID is truncated at acquisition times $T'$ on the grid $T/2^{m/\nLGridDenom}$.
The time $T'_{\max}$ is the longest $T'$ at which the truncated FID, and every shorter one on the grid, has an error below that of a shift of every line by $f = \nLTargetFraction$ of its linewidth.
This error is not $E$: it is the mean over \numword{\nLStates} random initial states of the relative $L^2$ error of each state's apodized signal against the exact evolution of the same state, without a fitted factor (SM, Appendix~\ref{app:ladder:scoring}).
A truncated FID is apodized again with $T'$ in place of $T$, and its target is computed for the resulting linewidth $\Gamma T/T'$.
The budget counts two-qubit rotations ($I^zI^z$ rotations up to single-qubit gates) before routing: each first-order step, exact-pair, averaged or Trotter, takes three for each coupled homonuclear pair and one for each coupled fluorine--proton pair, so a budget fixes the number of steps $M$ per time point.
Without noise, at \nTField, \nTFieldTwo{} and \nTFieldOne~T and budgets of \nLBudgetTwoFifty{} to \nLBudgetTwoThousand{} two-qubit rotations before routing, the $T'_{\max}$ of first-order exact-pair steps is \nLRatioMin{} to \nLRatioMax{} times that of the best first-order Trotter circuit simulated within the budget (Fig.~\ref{fig:ladder}).
The Trotter circuits simulated within a budget have $M$ steps at every time point, or fewer, or are alias-avoiding: these keep the time points and take at each $t_k$ the largest step count $M_k$ between $M/\sqrt{\nLStepRange}$ and $M$ for which $|\Delta\nu|\,t_k/M_k$ lies at least \nLAliasMargin{} from every positive integer for every coupled homonuclear pair with $|J| \ge \nLActiveJ$~Hz, or $M$ if there is none; at \nTField~T also three alias-avoiding variants that differ in the margin, in the step range or in the aliasing check (SM, Appendix~\ref{app:ladder:designs}).
At \nTFieldOne~T the target for the full-length FID is only \nLSingleSeed{} times the largest error of a single random state's exact evolution against the exact trace signal; since the error compares each circuit with the exact evolution of the same states, results near the full-length FID are there at the limit of what it resolves (SM, Appendix~\ref{app:ladder:caveats}).
With the target \nLNearTargetPct\% lower or higher, the range of the ratio is \nLRatioTargetLowMin{} to \nLRatioTargetLowMax{} or \nLRatioTargetHighMin{} to \nLRatioTargetHighMax{} (SM, Appendix~\ref{app:ladder:best}).
We chose the grid $T/2^{m/\nLGridDenom}$ of acquisition times after the results were known.
It is finer than the quarter-octave grid fixed before the comparison was computed, on which the range is \nLRatioQuarterMinCell{} to \nLRatioQuarterMaxCell.
On the finer grid, the first-order averaged step reaches the same $T'_{\max}$ as the exact-pair step in \numword{\nLAvgEqual} of the \nLAvgCells{} combinations of field and budget, a longer one in \numword{\nLAvgLonger} and a shorter one in \numword{\nLAvgShorter} (SM, Appendix~\ref{app:ladder:best}).
No difference exceeds \numword{\nLAvgDiffGrid} grid interval (SM, Appendix~\ref{app:ladder:best}).
At second order both formulas reach the same $T'_{\max}$ at the smallest budget (SM, Appendix~\ref{app:ladder:second}).
At \nTField~T the strong-coupling circuit meets the accuracy target over the full acquisition time, with \nLCircRatioHigh{} times the target error (SM, Appendix~\ref{app:lowfield:noiseless}).
At that field the exact-pair steps at the largest budget stay within the target up to \nLKeptHighTwoThousandExact~ms.
The error of the strong-coupling circuit here is $\varepsilon_{\mathrm{tr}}$ of Sec.~\ref{sec:multistep:lowfield}, the error of a signal averaged over \nLFieldStates{} states, whereas this section averages the errors of \numword{\nLStates} states.
At the smallest budget the exact-pair circuits have \numword{\nLStepsExact} steps per time point, like the three-step baseline of Sec.~\ref{sec:device:session}, which used another order of the factors.
In lexicographic order (Sec.~\ref{sec:multistep:order}) and routed at the last time point at \nTField~T on a third set of \nRQubitCount{} qubits of the device, they have \nLBudgetCZMin{} CZ gates at this budget and \nLBudgetCZMax{} at the largest.
The strong-coupling circuit has \nRCZMin{} to \nRCZMax{} on the device qubits.
On the second qubit set, three exact-pair steps in lexicographic order stay within the strong-coupling circuit's largest count on that set (SM, Appendix~\ref{app:ladder:best}).
The device experiment compares the formulas at none of these budgets.

\subsection{Order of the factors at small step counts}
\label{sec:multistep:order}

Four factor orders within a step were computed: lexicographic (homonuclear pair factors by spin indices, then the fluorine--proton rotations, the same in every step), palindromic (every second step reversed), grouped palindromic (pairs also sorted by kind; used by the three-step baseline) and split (half of the fluorine--proton rotations on each side of the pair factors).
At three and four steps per time point the order moves the error of exact-pair circuits more than the product formula does.
Because we picked the best order with the exact answer at hand, we draw no conclusion from the device data about which formula is better at a small fixed step count (SM, Appendix~\ref{app:ladder:orders}).

\section{Discussion and limits}\label{sec:discussion}

For the trace signal, one step of either product formula gives only the weak-coupling multiplet; what it misses is carried jointly by the fluorine--fluorine coupling and the three strongly coupled proton pairs.
Without noise the strong-coupling circuit reaches $E=\nNRecord$ (Sec.~\ref{sec:onestep}).
Its pair gates and their controls follow from the chemical shifts and couplings.
The classification was written as a criterion after we had seen the scores of a search over conditioned one-step circuits against the exact spectrum; that search found the order of the gates, and the choices in the F--F gate were fixed by scoring against the exact spectrum together with the two-qubit-gate count.
Two circuits with other gates give a lower error with $c = 1$ against the exact signal of the ten spins with all couplings, and one of them, with more two-qubit gates, also at 16 spins (Sec.~\ref{sec:onestep:recipe}).
Because the gates are exact evolutions of the strongly coupled groups, the construction extends only to groups that can be solved classically, and the cost of a conditioned gate grows with the number of its controls.
The accuracy of the circuit also rests on the two CHF protons and the six methyl protons acting as conserved-$z$ protons, and on the six flanking protons held fixed during the F--F gate.
On two random initial states its signal lies within \nNLabelMax{} of that of the conserved-$z$ circuit, which is computable in small symmetry blocks (SM, Appendix~\ref{app:circuit:gates}).

On the device at \nTField~T the pre-specified analysis of scans 1 to 4 gives $E=\nRErrFour\pm\nRErrFourSE$ and detects \nRLines{} of the \nRLinesTotal{} isolated lines; a fifth scan was pooled with them after its own result was known (Secs.~\ref{sec:device:protocol} and~\ref{sec:device:spectrum}).
$E$ removes one fitted complex factor per circuit; Sec.~\ref{sec:device:spectrum} gives the error with the fixed factor $c = 1$.
For scans 1 to 4, a noise model built from the calibration data read before scan~1 gives an FID that lies closer to the device's than either lies to the exact spectrum, and on the time points analyzed the criteria fixed before its runs for a dominant error source, gate or qubit are not met (Sec.~\ref{sec:limits}).
In the jobs of scan~5 the strong-coupling circuit had a lower error than two baselines with fewer two-qubit gates, one scan each, a comparison that holds only under the conditions stated in Sec.~\ref{sec:device:session}.
On the device at \nLowFieldLow~T the strong-coupling circuit is closer to the exact spectrum than the methyl-coupled variant by the pre-specified comparison, under the conditions stated in Sec.~\ref{sec:device:lowfield}.

With several steps per time point, a Trotter step aliases at steps set by the offset differences of coupled like spins, here unobserved protons, while the exact-pair step of Bosse \textit{et al.}~\cite{Bosse2025THRIFT} does not alias on an isolated pair (Sec.~\ref{sec:multistep:pair}).
Without noise and at equal budget of two-qubit rotations, first-order exact-pair steps meet the accuracy target over longer acquisition times than the best first-order Trotter circuits simulated (Sec.~\ref{sec:multistep:kept}); randomized, corrected and multi-product formulas~\cite{KimGarciaPintos2026,Bagherimehrab2026,Mizuta2026} lie outside this comparison.
The results concern one molecule, and the scans of the main experiment were made at one field.
Classical simulations of liquid-state NMR experiments on the protein ubiquitin have treated several hundred coupled spins with tensor trains~\cite{Savostyanov2014} and more than a thousand with restricted state spaces~\cite{Kuprov2007,Karabanov2011,Edwards2014}.
Cluster approximations compute proton NMR spectra of typical molecules at a cost linear in the number of spins for a fixed cluster size~\cite{Fratus2025}.

The construction used here suggests how other molecules could also be approached on a quantum device.
The starting point is a simple model, for example one in which every coupling keeps only its $I^zI^z$ part and the spectrum is the weak-coupling multiplet.
Such a spectrum is trivial to compute classically.
Elements such as those of this paper are then added one at a time: exact gates for strongly coupled groups, gates conditioned on the states of other spins, and further steps per time point, each at a cost in two-qubit gates.
Additions stop when the spectrum agrees with the reference to the desired accuracy.
They also stop when a more complete circuit no longer gives a lower error on the device.

\begin{acknowledgments}
We acknowledge the use of IBM Quantum services for this work.
The views expressed are those of the authors, and do not reflect the official policy or position of IBM or the IBM Quantum team. We acknowledge support from armasuisse Science and Technology (S+T), the Swiss Quantum Initiative (SQI) of the Swiss Academy of Sciences (SCNAT) and the State Secretariat for Education, Research and Innovation (SERI), as well as the National Centre of Competence in Research (NCCR) SPIN, funded by the Swiss National Science Foundation (grant number 51NF40-180604). This research used the computational cluster resource provided by FHNW HLS.
\end{acknowledgments}

\section*{Data availability}
The device bit strings of the scans at \nTField~T and of the scans at lower field, the compiled circuits, the calibration data of ibm\_boston used for the circuits and the noise model, and the data behind every figure and table, with the scripts that draw the figures, are available at Zenodo~\cite{BurovJaverzac2026data}.

\section*{Conflicts of interest}
The authors declare no competing interests.

\section*{AI use disclosure}
AI tools were used in this work: for writing and reviewing code (circuit construction, device protocol, simulations, analysis and plotting); for numerical and symbolic checks of derivations and for internal-consistency review; for bibliographic research and citation checks; and for editing the manuscript text under the authors' direction. The authors conceived the research, directed and checked the work, verified the scientific results, and take full responsibility for the entire work.
The tools used were Claude Code with models Opus 5.5 and Fable 5.2, as well as the kimi-k3 model.

\nocite{GarciaArchilla1998,JahnkeLubich2003,JavadiAbhari2024Qiskit,Levitt1990RR}
\bibliography{refs_pra}

\clearpage
\onecolumngrid
\begin{center}
\textbf{\large Supplemental Material for: One-step circuits with gates for strongly coupled spins: a 16-spin fluorine NMR spectrum on 16 superconducting qubits}
\end{center}
\vspace{1ex}
\twocolumngrid
\setcounter{figure}{0}
\setcounter{table}{0}
\setcounter{lemma}{0}
\setcounter{proposition}{0}
\renewcommand{\thefigure}{S\arabic{figure}}
\renewcommand{\thetable}{S\arabic{table}}
\renewcommand{\theHfigure}{S\arabic{figure}}
\renewcommand{\theHtable}{S\arabic{table}}
\providecommand{\theHlemma}{}\renewcommand{\theHlemma}{S\arabic{lemma}}
\providecommand{\theHproposition}{}\renewcommand{\theHproposition}{S\arabic{proposition}}
\squeezetable

This Supplemental Material consists of Appendixes~\ref{supp:shifts} to~\ref{app:lowfield}.
Sections, equations, figures and tables cited by a number alone are those of the main text; the equations here carry the letter of their appendix, the figures and tables the prefix S, and the lemmas and propositions are numbered within this Supplemental Material.
The reference numbers are those of the list at the end of the main text.

\appendix
\section{Chemical shifts and couplings}\label{supp:shifts}

Table~\ref{tab:supp:shifts} lists the chemical shifts and couplings of the model of Sec.~\ref{sec:system:molecule}.

\begin{table}[tb]
\caption{Chemical shifts (upper block) and nonzero scalar couplings (lower block) of the \nMSpins{} spins of \textit{anti}-3,5-difluoroheptane, as the simulations of this work use them. Spins are numbered as in SPINACH and in Ref.~\cite{Poole2024}: atoms 1 to 7 are the carbons, so the spins carry the numbers 8 to 23. Groups follow Fig.~\ref{fig:circuit} and the main text: F, fluorines; H$_{\mathrm{CHF}}$, CHF protons; H$_{\mathrm{c}}$, central CH$_2$ protons; H$_{\mathrm{o}}$, outer CH$_2$ protons; Me, methyl protons. Shifts $\delta$ are in ppm and couplings $J_{ij}$ in Hz, as in the Hamiltonian of Eq.~\eqref{eq:hamiltonian}; spins with equal shifts, and pairs with equal couplings, share a row. The values are those of the SPINACH example~\cite{Hogben2011Spinach}. All shifts, and all couplings except the methyl--CH$_2$ coupling, agree with the values fitted to measured spectra in Ref.~\cite{Poole2024}, to the decimals that its Supporting Information gives (four in its Table~S9, two in its Table~S10); the methyl--CH$_2$ coupling is not listed there.}
\label{tab:supp:shifts}
\begin{ruledtabular}
\begin{tabular}{p{0.2\columnwidth}p{0.36\columnwidth}p{0.16\columnwidth}p{0.18\columnwidth}}
Spins & Atom numbers & Isotope & $\delta$ (ppm) \\
\colrule
\raggedright F & \raggedright 10, 18 & \raggedright $^{19}$F & $-$184.1865 \\
\raggedright H$_{\mathrm{CHF}}$ & \raggedright 11, 17 & \raggedright $^{1}$H & 4.6834 \\
\raggedright H$_{\mathrm{c}}$ & \raggedright 8, 9 & \raggedright $^{1}$H & 1.7970 \\
\raggedright H$_{\mathrm{o}}$ & \raggedright 12, 19 & \raggedright $^{1}$H & 1.6370 \\
\raggedright H$_{\mathrm{o}}$ & \raggedright 13, 20 & \raggedright $^{1}$H & 1.6942 \\
\raggedright Me & \raggedright 14, 15, 16, 21, 22, 23 & \raggedright $^{1}$H & 1.0092 \\
\colrule
Spin pair & Atom pairs & Number of pairs & $J$ (Hz)\footnotemark[1] \\
\colrule
\raggedright F--F & \raggedright 10--18 & 1 & 1.2295 \\
\raggedright F--H$_{\mathrm{CHF}}$ & \raggedright 10--11, 17--18 & 2 & 49.6307 \\
\raggedright F--H$_{\mathrm{c}}$ & \raggedright 8--10, 9--18 & 2 & 14.0478 \\
\raggedright F--H$_{\mathrm{c}}$ & \raggedright 8--18, 9--10 & 2 & 38.0147 \\
\raggedright F--H$_{\mathrm{o}}$ & \raggedright 10--12, 18--19 & 2 & 27.7945 \\
\raggedright F--H$_{\mathrm{o}}$ & \raggedright 10--13, 18--20 & 2 & 18.4317 \\
\raggedright H$_{\mathrm{CHF}}$--H$_{\mathrm{c}}$ & \raggedright 8--11, 9--17 & 2 & 10.0564 \\
\raggedright H$_{\mathrm{CHF}}$--H$_{\mathrm{c}}$ & \raggedright 8--17, 9--11 & 2 & 2.1802 \\
\raggedright H$_{\mathrm{CHF}}$--H$_{\mathrm{o}}$ & \raggedright 11--12, 17--19 & 2 & 4.5308 \\
\raggedright H$_{\mathrm{CHF}}$--H$_{\mathrm{o}}$ & \raggedright 11--13, 17--20 & 2 & 7.5739 \\
\raggedright H$_{\mathrm{c}}$--H$_{\mathrm{c}}$ & \raggedright 8--9 & 1 & $-$15.1172 \\
\raggedright H$_{\mathrm{o}}$--H$_{\mathrm{o}}$ & \raggedright 12--13, 19--20 & 2 & $-$14.4404 \\
\raggedright H$_{\mathrm{o}}$--Me & \raggedright 12--14,15,16; 13--14,15,16; 19--21,22,23; 20--21,22,23 & 12 & 7.45\footnotemark[2] \\
\end{tabular}
\end{ruledtabular}
\footnotetext[1]{All 34 couplings are nonzero; no other pair of the \nMSpins{} spins is coupled in the model (no coupling between the two CHF protons, none within a CH$_3$ group). Heteronuclear couplings enter through their $I^zI^z$ part only (Sec.~\ref{sec:system:signal}).}
\footnotetext[2]{Not listed in Table~S10 of the Supporting Information of Ref.~\cite{Poole2024}; the value is that of the SPINACH example~\cite{Hogben2011Spinach}.}
\end{table}

\section{The strong-coupling circuit}
\label{app:circuit}

Table~\ref{tab:circuits} lists the circuits of this work that the main text names, and the ethyl-gate circuit of Appendix~\ref{app:lowfield:noiseless}.

\begin{table*}[tb]
\caption{Circuits of this work named in the main text, with the ethyl-gate circuit of Appendix~\ref{app:lowfield:noiseless}. Every circuit was computed without noise; the fourth column gives the device scans in which it ran.}
\label{tab:circuits}
\begin{ruledtabular}
\begin{tabular}{p{0.15\textwidth}p{0.36\textwidth}p{0.08\textwidth}p{0.16\textwidth}p{0.12\textwidth}}
\raggedright Circuit & \raggedright What it is & \raggedright Steps per time point & \raggedright Device scans & \raggedright Defined in \tabularnewline
\colrule
\raggedright Strong-coupling circuit & \raggedright each strongly coupled proton pair evolves exactly in the $z$ field of its control spins; F--F flip-flop kept only between exactly degenerate levels & \raggedright one & \raggedright \numword{\nRPPasses} scans at \nTField~T; one scan each at \nLowFieldHigh{} and \nLowFieldLow~T & \raggedright Sec.~\ref{sec:onestep:circuit} \tabularnewline
\raggedright One-step Trotter circuit & \raggedright one Trotter step per time point & \raggedright one & \raggedright scan~5 & \raggedright Sec.~\ref{sec:device:session} \tabularnewline
\raggedright Three-step circuit & \raggedright three exact-pair steps in the grouped palindromic order of the factors & \raggedright three & \raggedright scan~5 & \raggedright Sec.~\ref{sec:device:session} \tabularnewline
\raggedright Exact-pair circuits & \raggedright exact-pair steps without the gates of the strong-coupling circuit, in four orders of the factors & \raggedright one to eight & \raggedright none other than the three-step circuit & \raggedright Appendix~\ref{app:ladder:orders} \tabularnewline
\raggedright Conserved-$z$ circuit & \raggedright strong-coupling circuit without its weak flip-flop gates and methyl gates; \numword{\nNLabelProtons} protons keep their $z$ components & \raggedright one & \raggedright none & \raggedright Sec.~\ref{sec:onestep:circuit} \tabularnewline
\raggedright Methyl-coupled variant & \raggedright strong-coupling circuit without its weak flip-flop gates and methyl gates; each outer CH$_2$-pair gate conditioned also on the $z$ states of the three methyl qubits & \raggedright one & \raggedright one scan at \nLowFieldLow~T & \raggedright Sec.~\ref{sec:multistep:lowfield} \tabularnewline
\raggedright Ethyl-gate circuit & \raggedright one seven-qubit gate per ethyl group (an outer CH$_2$ pair with its methyl group) & \raggedright one & \raggedright none & \raggedright Appendix~\ref{app:lowfield:noiseless} \tabularnewline
\raggedright Circuit of the construction procedure & \raggedright one exact gate per strongly coupled group, the two fluorines and the central CH$_2$ pair in one gate; signal computed on ten spins & \raggedright one & \raggedright none & \raggedright Sec.~\ref{sec:onestep:recipe} \tabularnewline
\raggedright Circuit with the gate of the extended criterion & \raggedright F--F gate that also keeps the flip-flops whose coupling exceeds their detuning & \raggedright one & \raggedright none & \raggedright Sec.~\ref{sec:onestep:recipe} \tabularnewline
\raggedright Circuit with the exact joint gate & \raggedright the fluorines and the central CH$_2$ pair evolve jointly, with all six flanking protons at fixed $z$ values; signal computed on ten spins & \raggedright one & \raggedright none & \raggedright Sec.~\ref{sec:onestep:recipe} \tabularnewline
\raggedright Trotter circuits with several steps & \raggedright first-order Trotter steps; the alias-avoiding ones change the number of steps per time point so that the step stays off the aliasing steps & \raggedright several & \raggedright none & \raggedright Sec.~\ref{sec:multistep} \tabularnewline
\raggedright Circuits of averaged steps & \raggedright steps of the first-order Magnus formula of Ref.~\cite{Bosse2025THRIFT} & \raggedright several & \raggedright none & \raggedright Sec.~\ref{sec:intro} \tabularnewline
\end{tabular}
\end{ruledtabular}
\end{table*}

\subsection{Gate list}
\label{app:circuit:gates}

One circuit per time point $t_k$ applies \nNGates{} gates on the 16 qubits, in this order (Fig.~\ref{fig:circuit}):
\begin{enumerate}
\item three gates for the strongly coupled proton pairs, each the pair's exact evolution over $t_k$ in the $z$ field of the spins it reads as controls, in the interaction frame of the pair's offsets [Eq.~\eqref{eq:pairgate}]: the central CH$_2$ pair conditioned on both fluorines and both CHF protons, each outer CH$_2$ pair on its fluorine and its CHF proton. The methyl protons couple to the two protons of an outer pair with equal coupling constants (Appendix~\ref{supp:shifts}), so their $z$ field is the same on both protons and leaves unchanged the difference of the fields, which together with the pair's coupling sets the pair's zero-quantum evolution; the gate does not read them;
\item for each of the \nNWeakGates{} weak proton couplings, the couplings of the two CHF protons to their neighboring CH$_2$ protons, two gates on its two qubits: its flip-flop as an exact-pair factor, then the part of its $I^zI^z$ term that the pair gates do not carry; the two commute and are compiled as one two-qubit unitary;
\item the \nNMethylGates{} exact-pair factors of the couplings between methyl and outer CH$_2$ protons;
\item the fluorine--fluorine gate of Sec.~\ref{app:circuit:ff}, on ten qubits;
\item the \nNFHGates{} fluorine--proton $I^zI^z$ rotations, then the offset rotations.
\end{enumerate}
The count of \nNGates{} takes the three pair gates, both gates of each weak coupling, the methyl gates, the F--F gate and the fluorine--proton rotations, and leaves out the offset rotations; the same count is used throughout the main text and this Supplemental Material.
The gates of items 2 and 3 act on protons only. They stand after gates conditioned on the fluorines and before gates that couple their spins to the fluorines, so none stands at an end of the circuit, where by Lemma~\ref{lem:end} of Appendix~\ref{app:onestep-proof} it would drop out of the signal.

Without its weak flip-flop gates and its methyl gates the circuit is the conserved-$z$ circuit of Sec.~\ref{sec:onestep:circuit}.
In the conserved-$z$ circuit, counted on the spins before compilation, \numword{\nNSpinsNonDiag} spins carry a gate that does not commute with their $I^z$.
No gate acts on the methyl protons, so the signal of the conserved-$z$ circuit is that of a circuit on the other ten spins; it is a sum over symmetry blocks of at most \nNBlockMax{} states.
In the gate list of the circuit that ran, counted the same way, the gates connect all 16 spins and every spin carries a gate that does not commute with its $I^z$.
These gates join the $z$-basis states into the blocks of the exact evolution (fixed total fluorine and total proton $z$; Sec.~\ref{sec:system}), and the largest block has \nTBlockFull{} states.
All gates of the list ran on the device.

Removing the weak flip-flop gates and the methyl gates changes the circuit's noiseless signal by at most \nNLabelMax{} (Sec.~\ref{sec:onestep:circuit}).
The two changes of the exact signal below are computed in the same way, as differences of two FIDs normalized to 1 at $t = 0$, given as rms or largest modulus over the \nRTimePoints{} time points $t > 0$, without apodization or a fitted factor.
They are not errors $E$.
In exact evolution on the ten spins of Sec.~\ref{sec:onestep:misses} with every coupling in full, removing the flip-flops of the weak proton couplings from the Hamiltonian gives the ten-spin model and changes the signal by up to \nNExactRemovalWeak.
In three fragments of the molecule, removing the flip-flops of the methyl couplings changes the exact signal by at most \nNExactRemovalMethylLow{} to \nNExactRemovalMethylHigh{}, depending on the fragment.
Each fragment holds the central CH$_2$ pair, one CHF proton, the outer CH$_2$ pair next to it and that pair's methyl group, together with one fluorine, with both fluorines, or with one fluorine and the other CHF proton.
So in the one-step circuit these gates change the signal less than the same couplings change the exact signal.

\subsection{The F--F gate}
\label{app:circuit:ff}

The gate acts on the core, the two fluorines and the central CH$_2$ pair, and reads the six flanking protons as fixed $z$ values $m_p = \pm\tfrac12$.
Its flip-flop part $V_{\mathrm{FF}} = 2\pi J_{\mathrm{FF}}(I_1^xI_2^x + I_1^yI_2^y)$ connects the fluorine states $\uparrow\downarrow$ and $\downarrow\uparrow$ at fixed total $z$ of the central pair.
The core Hamiltonian without $J_{\mathrm{FF}}$ conserves the $z$ of each fluorine and the total $z$ of the central pair, so $V_{\mathrm{FF}}$ couples a level of $\uparrow\downarrow$ only to a level of $\downarrow\uparrow$ with the same central-pair total.
With the central protons parallel, the two levels differ by $2\pi D_6$, with $D_6 = \sum_p [J(\mathrm F_1,p) - J(\mathrm F_2,p)]\,m_p$ over the six, and $V_{\mathrm{FF}}$ couples them with matrix element $\pi J_{\mathrm{FF}}$.
The central protons add nothing to the detuning, because the symmetry of the spin system that exchanges the two halves of the chain gives equal fields on the two fluorines when the two protons are parallel.
By the same symmetry $D_6 = 0$ exactly when the flanking protons that it exchanges have equal $z$, in \nNCoreStates{} of the $2^6$ states of the six.
With the central protons antiparallel, their zero-quantum block in fluorine state $s = \pm1$ is $\pi J_{\mathrm{HH}}\sigma_x + \pi g_s\sigma_z$, where $J_{\mathrm{HH}}$ is their coupling and $g_s$ the difference of the $z$ fields on the two protons.
In the states with $D_6 = 0$, $g_s = -s\,g_0$ with $g_0 = \nNCoreG$~Hz, from the unequal couplings of the two protons to the fluorines.
The levels are $\pm\pi E_{\mathrm H}$ with $E_{\mathrm H} = (J_{\mathrm{HH}}^2 + g_0^2)^{1/2} = \nNCoreEH$~Hz, with eigenvectors along $\bm n_s = (J_{\mathrm{HH}}, 0, g_s)/E_{\mathrm H}$ on the Bloch sphere.
The overlap of eigenvectors of the same branch in the two fluorine states is $[(1+\bm n_+\cdot\bm n_-)/2]^{1/2}$, and $\bm n_+\cdot\bm n_- = (J_{\mathrm{HH}}^2 - g_0^2)/E_{\mathrm H}^2 = 2\kappa^2 - 1$ with $\kappa = |J_{\mathrm{HH}}|/E_{\mathrm H} = \nNCoreKappa$.
So $V_{\mathrm{FF}}$ couples same-branch levels with strength $\kappa J_{\mathrm{FF}}$ at zero detuning, and levels of different branches with strength $(1-\kappa^2)^{1/2}J_{\mathrm{FF}}$ at detuning $\pm E_{\mathrm H}$.
The gate [Eq.~\eqref{eq:ffgate}] keeps $V_{\mathrm{FF}}$ only between exactly degenerate levels: in the \numword{\nNCoreStates} states with $D_6 = 0$, a full flip-flop for a parallel central pair and a flip-flop of strength $\kappa J_{\mathrm{FF}}$ for an antiparallel one, which carries the pair's eigenstate in one fluorine state to the same-branch eigenstate in the other, a rotation of the pair by \nNCoreRotation$^\circ$.
In all other states it applies only $\ee^{-\ii t_k 2\pi J_{\mathrm{FF}}I_1^zI_2^z}$.
This selection, the exact-degeneracy criterion of Sec.~\ref{sec:onestep:recipe}, needs no adjustable threshold: the detunings of the levels it keeps are at most \nNCoreResidual~Hz, and the next smallest detuning is \nNCoreDetune~Hz.
It thereby leaves out pairs of levels whose coupling, \nNCoreCoupling~Hz, exceeds their detuning, \nNCoreDetune~Hz, that is, strongly mixed pairs, in the \numword{\nNCoreClassTwo} proton states concerned.
The flanking protons are not conserved by the molecule's Hamiltonian, since the outer CH$_2$ pairs are strongly coupled; reading them as conserved-$z$ protons during this gate is the approximation of this criterion.

\subsection{Compilation, routing and validation}
\label{app:circuit:compile}

The F--F gate compiles exactly into \nNCoreCZ{} CZ gates: parities of the flanking protons exchanged by the symmetry above, of the fluorines and of the central pair, a $z$ rotation for the $I^zI^z$ part, a basis change on one central proton conditioned on a fluorine and on the other central proton, one $x$ rotation of a fluorine with five controls, and the inverse of the parity and basis steps.
The compiled gate equals its target to \nNCoreExactness{} or better at the time points tested.
Counted gate by gate, the logical 16-qubit circuit has \nNCoreLogicalCZ{} CZ gates at the tested time points; the compilation before routing merges gates that act on the same pair of qubits, which lowers this count.
In the circuit that enters routing, the weak flip-flop gates and the methyl gates of Sec.~\ref{sec:onestep:circuit} account for \nNDropLogicalCZ{} CZ gates at every time point.
We route it on 16 qubits of the device at every time point with \nRSeeds{} routing seeds and keep the circuit with the fewest CZ gates.
Routed on a second set of \nRQubitCount{} qubits, chosen the day before scans 1 to 4, the circuits have \nNRecordCZmin{} to \nNRecordCZmax{} CZ gates (mean \nNRecordCZmean); this set did not run on the device as a group, but \nRQubitShared{} of its qubits are among the device qubits of Table~\ref{tab:device}. Each circuit of scans 1 to 4 has \nRCZMin{} to \nRCZMax{} (mean \nRCZMean) and lasts \nRDurMin{} to \nRDurMax~\textmu s; those of scan~5 are the same gate for gate. Routed on the device qubits without the weak flip-flop gates and the methyl gates, the circuits have \nNDropCZMin{} to \nNDropCZMax{} CZ gates (mean \nNDropCZMean), on average \nNDropCZDiffMean{} fewer.
All routed circuits of the X read-out and \nRValY{} of the Y read-out agree with an exact 16-qubit calculation of the circuit before routing to \nRValDiff{} (largest difference); the steps after routing (start measurements, decoupling pulses, and the frame rotation of each observed qubit that selects the X or Y read-out) were checked separately.
Computing the exact reference of Sec.~\ref{sec:system:signal} took under \nTRefTimeBound~min on \numword{\nTRefCores} cores (an upper bound: the job also computed other signals). The \nTFullHamCircuits{} circuits whose error was checked with the heteronuclear flip-flops kept (Sec.~\ref{sec:system:signal}) were computed before the strong-coupling circuit existed, and the strong-coupling circuit was not among them.

Counts of peaks. A peak of the exact spectrum, a maximum above \nNLineThresholdPct\% of its largest, counts as reproduced when the circuit's spectrum, divided by the same largest value, has a maximum above \nNCircFloorPct\% within \nNLineTolerance~Hz of it; there are \nNLinesTotal{} such peaks. Each maximum of the circuit's spectrum is assigned to at most one exact peak. A close peak pair is two neighboring such peaks less than \nNPairLimit~Hz apart, resolved when the circuit's spectrum has two different maxima above the same floor within \nNLineTolerance~Hz of them; there are \nNPairsTotal.

The selection of the F--F gate among candidates scored without noise against the exact spectrum is given in Sec.~\ref{app:circuit:history}.

\subsection{Selection of the fluorine--fluorine gate}
\label{app:circuit:history}

This section gives the origin of the pair gates and of the order of the gate list of Sec.~\ref{app:circuit:gates}, the search in which the F--F gate of Sec.~\ref{app:circuit:ff} was selected among candidates scored without noise against the exact spectrum, and the symmetry-block structure of the circuit as run.

The pair gates and this order come from an earlier study of conditioned one-step gates, in which conditioning lowered the one-step error with $c = 1$ at 16 spins from \nNFirstTen{} for one exact-pair step to \nNCandAErr{} for the circuit whose F--F gate was conditioned on the two CHF protons only, the starting circuit, the row ``CHF-proton controls'' of Table~\ref{tab:candidates}.

Its noiseless spectrum lost the doublets of the two outer peaks.
In a search for a better F--F gate we built the candidates of Table~\ref{tab:candidates}, each differing from the starting circuit only in that gate, and scored them without noise against the exact spectrum.
The arguments for the candidates ``Degenerate flanking-proton states'', ``Antiparallel central pair'' (strength $\kappa J_{\mathrm{FF}}$ for an antiparallel central pair), ``Every flanking-proton state, central pair left out'' and ``Degenerate flanking states with shift'' were written before any of them was scored. The scores of earlier circuits were known: the treatment of the central pair in ``Antiparallel central pair'' was looked for because of those scores, and the criterion of ``Every flanking-proton state, central pair left out'' was worded after they were known.
The candidate ``Exactly degenerate and strongly mixed levels'', the gate of the extended criterion of Sec.~\ref{sec:onestep:recipe}, keeps every flip-flop whose coupling exceeds its detuning.
The criterion of ``Exactly degenerate core levels'', the exact-degeneracy criterion of Sec.~\ref{sec:onestep:recipe}, used by the strong-coupling circuit, was stated after the scores of ``Degenerate flanking-proton states'', ``Antiparallel central pair'' and of the first version of ``Exactly degenerate and strongly mixed levels'', described next, were known.
The first version of ``Exactly degenerate and strongly mixed levels'' removed part of the fluorine offsets on the wrong side of its gate.
With that part of the offsets moved to the other side, its error with $c = 1$ against the exact signal of the ten spins of Sec.~\ref{sec:onestep:misses} with every coupling in full falls from \nNTenEBefore{} to \nNTenE{}, and its counts of peaks reproduced and close peak pairs resolved do not rise.
When the F--F gate was chosen, only the first version of this candidate had been scored at 16 spins: error \nNCandEAsBuiltErr, \nNCandEAsBuiltLines{} peaks and \nNCandEAsBuiltPairs{} close peak pairs.
For each of the \numword{\nRRefStates} initial states taken alone, its error was higher than that of the chosen gate.
The row of Table~\ref{tab:candidates} for this candidate is that of the version with the offsets placed correctly, scored at 16 spins after the device runs.
For the signal of each initial state alone, scored against the exact trace signal, the error of this version is lower than that of the chosen gate in \numword{\nNCandEStatesLower} of the \numword{\nRRefStates} states, by $\nNCandEPairedDiff\pm\nNCandEPairedDiffSE$ on average (standard deviation of the mean over the states); the errors of the signals of single states are larger than those of the mean signal in Table~\ref{tab:candidates}.
Its routed CZ counts equal those of the first version at every time point.
Against the exact ten-spin signal with all couplings the strong-coupling circuit has the error \nNTenRecord.
A gate that evolves the fluorines and the central pair jointly without approximation, flanking protons fixed, has \nNTenJoined{} and the same counts as the strong-coupling circuit against that signal, \nNTenLines{} of \nNTenLinesTotal{} peaks and \nNTenPairs{} of \nNTenPairsTotal{} close peak pairs.
This gate is evaluated as an exact propagator and is not one of the seven candidates of Table~\ref{tab:candidates}.
It differs from the core gate of the construction procedure of Sec.~\ref{sec:onestep:recipe}, which is conditioned on the six flanking protons with the outer CH$_2$ pairs taken in their stationary states; the joint gate takes all six flanking protons at fixed $z$ values.
We chose ``Exactly degenerate core levels'', the gate of the strong-coupling circuit: at 16 spins no other candidate reproduced more peaks or resolved more close peak pairs, which still holds with the version of Table~\ref{tab:candidates}, and it had the lowest error of the candidates in the versions that existed when the F--F gate was chosen.
We excluded ``Exactly degenerate and strongly mixed levels'' because, at about \nNTenCZ{} more CZ gates than the chosen gate, it did not reproduce more peaks or resolve more close peak pairs.
This also holds for its version with the offsets placed correctly, which reproduces one peak and resolves one close peak pair fewer than the chosen gate.
These scores used the exact spectrum.
The inputs of the exact-degeneracy criterion are the chemical shifts and couplings only, but its form was found with the exact answer at hand.

\begin{table*}[t]
\caption{Candidates for the fluorine--fluorine gate of the strong-coupling circuit, scored without noise at 16 spins against the exact spectrum. Error: Eq.~\eqref{eq:E} with $c = 1$. Peaks: peaks of the exact spectrum reproduced; pairs: close peak pairs resolved, of \nNPairsTotal{} (Sec.~\ref{app:circuit:compile}). CZ: mean and range over time points, routed on the second qubit set (Sec.~\ref{app:circuit:compile}).}
\label{tab:candidates}
\begin{ruledtabular}
\begin{tabular}{p{0.2\textwidth}p{0.3\textwidth}cccc}
 & F--F flip-flop kept & Error & Peaks (of \nNLinesTotal) & Pairs & CZ \\
\colrule
CHF-proton controls & in the field of the CHF protons only & \nNCandAErr & \nNCandALines & \nNCandAPairs & \nNCandACZ{} (\nNCandACZMin--\nNCandACZMax) \\
Degenerate flanking-proton states & where the six flanking protons leave the fluorines degenerate & \nNCandBErr & \nNCandBLines & \nNCandBPairs & \nNCandBCZ{} (\nNCandBCZMin--\nNCandBCZMax) \\
Antiparallel central pair & as for the degenerate flanking-proton states, strength $\kappa J_{\mathrm{FF}}$ for an antiparallel central pair\footnotemark[1] & \nNCandCErr & \nNCandCLines & \nNCandCPairs & \nNCandCCZ{} (\nNCandCCZMin--\nNCandCCZMax) \\
Exactly degenerate core levels (strong-coupling circuit) & between exactly degenerate core levels & \nNRecordUnity & \nNRecordLines & \nNRecordPairs & \nNRecordCZmean{} (\nNRecordCZmin--\nNRecordCZmax) \\
Exactly degenerate and strongly mixed levels & as for exact degeneracy, plus flip-flops with coupling above detuning\footnotemark[2] & \nNCandEErr & \nNCandELines & \nNCandEPairs & \nNCandECZ{} (\nNCandECZMin--\nNCandECZMax) \\
Every flanking-proton state, central pair left out & in every state of the six flanking protons; central pair left out\footnotemark[3] & \nNCandFErr & \nNCandFLines & \nNCandFPairs & \nNCandFCZ{} (\nNCandFCZMin--\nNCandFCZMax) \\
Degenerate flanking states with shift & as for the degenerate flanking-proton states, with the second-order shift of the flip-flop & \nNCandBPrimeErr & \nNCandBPrimeLines & \nNCandBPrimePairs & \nNCandBPrimeCZ{} (\nNCandBPrimeCZMin--\nNCandBPrimeCZMax) \\
\end{tabular}
\end{ruledtabular}
\footnotetext[1]{Treatment of the central pair looked for because of earlier scores.}
\footnotetext[2]{Version with the fluorine offsets placed correctly, scored at 16 spins after the device runs; see text.}
\footnotetext[3]{Criterion worded after earlier scores were known.}
\end{table*}

As run, every one of the \nRQubitCount{} spins carries a gate that does not commute with its $I^z$; in the $z$ basis the strong-coupling circuit has the \nNBlocks{} symmetry blocks of fixed fluorine and proton total $z$, the largest with \nNBlockLargest{} states, and it does not keep exactly the symmetry that exchanges the two halves of the chain or the symmetries of the methyl groups.

\section{One step per time point: proof}
\label{app:onestep-proof}

\subsection{Setting}
\label{app:onestep-proof:setting}

Two fluorines $f = 1, 2$ with offsets $\nu_1$, $\nu_2$ and $N_{\mathrm H}$ protons $h$ evolve under Eq.~\eqref{eq:hamiltonian}, which we split as
\begin{equation}
\begin{split}
H &= H_Z + H_{\mathrm{FF}} + H_{\mathrm{HH}} + H_{\mathrm{FH}},\\
H_{\mathrm{FF}} &= 2\pi J_{\mathrm{FF}}\,\mathbf I_1\cdot\mathbf I_2,\\
H_{\mathrm{FH}} &= 2\pi\sum_{f}I_f^{z}D_f, \quad D_f = \sum_h J_{fh}I_h^{z},
\end{split}
\label{eq:appB:split}
\end{equation}
with $H_{\mathrm{HH}}$ the proton--proton couplings.
In the molecule the fluorines are isochronous, $\nu_1 = \nu_2 = \nu_{\mathrm F}$; this is assumed everywhere below; Proposition~\ref{prop:perfluorine} of Sec.~\ref{supp:onestep:perfluorine} drops it.
For a fluorine $f$, $\bar f$ denotes the other one.
The observed operators are $I_\pm = I_1^{\pm} + I_2^{\pm}$, times the identity on the protons.
A circuit of $M$ steps for the time $t$, with $\tau = t/M$ and $t_j = j\tau$, is
\begin{equation}
\begin{split}
U_M(t) &= R\,L\,P_M\,L\,P_{M-1}\cdots L\,P_1,\\
L &= \ee^{-\ii\tau H_{\mathrm{FH}}}, \qquad R = \ee^{-\ii H_Z t}.
\end{split}
\label{eq:appB:circuit}
\end{equation}
Here $P_j$ is the block of step $j$: a product, in some order, of one factor $G_e^{(j)}$ per homonuclear pair $e$, acting on the two spins of $e$ only.
For the exact-pair step it is the pair's exact propagator in the interaction frame of its offsets,
\begin{equation}
G_e^{(j)} = \ee^{\ii H_Z^{(e)}t_j}\,\ee^{-\ii(H_Z^{(e)}+H_e)\tau}\,\ee^{-\ii H_Z^{(e)}t_{j-1}},
\label{eq:appB:exactpair}
\end{equation}
with $H_e$ the coupling term of the pair and $H_Z^{(e)}$ its offset term. For the Trotter step it is $G_e^{(j)} = \exp[-\ii\tau\tilde H_e(s_j)]$, with $\tilde H_e(s) = \ee^{\ii H_Zs}H_e\ee^{-\ii H_Zs}$ and $s_j$ the middle of step $j$.
The factor $L$ is the same in both frames because $H_{\mathrm{FH}}$ commutes with $H_Z$. The trace signal is $F(t) = \operatorname{Tr}[I_-U_M^\dagger I_+U_M]$, Eq.~\eqref{eq:fid}.

\subsection{Four lemmas}
\label{app:onestep-proof:lemmas}

\begin{lemma}[end of the circuit]
\label{lem:end}
Let $U = G_2\,Y\,G_1$ with unitary $G_1$, $G_2$, $Y$, and $[G_1, I_+] = 0$. Then $\operatorname{Tr}[I_-U^\dagger I_+U] = \operatorname{Tr}[I_-Y^\dagger (G_2^\dagger I_+G_2)\,Y]$. If moreover $G_2^\dagger I_+G_2 = \ee^{\ii\varphi}I_+$ for a real number $\varphi$, this equals $\ee^{\ii\varphi}\operatorname{Tr}[I_-Y^\dagger I_+Y]$.
\end{lemma}
\noindent Proof. Taking the adjoint of $G_1I_+ = I_+G_1$ gives $I_-G_1^\dagger = G_1^\dagger I_-$, and multiplying by $G_1$ on the left and on the right gives $G_1I_- = I_-G_1$. Then
\begin{align}
\operatorname{Tr}[I_-U^\dagger I_+U]
&= \operatorname{Tr}[I_-G_1^\dagger Y^\dagger (G_2^\dagger I_+G_2)\, Y G_1] \notag\\
&= \operatorname{Tr}[G_1 I_- G_1^\dagger\, Y^\dagger (G_2^\dagger I_+G_2)\, Y]\\
&= \operatorname{Tr}[I_- G_1G_1^\dagger\, Y^\dagger (G_2^\dagger I_+G_2)\, Y] \notag\\
&= \operatorname{Tr}[I_- Y^\dagger (G_2^\dagger I_+G_2)\, Y],
\end{align}
where the second equality moves $G_1$ from the right end to the left end of the trace (cyclicity) and the third uses $G_1I_- = I_-G_1$. Inserting $G_2^\dagger I_+G_2 = \ee^{\ii\varphi}I_+$ gives the second statement. $\square$

\begin{lemma}[pair factors]
\label{lem:pair}
If the fluorines are isochronous, every factor $G_e^{(j)}$ of Eq.~\eqref{eq:appB:circuit}, exact-pair or Trotter, commutes with $I_+$ and $I_-$.
\end{lemma}
\noindent Proof. (a) A proton pair: $G_e^{(j)}$ acts on protons only and $I_\pm$ on fluorines only, so they commute.
(b) The fluorine--fluorine pair, exact-pair factor. Here $H_Z^{(e)} = 2\pi\nu_{\mathrm F}(I_1^z + I_2^z)$. Since $\mathbf I_1\cdot\mathbf I_2 = \tfrac12[(\mathbf I_1+\mathbf I_2)^2 - \mathbf I_1^2 - \mathbf I_2^2]$, with $\mathbf I_f^2 = \tfrac34$ a multiple of the identity and $(\mathbf I_1+\mathbf I_2)^2$ commuting with every component of $\mathbf I_1+\mathbf I_2$, the operator $H_{\mathrm{FF}}$ commutes with $I_1^z+I_2^z$ and with $I_\pm$.
So $H_Z^{(e)}$ and $H_{\mathrm{FF}}$ commute, the three exponentials of Eq.~\eqref{eq:appB:exactpair} combine to $G_e^{(j)} = \ee^{\ii H_Z^{(e)}(t_j - \tau - t_{j-1})}\ee^{-\ii\tau H_{\mathrm{FF}}} = \ee^{-\ii\tau H_{\mathrm{FF}}}$, and this commutes with $I_\pm$.
(c) The F--F pair, Trotter factor. $H_{\mathrm{FF}}$ commutes with the fluorine part of $H_Z$ by (b) and with its proton part trivially, so $\tilde H_{\mathrm{FF}}(s) = H_{\mathrm{FF}}$ and $G_e^{(j)} = \ee^{-\ii\tau H_{\mathrm{FF}}}$, as in (b). $\square$

\begin{lemma}[offset and $I^zI^z$ rotations]
\label{lem:rot}
$R^\dagger I_f^+R = \ee^{2\pi\ii\nu_f t}\,I_f^+$ for $f = 1, 2$, so that $R^\dagger I_+R = \ee^{2\pi\ii\nu_{\mathrm F}t}\,I_+$ for isochronous fluorines; and $\ee^{\ii uH_{\mathrm{FH}}}\,I_f^{+}\,\ee^{-\ii uH_{\mathrm{FH}}} = I_f^{+}\,\ee^{2\pi\ii uD_f}$ for real $u$.
\end{lemma}
\noindent Proof. For one spin, $I^+$ maps the eigenstate of $I^z$ with eigenvalue $m$ to a multiple of the eigenstate with $m+1$, so $\ee^{\ii\phi I^z}I^+\ee^{-\ii\phi I^z}$ multiplies it by $\ee^{\ii\phi(m+1)}\ee^{-\ii\phi m} = \ee^{\ii\phi}$: $\ee^{\ii\phi I^z}I^+\ee^{-\ii\phi I^z} = \ee^{\ii\phi}I^+$.
The proton terms of $H_Z$ and the term of fluorine $\bar f$ commute with $I_f^+$; the term $2\pi\nu_fI_f^z$ gives $\phi = 2\pi\nu_f t$, which proves the first statement. Summing over $f$ with $\nu_1 = \nu_2 = \nu_{\mathrm F}$ gives the second.
For the third, the terms $I_{\bar f}^zD_{\bar f}$ commute with $I_f^+$, and all terms of $H_{\mathrm{FH}}$ commute with each other. In the eigenbasis of the proton operators $I_h^z$, $D_f$ is a number $d$, and the one-spin identity with $\phi = 2\pi ud$ gives the factor $\ee^{2\pi\ii ud}$, which is $\ee^{2\pi\ii uD_f}$ on that basis state. $\square$

\begin{lemma}[parts of the F--F coupling]
\label{lem:ffparts}
For real $\theta$ let $V = \ee^{-\ii\theta\,\mathbf I_1\cdot\mathbf I_2}$, $Z = \ee^{-\ii\theta I_1^zI_2^z}$ and $X = \ee^{-\ii\theta(I_1^xI_2^x + I_1^yI_2^y)}$. Then
(a) $X = VZ^\dagger = Z^\dagger V$;
(b) $Z$ commutes with $H_Z$, $H_{\mathrm{FH}}$ and every proton operator; $V$ commutes with $I_\pm$, with every proton operator and, for isochronous fluorines, with $H_Z$;
(c) $Z^\dagger I_f^+Z = I_f^+\,\ee^{\ii\theta I_{\bar f}^z}$ and $ZI_f^+Z^\dagger = I_f^+\,\ee^{-\ii\theta I_{\bar f}^z}$ for $f = 1, 2$.
\end{lemma}
The proof is in Sec.~\ref{supp:onestep:lemma}.

\subsection{One step: the weak-coupling multiplet}
\label{app:onestep-proof:one}

\begin{proposition}
\label{prop:onestep}
For $M = 1$ and isochronous fluorines, under the conditions of Sec.~\ref{app:onestep-proof:conditions},
$F(t)/F(0) = \ee^{2\pi\ii\nu_{\mathrm F}t}\,\tfrac12\sum_{f}\prod_h\cos(\pi J_{fh}t)$, Eq.~\eqref{eq:multiplet}, for both steps.
\end{proposition}
\noindent Proof. With $M = 1$, $U_1 = R\,L\,P_1$ and $\tau = t$. Lemma~\ref{lem:pair} gives $[P_1, I_+] = 0$, Lemma~\ref{lem:rot} gives $R^\dagger I_+R = \ee^{2\pi\ii\nu_{\mathrm F}t}I_+$, and Lemma~\ref{lem:end} with $G_1 = P_1$, $Y = L$, $G_2 = R$ gives
\begin{equation}
F(t) = \ee^{2\pi\ii\nu_{\mathrm F}t}\operatorname{Tr}[I_-L^\dagger I_+L].
\end{equation}
Lemma~\ref{lem:rot} with $u = t$ gives $L^\dagger I_+L = \sum_f I_f^+\ee^{2\pi\ii tD_f}$. Each term $I_{f'}^-I_f^+\ee^{2\pi\ii tD_f}$ is a product of a fluorine operator and a proton operator, so its trace is the product of the two partial traces:
\begin{equation}
F(t) = \ee^{2\pi\ii\nu_{\mathrm F}t}\sum_{f,f'}\operatorname{Tr}_{\mathrm F}[I_{f'}^-I_f^+]\;\operatorname{Tr}_{\mathrm H}[\ee^{2\pi\ii tD_f}].
\end{equation}
For $f'\neq f$ the fluorine trace is $\operatorname{Tr}[I^-]\operatorname{Tr}[I^+] = 0$. For $f' = f$ it is $\operatorname{Tr}[I^-I^+]\cdot 2 = 2$, because $I^-I^+$ is the projector on the lower state of one spin and the other fluorine contributes the trace of the identity, 2.
The proton trace factorizes over protons because $D_f$ is a sum of commuting one-proton terms:
\begin{equation}
\begin{split}
\operatorname{Tr}_{\mathrm H}[\ee^{2\pi\ii tD_f}] &= \prod_h\big(\ee^{\ii\pi J_{fh}t} + \ee^{-\ii\pi J_{fh}t}\big)\\
&= 2^{N_{\mathrm H}}\prod_h\cos(\pi J_{fh}t),
\end{split}
\end{equation}
using the eigenvalues $\pm\tfrac12$ of $I_h^z$. Hence $F(t) = \ee^{2\pi\ii\nu_{\mathrm F}t}\,2^{N_{\mathrm H}+1}\sum_f\prod_h\cos(\pi J_{fh}t)$.
At $t = 0$ the same steps with $L = R = 1$ give $F(0) = \operatorname{Tr}[I_-I_+] = 2\cdot 2\cdot 2^{N_{\mathrm H}} = 2^{N_{\mathrm H}+2}$, and the ratio is the stated multiplet. $\square$

Checks of Eq.~\eqref{eq:multiplet}: at $t = 0$ it gives 1. In the smallest case, two fluorines and one proton $h$ with $J_{\mathrm{FF}} = 0$ and no homonuclear coupling, $P_1 = 1$ and $H = H_Z + H_{\mathrm{FH}}$ with commuting terms, so $U_1 = RL = \ee^{-\ii Ht}$ is exact; Eq.~\eqref{eq:multiplet} then gives the exact signal $\ee^{2\pi\ii\nu_{\mathrm F}t}\,\tfrac12[\cos(\pi J_{1h}t) + \cos(\pi J_{2h}t)]$, one doublet per fluorine.
Equation~\eqref{eq:multiplet} was compared with dense-matrix evolution of the circuit on fragments of the molecule and on the ten spins of Sec.~\ref{sec:onestep:misses} with every coupling in full, and agrees to rounding error.
Because Lemma~\ref{lem:pair} covers both kinds of pair factor, the exact-pair and Trotter steps give the same trace signal at $M = 1$.

\subsection{The F--F coupling compiled in parts}
\label{app:onestep-proof:ff}

Let $P_{\mathrm H}$ be the product of the proton pair factors of a one-step circuit and $\theta = 2\pi J_{\mathrm{FF}}t$, with $V$, $Z$, $X$ as in Lemma~\ref{lem:ffparts}. Both steps compile $J_{\mathrm{FF}}$ as the factor $\ee^{-\ii tH_{\mathrm{FF}}} = V$ in $P_1$ (Lemma~\ref{lem:pair}(b), (c)).

\begin{proposition}
\label{prop:ffparts}
Let $M = 1$, the fluorines be isochronous and conditions (i)--(iii), (v) and (vi) of Sec.~\ref{app:onestep-proof:conditions} hold.
(a) If the F--F coupling enters only as factors $\ee^{-\ii\theta_k\mathbf I_1\cdot\mathbf I_2}$ ($\theta_k$ real) at an end of the circuit, that is, in $P_1$ or between $L$ and $R$, or does not enter at all, the signal is Eq.~\eqref{eq:multiplet}.
(b) If only its $I_1^zI_2^z$ part enters, as $Z$ in $P_1$, as $Z$ between $L$ and $R$, or as the term $2\pi J_{\mathrm{FF}}I_1^zI_2^z$ added to $H_{\mathrm{FH}}$ in $L$, the signal is Eq.~\eqref{eq:multiplet} times $\cos(\pi J_{\mathrm{FF}}t)$.
(c) If only its flip-flop part enters, as $X$ in $P_1$ or between $L$ and $R$, the signal is Eq.~\eqref{eq:multiplet} times $\cos(\pi J_{\mathrm{FF}}t)$.
\end{proposition}
The proof is in Sec.~\ref{supp:onestep:ff}.

\subsection{Start operator}
\label{app:onestep-proof:start}

For a start operator $A$ on all spins let $F_A(t) = \operatorname{Tr}[A\,U^\dagger I_+U]$, so that $F = F_{I_-}$. Let $S^z = I_1^z + I_2^z$ and $\Pi_m$ the projector on $S^z = m$, times the identity on the protons. Every circuit of this appendix commutes with $S^z$: $H_Z$ and $H_{\mathrm{FH}}$ are sums of products of $z$ operators, proton factors act on other spins, and $H_{\mathrm{FF}}$, $\tilde H_{\mathrm{FF}}(s)$, $V$, $Z$ and $X$ commute with $S^z$ (proof of Lemma~\ref{lem:pair}(b); Lemma~\ref{lem:ffparts}(a)). So does every circuit of the device scans. The one-step Trotter circuit and the three-step circuit are built from the factors above (one Trotter step; three exact-pair steps). In the strong-coupling circuit and in the methyl-coupled variant every gate other than the F--F gate acts on the fluorines only through $I_1^z$ and $I_2^z$, as $z$ controls or in $I^zI^z$ rotations. The F--F gate (Appendix~\ref{app:circuit:ff}) is generated by $2\pi J_{\mathrm{FF}}I_1^zI_2^z$ and by the part of the flip-flop $2\pi J_{\mathrm{FF}}(I_1^xI_2^x + I_1^yI_2^y)$ between exactly degenerate levels of a core Hamiltonian that conserves $I_1^z$ and $I_2^z$; the projectors on these levels and the flip-flop both commute with $S^z$, so this part does.

\begin{proposition}
\label{prop:start}
Let $U$ commute with $S^z$.
(a) $F_A = F_{A_{-1}}$ with $A_{-1} = \sum_m\Pi_mA\,\Pi_{m+1}$, the part of $A$ that lowers $S^z$ by one. For $A = |{+x},{+x}\rangle\langle{+x},{+x}|$ on the fluorines, times the identity on the protons, $A_{-1} = \tfrac14I_-$, so $F_A(t)/F_A(0) = F(t)/F(0)$. For $A = |{-x},{-x}\rangle\langle{-x},{-x}|$, $A_{-1} = -\tfrac14I_-$ and $F_A = -\tfrac14F$, so the signals of the two preparation signs, each multiplied by its sign, are equal.
(b) The mean of $\bigotimes_h|s_hx\rangle\langle s_hx|$ over the $2^{N_{\mathrm H}}$ sign patterns $s_h = \pm$ is $2^{-N_{\mathrm H}}$ times the identity on the protons.
\end{proposition}
\noindent Proof. (a) $U$ commutes with each $\Pi_m$, and $I_+\Pi_m = \Pi_{m+1}I_+$ because $I_+$ raises $S^z$ by one. So $B = U^\dagger I_+U$ obeys $B\,\Pi_m = U^\dagger I_+\Pi_mU = U^\dagger\Pi_{m+1}I_+U = \Pi_{m+1}B$. With $\sum_m\Pi_m = 1$ and cyclicity, $\operatorname{Tr}[AB] = \sum_m\operatorname{Tr}[AB\,\Pi_m] = \sum_m\operatorname{Tr}[A\,\Pi_{m+1}B\,\Pi_m] = \sum_m\operatorname{Tr}[\Pi_mA\,\Pi_{m+1}B] = \operatorname{Tr}[A_{-1}B]$.
For one fluorine $|{+x}\rangle\langle{+x}| = \tfrac12 + I^x = \tfrac12 + \tfrac12(I^+ + I^-)$. In the product over the two fluorines every term changes $S^z$ by a fixed amount, and a term $T$ that lowers $S^z$ by one obeys $\sum_m\Pi_mT\,\Pi_{m+1} = T$, while every other term gives zero. The terms that lower $S^z$ by one are $\tfrac12\cdot\tfrac12I_2^- + \tfrac12I_1^-\cdot\tfrac12 = \tfrac14I_-$. Hence $F_A = \tfrac14F$ at every $t$, and the normalized signals agree. For $|{-x}\rangle\langle{-x}| = \tfrac12 - I^x$ on both fluorines the terms that lower $S^z$ by one change sign, so $A_{-1} = -\tfrac14I_-$ and $F_A = -\tfrac14F$.
(b) For one proton $|{\pm x}\rangle\langle{\pm x}| = \tfrac12 \pm I^x$, so the mean over the two signs is $\tfrac12$ times the identity. The sign of each proton runs over both values independently, so the mean of the product is the product of the means, $2^{-N_{\mathrm H}}$ times the identity. Since $F_A$ is linear in $A$, the mean of $F_A$ over the patterns is the signal with the identity on the protons. $\square$

\subsection{Conditions}
\label{app:onestep-proof:conditions}

Conditions, each used in a step above:
(i) one step per time point;
(ii) a start operator that is the identity on the protons, used in Lemma~\ref{lem:end} through $[G_1, I_-] = 0$ and in the proton trace. The identity on the protons cannot be replaced by one product state in general (Sec.~\ref{supp:onestep:start}); the device's draw of $\pm x$ proton states gives it on average (Proposition~\ref{prop:start}(b)). The fluorine part need not be $I_-$: any start operator whose part that lowers $S^z$ by one is proportional to $I_-$ gives the same normalized signal (Proposition~\ref{prop:start}(a)). The signal of a single-fluorine observable with $J_{\mathrm{FF}} = 0$ is derived in Sec.~\ref{supp:onestep:single};
(iii) all fluorine--proton rotations on one side of the pair factors: if $L$ is split around $P_1$, the block no longer stands at an end of the circuit;
(iv) isochronous fluorines, used in Lemma~\ref{lem:pair}(b) and in the common phase of Eq.~\eqref{eq:multiplet}; with $J_{\mathrm{FF}} = 0$ and unequal offsets the form of Proposition~\ref{prop:perfluorine} of Sec.~\ref{supp:onestep:perfluorine} holds;
(v) fluorine--proton couplings of the form $I_f^zI_h^z$, used in Lemma~\ref{lem:rot};
(vi) pair factors on same-isotope pairs only, used in Lemma~\ref{lem:pair};
(vii) $J_{\mathrm{FF}}$ compiled as whole factors $\ee^{-\ii\theta\,\mathbf I_1\cdot\mathbf I_2}$ at an end of the circuit, as both steps compile it, or not at all; compiling only its $I_1^zI_2^z$ part, at an end of the circuit or as a term of $L$, or only its flip-flop part, at an end of the circuit, multiplies Eq.~\eqref{eq:multiplet} by $\cos(\pi J_{\mathrm{FF}}t)$ (Proposition~\ref{prop:ffparts}).
``Weak-coupling'' here means $J_{\mathrm{HH}} = 0$ and $J_{\mathrm{FF}} = 0$.

\subsection{Several steps}
\label{app:onestep-proof:several}

\begin{proposition}
\label{prop:several}
Let the fluorines be isochronous and $M\ge2$.
(a) For the circuit of Eq.~\eqref{eq:appB:circuit}, in which every step applies its block and then $L$,
\begin{equation}
\begin{split}
F(t) &= \ee^{2\pi\ii\nu_{\mathrm F}t}\operatorname{Tr}[I_-Y^\dagger I_+Y],\\
Y &= L\,P_M\,L\,P_{M-1}\cdots P_2\,L,
\end{split}
\label{eq:appB:several}
\end{equation}
so the pair factors of the first step do not enter the signal, and $M-1$ blocks remain, each between two fluorine--proton layers.
(b) In the palindromic order, steps $1, 3, \dots$ apply $P_j$ and then $L$, and steps $2, 4, \dots$ apply $L$ and then $P_j'$, the factors of $P_j$ in reverse order. For $M = 2$ the signal is Eq.~\eqref{eq:multiplet}. For $M = 3$, $F(t) = \ee^{2\pi\ii\nu_{\mathrm F}t}\operatorname{Tr}[I_-Y_3^\dagger I_+Y_3]$ with $Y_3 = L\,P_3P_2'\,L^2$: the factors of step 1 do not enter, and those of steps 2 and 3 act as one block between two fluorine--proton layers.
\end{proposition}
\noindent Proof. (a) Lemma~\ref{lem:pair} gives $[P_1, I_+] = 0$, and Lemma~\ref{lem:end} with $G_1 = P_1$, $G_2 = R$ and Lemma~\ref{lem:rot} give Eq.~\eqref{eq:appB:several}.
(b) With the order stated, $U_2 = R\,P_2'\,L\,L\,P_1$ and $U_3 = R\,L\,P_3\,P_2'\,L\,L\,P_1$. Here $L^2 = \ee^{-\ii t H_{\mathrm{FH}}}$ for $M = 2$, the layer of the one-step circuit.
For $M = 2$, $P_2'$ commutes with $I_+$ by Lemma~\ref{lem:pair}, so $(RP_2')^\dagger I_+RP_2' = P_2'^\dagger R^\dagger I_+RP_2' = \ee^{2\pi\ii\nu_{\mathrm F}t}I_+$, and Lemma~\ref{lem:end} with $G_1 = P_1$, $Y = L^2$, $G_2 = RP_2'$ gives $F(t) = \ee^{2\pi\ii\nu_{\mathrm F}t}\operatorname{Tr}[I_-(L^2)^\dagger I_+L^2]$, the first displayed equation of the proof of Proposition~\ref{prop:onestep}; its remaining steps give Eq.~\eqref{eq:multiplet}.
For $M = 3$, Lemma~\ref{lem:end} with $G_1 = P_1$, $Y = Y_3$, $G_2 = R$ gives the stated form. $\square$
The three-step circuit of Sec.~\ref{sec:onestep:circuit} and those of Appendix~\ref{app:ladder:orders} in every order except the split order are of these two kinds, so the pair factors of their first step do not change the signal.

\textit{The palindromic order for any $M$.} For $\ell \ge 1$ let $\Lambda_\ell = P_{2\ell+1}P_{2\ell}'$, the factors of steps $2\ell$ and $2\ell+1$. For odd $M \ge 3$,
\begin{equation}
\begin{split}
F(t) &= \ee^{2\pi\ii\nu_{\mathrm F}t}\operatorname{Tr}[I_-Y_M^\dagger I_+Y_M],\\
Y_M &= L\,\Lambda_{(M-1)/2}\,L^2\,\Lambda_{(M-3)/2}\,L^2\cdots L^2\,\Lambda_1\,L^2,
\end{split}
\end{equation}
which for $M = 3$ is $Y_3 = L\,\Lambda_1\,L^2$ of Proposition~\ref{prop:several}(b); for even $M \ge 2$ the same holds with $Y_M = L^2\,\Lambda_{(M-2)/2}\,L^2\cdots L^2\,\Lambda_1\,L^2$, which is $L^2$ for $M = 2$.
So for even $M$ the factors of the last step do not enter either, and $\lfloor(M-1)/2\rfloor$ blocks remain, each a merged pair of steps between two fluorine--proton layers; for $M = 4$, $Y_4 = L^2\,P_3P_2'\,L^2$, one merged block between $L^2$ and $L^2$, as for $M = 3$ one block remains.

\noindent Proof. Step $j$ multiplies the circuit from the left by $C_j = L\,P_j$ for odd $j$ and by $C_j = P_j'\,L$ for even $j$, and $U_M = R\,W_M$ with $W_j = C_j\cdots C_1$.
We show by induction on $\ell \ge 0$ that $W_{2\ell+1} = L\,\Lambda_\ell\,L^2\cdots L^2\,\Lambda_1\,L^2\,P_1$ and $W_{2\ell+2} = P_{2\ell+2}'\,L^2\,\Lambda_\ell\,L^2\cdots L^2\,\Lambda_1\,L^2\,P_1$, where for $\ell = 0$ the blocks are absent: $W_1 = L\,P_1$ and $W_2 = P_2'\,L\,L\,P_1 = P_2'\,L^2\,P_1$.
If the form of $W_{2\ell+1}$ holds, $W_{2\ell+2} = C_{2\ell+2}W_{2\ell+1} = P_{2\ell+2}'\,L\cdot L\,\Lambda_\ell\cdots P_1 = P_{2\ell+2}'\,L^2\,\Lambda_\ell\cdots P_1$; if that of $W_{2\ell+2}$ holds, $W_{2\ell+3} = C_{2\ell+3}W_{2\ell+2} = L\,P_{2\ell+3}P_{2\ell+2}'\,L^2\,\Lambda_\ell\cdots P_1 = L\,\Lambda_{\ell+1}\,L^2\,\Lambda_\ell\cdots P_1$.
For odd $M = 2\ell+1$, $U_M = R\,Y_M\,P_1$, and Lemma~\ref{lem:end} with $G_1 = P_1$, $Y = Y_M$, $G_2 = R$, with $[P_1, I_+] = 0$ (Lemma~\ref{lem:pair}) and $R^\dagger I_+R = \ee^{2\pi\ii\nu_{\mathrm F}t}I_+$ (Lemma~\ref{lem:rot}), gives the stated form.
For even $M = 2\ell+2$, $U_M = R\,P_M'\,Y_M\,P_1$. Here $P_M'$ is a product of pair factors, each commuting with $I_+$ (Lemma~\ref{lem:pair}), so $P_M'^\dagger I_+P_M' = P_M'^\dagger P_M'I_+ = I_+$ and $(RP_M')^\dagger I_+RP_M' = P_M'^\dagger(R^\dagger I_+R)P_M' = \ee^{2\pi\ii\nu_{\mathrm F}t}I_+$; Lemma~\ref{lem:end} with $G_1 = P_1$, $Y = Y_M$, $G_2 = RP_M'$ gives the stated form.
The number of blocks $\Lambda_\ell$ in $Y_M$ is $(M-1)/2$ for odd $M$ and $(M-2)/2$ for even $M$, in both cases $\lfloor(M-1)/2\rfloor$. $\square$
This argument removes only the factors of the first and, for even $M$, the last step; whether a remaining block changes the signal depends on its factors, as discussed next.

A proton factor of a pair $(a, b)$ commutes with $I_a^z + I_b^z$: the coupling term $2\pi J_{ab}\mathbf I_a\cdot\mathbf I_b$ commutes with it by the argument of Lemma~\ref{lem:pair}(b) for spins $a$ and $b$, and the offset terms are sums of $z$ operators, so the exponentials of Eq.~\eqref{eq:appB:exactpair}, the operator $\tilde H_e(s)$ and hence the Trotter factor commute with it.
If $J_{fa} = J_{fb}$ for both fluorines, $D_f = J_{fa}(I_a^z + I_b^z)$ plus terms of other protons, so the factor commutes with $D_1$ and $D_2$, and hence with $L$.
In the difluoroheptane the two protons of every coupled proton pair couple unequally to at least one fluorine (Appendix~\ref{supp:shifts}): the central CH$_2$ protons, and each CHF proton with each central CH$_2$ proton, couple unequally to both fluorines; each outer CH$_2$ pair, each CHF proton with an outer CH$_2$ proton and each methyl proton with an outer CH$_2$ proton couple unequally to one.
So this argument applies to none of the proton factors, which can act from $M = 2$ on.
The F--F factor of step 2 meets $L^\dagger I_+L = \sum_f I_f^+Q_f$ with $Q_f = \ee^{2\pi\ii\tau D_f}$. Writing this as $I_+\tfrac12(Q_1+Q_2) + (I_1^+ - I_2^+)\tfrac12(Q_1-Q_2)$, the first term commutes with $H_{\mathrm{FF}}$ by Lemma~\ref{lem:pair}(b), while
\begin{equation}
[\mathbf I_1\cdot\mathbf I_2,\; I_1^+ - I_2^+] = 2\,(I_1^+I_2^z - I_1^zI_2^+),
\end{equation}
from $[I^x, I^+] = -I^z$, $[I^y, I^+] = -\ii I^z$ and $[I^z, I^+] = I^+$, which give $[\mathbf I_1\cdot\mathbf I_2, I_1^+] = I_1^+I_2^z - I_1^zI_2^+$ and, by exchanging the spins, $[\mathbf I_1\cdot\mathbf I_2, I_2^+] = I_2^+I_1^z - I_2^zI_1^+$.
So wherever $Q_1\neq Q_2$, that is, wherever the protons' fields on the two fluorines differ, $J_{\mathrm{FF}}$ can enter from $M = 2$ on.
With several steps, then, the remaining blocks stand between fluorine--proton layers, where exact-pair and Trotter steps differ; Sec.~\ref{sec:multistep} compares them.

\subsection{Proof of Lemma~\ref{lem:ffparts}}
\label{supp:onestep:lemma}
\noindent Proof. (a) Write $S^z = I_1^z + I_2^z$ and $\mathbf S = \mathbf I_1 + \mathbf I_2$. Since $(I_f^z)^2 = \tfrac14$, $(S^z)^2 = \tfrac12 + 2I_1^zI_2^z$, so $I_1^zI_2^z = \tfrac12[(S^z)^2 - \tfrac12]$; by the proof of Lemma~\ref{lem:pair}(b), $\mathbf I_1\cdot\mathbf I_2 = \tfrac12(\mathbf S^2 - \tfrac32)$.
The operator $\mathbf S^2$ commutes with $S^z$ and hence with $(S^z)^2$, so $\mathbf I_1\cdot\mathbf I_2$ and $I_1^zI_2^z$ commute, and so does their difference $I_1^xI_2^x + I_1^yI_2^y$ with each of them.
For commuting Hermitian $A$ and $B$, $\ee^{-\ii\theta(A-B)} = \ee^{-\ii\theta A}\ee^{\ii\theta B} = \ee^{\ii\theta B}\ee^{-\ii\theta A}$; with $A = \mathbf I_1\cdot\mathbf I_2$ and $B = I_1^zI_2^z$ this is (a).
(b) $H_Z$ and $H_{\mathrm{FH}}$ are sums of products of $z$ operators, which commute with $I_1^zI_2^z$, and proton operators act on other spins. $V$ commutes with $I_\pm$ and $S^z$ by the proof of Lemma~\ref{lem:pair}(b); for $\nu_1 = \nu_2 = \nu_{\mathrm F}$ the fluorine part of $H_Z$ is $2\pi\nu_{\mathrm F}S^z$, and the proton part acts on other spins.
(c) In the eigenbasis of $I_{\bar f}^z$ with eigenvalue $m$, $Z$ acts on fluorine $f$ as $\ee^{-\ii\theta mI_f^z}$, and the one-spin identity in the proof of Lemma~\ref{lem:rot} with $\phi = \theta m$ gives $Z^\dagger I_f^+Z = \ee^{\ii\theta m}I_f^+$ there. Since $I_{\bar f}^z$ commutes with $I_f^+$, this is $I_f^+\ee^{\ii\theta I_{\bar f}^z}$ on every such eigenspace. Replacing $\theta$ by $-\theta$ exchanges $Z$ and $Z^\dagger$ and gives the second identity. $\square$

\subsection{Fluorines with unequal offsets}
\label{supp:onestep:perfluorine}
\begin{proposition}
\label{prop:perfluorine}
Let the fluorines have offsets $\nu_1$ and $\nu_2$, equal or not, and let $J_{\mathrm{FF}} = 0$. For $M = 1$, under conditions (i)--(iii), (v) and (vi) of Sec.~\ref{app:onestep-proof:conditions}, both steps give
\begin{equation}
F(t)/F(0) = \tfrac12\sum_{f}\ee^{2\pi\ii\nu_f t}\prod_h\cos(\pi J_{fh}t).
\label{eq:appB:perfluorine}
\end{equation}
\end{proposition}
\noindent Proof. With $J_{\mathrm{FF}} = 0$ there is no fluorine--fluorine pair factor, so $P_1$ is a product of proton factors and commutes with $I_+$ by Lemma~\ref{lem:pair}(a), which does not use the offsets. Lemma~\ref{lem:end} with $G_1 = P_1$, $Y = L$, $G_2 = R$ and the first statement of Lemma~\ref{lem:rot} give $F(t) = \sum_f\ee^{2\pi\ii\nu_f t}\operatorname{Tr}[I_-L^\dagger I_f^+L]$.
The third statement of Lemma~\ref{lem:rot}, which does not use the offsets either, gives $L^\dagger I_f^+L = I_f^+\ee^{2\pi\ii tD_f}$, and the partial traces of the proof of Proposition~\ref{prop:onestep} give $\operatorname{Tr}[I_-I_f^+\ee^{2\pi\ii tD_f}] = 2\cdot2^{N_{\mathrm H}}\prod_h\cos(\pi J_{fh}t)$. With $F(0) = 2^{N_{\mathrm H}+2}$ this is Eq.~\eqref{eq:appB:perfluorine}. $\square$
For $\nu_1 = \nu_2$ Eq.~\eqref{eq:appB:perfluorine} is Eq.~\eqref{eq:multiplet}. With $J_{\mathrm{FF}}\neq0$ and $\nu_1\neq\nu_2$ the step of Lemma~\ref{lem:pair}(b) that combines the exponentials fails, because $H_Z^{(e)}$ no longer commutes with $H_{\mathrm{FF}}$, and neither proof applies.

\subsection{Proof of Proposition~\ref{prop:ffparts}}
\label{supp:onestep:ff}
\noindent Proof. (a) Let $V_P$ be the product of the factors in $P_1$ and $V_R$ that of the factors between $L$ and $R$, each the identity if there are none; each factor is of the form of $V$ with its own angle. Then $U = R\,V_R\,L\,P_{\mathrm H}V_P = V_R\,R\,L\,P_{\mathrm H}V_P$, since $V_R$ commutes with $R$ (Lemma~\ref{lem:ffparts}(b)). $P_{\mathrm H}V_P$ commutes with $I_+$ (Lemma~\ref{lem:pair}(a), Lemma~\ref{lem:ffparts}(b)), and $(V_RR)^\dagger I_+V_RR = R^\dagger V_R^\dagger I_+V_RR = R^\dagger I_+R = \ee^{2\pi\ii\nu_{\mathrm F}t}I_+$. Lemma~\ref{lem:end} with $G_1 = P_{\mathrm H}V_P$, $Y = L$, $G_2 = V_RR$ gives $F(t) = \ee^{2\pi\ii\nu_{\mathrm F}t}\operatorname{Tr}[I_-L^\dagger I_+L]$, and the proof of Proposition~\ref{prop:onestep} goes on from this equation unchanged.
(b) $Z$ commutes with $P_{\mathrm H}$, $L$ and $R$ (Lemma~\ref{lem:ffparts}(b)). With $Z$ in $P_1$, $U = R\,L\,P_{\mathrm H}Z = Z\,R\,L\,P_{\mathrm H}$; with $Z$ between $L$ and $R$, $U = R\,Z\,L\,P_{\mathrm H} = Z\,R\,L\,P_{\mathrm H}$. In $L$, the layer becomes $\ee^{-\ii t(H_{\mathrm{FH}} + 2\pi J_{\mathrm{FF}}I_1^zI_2^z)} = L\,Z$, because the two terms commute, and $U = R\,L\,Z\,P_{\mathrm H} = Z\,R\,L\,P_{\mathrm H}$. So in all three cases $U = Z\,R\,L\,P_{\mathrm H}$.
Lemma~\ref{lem:end} with $G_1 = P_{\mathrm H}$, $Y = L$, $G_2 = ZR$, Lemma~\ref{lem:ffparts}(c), and Lemma~\ref{lem:rot} together with $[R, I_{\bar f}^z] = 0$ give
\begin{equation}
\begin{split}
F(t) &= \operatorname{Tr}\big[I_-L^\dagger R^\dagger (Z^\dagger I_+Z) RL\big]\\
&= \ee^{2\pi\ii\nu_{\mathrm F}t}\sum_f\operatorname{Tr}\big[I_-L^\dagger I_f^+\ee^{\ii\theta I_{\bar f}^z}L\big].
\end{split}
\end{equation}
$L$ commutes with $I_{\bar f}^z$, and $L^\dagger I_f^+L = I_f^+\ee^{2\pi\ii tD_f}$ (Lemma~\ref{lem:rot}), so each term is $\sum_{f'}\operatorname{Tr}_{\mathrm F}[I_{f'}^-I_f^+\ee^{\ii\theta I_{\bar f}^z}]\,\operatorname{Tr}_{\mathrm H}[\ee^{2\pi\ii tD_f}]$.
For $f' = f$ the fluorine trace is $\operatorname{Tr}[I^-I^+]\operatorname{Tr}[\ee^{\ii\theta I^z}] = \ee^{\ii\theta/2} + \ee^{-\ii\theta/2} = 2\cos(\pi J_{\mathrm{FF}}t)$. For $f' = \bar f$ the operator on fluorine $f$ is $I_f^+$, whose trace is 0. With the proton trace of the proof of Proposition~\ref{prop:onestep}, $F(t) = \ee^{2\pi\ii\nu_{\mathrm F}t}\,2\cos(\pi J_{\mathrm{FF}}t)\,2^{N_{\mathrm H}}\sum_f\prod_h\cos(\pi J_{fh}t)$, while $F(0) = 2^{N_{\mathrm H}+2}$ as before, because every factor is the identity at $t = 0$. The ratio is Eq.~\eqref{eq:multiplet} times $\cos(\pi J_{\mathrm{FF}}t)$.
(c) By Lemma~\ref{lem:ffparts}(a), $X = Z^\dagger V$, and $Z^\dagger$ and $V$ commute with $R$ and with each other (Lemma~\ref{lem:ffparts}(a), (b)); $Z^\dagger$ also commutes with $L$ and $P_{\mathrm H}$. With $X$ in $P_1$, $U = R\,L\,P_{\mathrm H}Z^\dagger V = Z^\dagger R\,L\,(P_{\mathrm H}V)$; with $X$ between $L$ and $R$, $U = R\,Z^\dagger V\,L\,P_{\mathrm H} = VZ^\dagger R\,L\,P_{\mathrm H}$.
In the first case Lemma~\ref{lem:end} applies with $G_1 = P_{\mathrm H}V$ and $G_2 = Z^\dagger R$, in the second with $G_1 = P_{\mathrm H}$ and $G_2 = VZ^\dagger R$; in both $G_2^\dagger I_+G_2 = R^\dagger (ZI_+Z^\dagger) R$, since $V$ commutes with $I_+$. By Lemma~\ref{lem:ffparts}(c) this is the expression of (b) with $\theta$ replaced by $-\theta$, and the steps of (b) give the fluorine trace $2\cos(-\pi J_{\mathrm{FF}}t) = 2\cos(\pi J_{\mathrm{FF}}t)$. $\square$
If the $I_1^zI_2^z$ part is put into $L$ and the flip-flop part into $P_1$, the two parts recombine: $U = R\,L\,Z\,P_{\mathrm H}Z^\dagger V = R\,L\,P_{\mathrm H}V$, which is case (a).
The proof thus covers factors in $P_1$ or between $L$ and $R$, at the two ends of the circuit, and the $I_1^zI_2^z$ part as a term of $L$; a factor placed between two parts of $L$ stands at neither end.

\subsection{A third part of Proposition~\ref{prop:start}}
\label{supp:onestep:start}
(c) The identity on the protons cannot be replaced by one product state in general. Let $N_{\mathrm H} = 2$, with protons $a$ and $b$ coupled by $J$ and $\Delta = \nu_a - \nu_b$, let fluorine 1 couple to proton $a$ only, by $J_{\mathrm F}$, fluorine 2 to neither, and $J_{\mathrm{FF}} = 0$. For one exact-pair step and $A = I_-$ times $|{+x},{+x}\rangle\langle{+x},{+x}|$ on the protons,
\begin{equation}
\begin{split}
\frac{F_A(t)}{F_A(0)} - S^{(1)}(t) &= \frac{\ii}{4}\,\ee^{2\pi\ii\nu_{\mathrm F}t}\sin(\pi J_{\mathrm F}t)\\
&\quad\frac{J\Delta}{\Omega^2}\,\big(1 - \cos 2\pi\Omega t\big),\\
\Omega &= (\Delta^2 + J^2)^{1/2},
\end{split}
\label{eq:appB:counter}
\end{equation}
with $S^{(1)}$ of Eq.~\eqref{eq:multiplet}, which is not zero when $J\Delta\neq0$, $\sin(\pi J_{\mathrm F}t)\neq0$ and $\Omega t$ is not an integer.
\noindent Proof.
(c) Here $D_1 = J_{\mathrm F}I_a^z$, $D_2 = 0$, $P_1 = G_{ab}$ is the exact-pair factor of the pair over $[0, t]$, and $U = R\,L\,G_{ab}$. Lemma~\ref{lem:rot} gives $R^\dagger I_+R = \ee^{2\pi\ii\nu_{\mathrm F}t}I_+$ and $L^\dagger I_+L = I_1^+\ee^{2\pi\ii tJ_{\mathrm F}I_a^z} + I_2^+$. $G_{ab}$ acts on the protons only, so with $|\psi\rangle = |{+x},{+x}\rangle$ and $\langle Q\rangle = \langle\psi|G_{ab}^\dagger QG_{ab}|\psi\rangle$,
\begin{equation}
F_A(t) = \ee^{2\pi\ii\nu_{\mathrm F}t}\big(\operatorname{Tr}_{\mathrm F}[I_-I_1^+]\,\langle\ee^{2\pi\ii tJ_{\mathrm F}I_a^z}\rangle + \operatorname{Tr}_{\mathrm F}[I_-I_2^+]\big).
\end{equation}
Both fluorine traces are 2 (proof of Proposition~\ref{prop:onestep}), and $F_A(0) = \operatorname{Tr}_{\mathrm F}[I_-I_+] = 4$, so $F_A(t)/F_A(0) = \ee^{2\pi\ii\nu_{\mathrm F}t}\,\tfrac12\big(\langle\ee^{2\pi\ii tJ_{\mathrm F}I_a^z}\rangle + 1\big)$.
Since $(2I_a^z)^2 = 1$, $\ee^{2\pi\ii tJ_{\mathrm F}I_a^z} = \cos(\pi J_{\mathrm F}t) + 2\ii\sin(\pi J_{\mathrm F}t)\,I_a^z$. For this system $S^{(1)}(t) = \ee^{2\pi\ii\nu_{\mathrm F}t}\,\tfrac12[\cos(\pi J_{\mathrm F}t) + 1]$, so the difference is $\ii\,\ee^{2\pi\ii\nu_{\mathrm F}t}\sin(\pi J_{\mathrm F}t)\,\langle I_a^z\rangle$.
By Eq.~\eqref{eq:appB:exactpair}, $G_{ab} = \ee^{\ii H_Z^{(ab)}t}\ee^{-\ii Kt}$ with $K = H_Z^{(ab)} + 2\pi J\,\mathbf I_a\cdot\mathbf I_b$, and the first factor commutes with $I_a^z$, so $\langle I_a^z\rangle = \langle\psi|\ee^{\ii Kt}I_a^z\ee^{-\ii Kt}|\psi\rangle$.
Write $|\psi\rangle = \tfrac12|{\uparrow\uparrow}\rangle + \tfrac12|{\downarrow\downarrow}\rangle + 2^{-1/2}|\phi\rangle$ with $|\phi\rangle = 2^{-1/2}(|{\uparrow\downarrow}\rangle + |{\downarrow\uparrow}\rangle)$. $K$ and $I_a^z$ commute with $I_a^z + I_b^z$, so the three parts evolve separately and $\langle I_a^z\rangle$ has no cross terms between them. $|{\uparrow\uparrow}\rangle$ and $|{\downarrow\downarrow}\rangle$ are eigenstates of $K$ and contribute $\tfrac14\cdot\tfrac12 + \tfrac14\cdot(-\tfrac12) = 0$. Hence $\langle I_a^z\rangle = \tfrac12\langle\phi(t)|I_a^z|\phi(t)\rangle$ with $|\phi(t)\rangle = \ee^{-\ii Kt}|\phi\rangle$.
On the basis $|{\uparrow\downarrow}\rangle$, $|{\downarrow\uparrow}\rangle$ with Pauli matrices $\sigma$, $I_a^z = \tfrac12\sigma_z$; the offsets give $2\pi(\tfrac12\nu_a - \tfrac12\nu_b)\sigma_z = \pi\Delta\sigma_z$; $2\pi JI_a^zI_b^z$ gives $-\tfrac12\pi J$ times the identity; and the flip-flop $2\pi J\cdot\tfrac12(I_a^+I_b^- + I_a^-I_b^+)$ gives $\pi J\sigma_x$. So $K = \pi\Omega\,\mathbf n\cdot\bm\sigma - \tfrac12\pi J$ with $\mathbf n = (J, 0, \Delta)/\Omega$, and $\ee^{-\ii Kt}$ rotates the Bloch vector of $|\phi\rangle$, $\mathbf r = (1, 0, 0)$, about $\mathbf n$ by the angle $\xi = 2\pi\Omega t$.
By Rodrigues' formula the rotated vector is $\mathbf r\cos\xi + (\mathbf n\times\mathbf r)\sin\xi + \mathbf n(\mathbf n\cdot\mathbf r)(1 - \cos\xi)$. Its $z$ component is $0 + 0 + n_zn_x(1 - \cos\xi)$, since $r_z = 0$ and $(\mathbf n\times\mathbf r)_z = n_xr_y - n_yr_x = 0$. So $\langle\phi(t)|\sigma_z|\phi(t)\rangle = (J\Delta/\Omega^2)(1 - \cos 2\pi\Omega t)$, $\langle I_a^z\rangle = \tfrac14(J\Delta/\Omega^2)(1 - \cos 2\pi\Omega t)$, and the difference is Eq.~\eqref{eq:appB:counter}. $\square$
As a check against (b): for the two patterns with unequal signs the zero-quantum part of the proton state is proportional to $2^{-1/2}(|{\uparrow\downarrow}\rangle - |{\downarrow\uparrow}\rangle)$, whose Bloch vector is $-\mathbf r$, so the difference changes sign, and its mean over the four patterns is zero.

\subsection{A single-fluorine observable}
\label{supp:onestep:single}
With $J_{\mathrm{FF}} = 0$ a single-fluorine observable, $I_f^-$ and $I_f^+$ in place of $I_-$ and $I_+$, gives the signal $F_f(t) = \operatorname{Tr}[I_f^-U^\dagger I_f^+U]$ with $F_f(t)/F_f(0) = \ee^{2\pi\ii\nu_f t}\prod_h\cos(\pi J_{fh}t)$, twice the term of fluorine $f$ in Eq.~\eqref{eq:appB:perfluorine}: the proof of Proposition~\ref{prop:perfluorine} with $I_\pm$ replaced by $I_f^\pm$ gives $F_f(t) = \ee^{2\pi\ii\nu_f t}\operatorname{Tr}[I_f^-I_f^+\ee^{2\pi\ii tD_f}] = \ee^{2\pi\ii\nu_f t}\,2\cdot2^{N_{\mathrm H}}\prod_h\cos(\pi J_{fh}t)$, and $F_f(0) = \operatorname{Tr}[I_f^-I_f^+] = 2\cdot2^{N_{\mathrm H}}$.

\section{Pair errors}
\label{app:pair}

\subsection{One pair and its lines}
\label{app:pair:setup}

Take one homonuclear pair $e = (i,j)$ with offsets $\nu_i > \nu_j$, $\Delta\nu = \nu_i - \nu_j$, and coupling $J$, alone.
Its Hamiltonian is $H = H_Z + H_e$ with $H_Z = 2\pi(\nu_iI_i^z + \nu_jI_j^z)$ and $H_e = 2\pi J\,\mathbf I_i\cdot\mathbf I_j$, Eq.~\eqref{eq:hamiltonian}.
Products of operators act from right to left. We write $x = \pi\Delta\nu\,\tau$, $y = \pi J\tau$, $\alpha = |J/\Delta\nu| = |y|/x$ and $\operatorname{sinc}u = (\sin u)/u$.

\textit{The rotating flip-flop.} For one spin, $[I^z, I^\pm] = \pm I^\pm$. The function $f(\theta) = \ee^{\ii\theta I^z}I^+\ee^{-\ii\theta I^z}$ obeys $f'(\theta) = \ee^{\ii\theta I^z}\,\ii[I^z, I^+]\,\ee^{-\ii\theta I^z} = \ii f(\theta)$ with $f(0) = I^+$, so $f(\theta) = \ee^{\ii\theta}I^+$; likewise $I^-$ acquires $\ee^{-\ii\theta}$.
With $\theta = 2\pi\nu_it$ for spin $i$ and $\theta = 2\pi\nu_jt$ for spin $j$,
\begin{equation}
\ee^{\ii H_Zt}\,I_i^+I_j^-\,\ee^{-\ii H_Zt} = \ee^{2\pi\ii\Delta\nu t}\,I_i^+I_j^-.
\label{eq:app:pair:conj}
\end{equation}
Since $\mathbf I_i\cdot\mathbf I_j = I_i^zI_j^z + \tfrac12(I_i^+I_j^- + I_i^-I_j^+)$ and $I_i^zI_j^z$ commutes with $H_Z$, Eq.~\eqref{eq:app:pair:conj} gives Eq.~\eqref{eq:multistep:rot}.
For $\Delta\nu = 0$ the coupling is static, and so is a heteronuclear $I_i^zI_j^z$ coupling.

\textit{The doublet.} The states $\lvert\uparrow\uparrow\rangle$ and $\lvert\downarrow\downarrow\rangle$ are eigenstates of $H_Z$ and of $H_e$, and the flip-flop annihilates them.
On the doublet $\{\lvert\uparrow\downarrow\rangle, \lvert\downarrow\uparrow\rangle\}$ let $\sigma_{x,y,z}$ be the Pauli matrices, with $\sigma_z\lvert\uparrow\downarrow\rangle = \lvert\uparrow\downarrow\rangle$ and $\sigma_\pm = (\sigma_x \pm \ii\sigma_y)/2$, so that $I_i^+I_j^- = \sigma_+$ there.
On the doublet $I_i^z + I_j^z = 0$, $I_i^z - I_j^z = \sigma_z$ and $I_i^zI_j^z = -\tfrac14$, hence $H_Z = \pi\Delta\nu\,\sigma_z$, $\tfrac12(I_i^+I_j^- + I_i^-I_j^+) = \tfrac12\sigma_x$ and
\begin{equation}
H = -\tfrac{\pi J}{2} + \pi\Delta\nu\,\sigma_z + \pi J\sigma_x.
\label{eq:app:pair:Hd}
\end{equation}
Its eigenvalues are $-\pi J/2 \pm \omega$ with $\omega = \pi(\Delta\nu^2 + J^2)^{1/2}$, and the exact propagator over a step $\tau$ is, on the doublet,
\begin{equation}
\begin{split}
\ee^{-\ii H\tau} &= \ee^{\ii\pi J\tau/2}\,\ee^{-\ii(x\sigma_z + y\sigma_x)},\\
&\text{eigenvalue phases } \pm(x^2 + y^2)^{1/2} = \pm \omega\tau.
\end{split}
\label{eq:app:pair:exact}
\end{equation}
The other two levels have the energies $\pm\pi(\nu_i + \nu_j) + \pi J/2$ (upper sign for $\lvert\uparrow\uparrow\rangle$).
The observed transitions change the magnetization of the pair by one; with $\bar\nu = (\nu_i + \nu_j)/2$ their frequencies, the energy differences over $2\pi$, are $\bar\nu + J/2 \mp \omega/2\pi$ ($\lvert\uparrow\uparrow\rangle$ to the doublet) and $\bar\nu - J/2 \pm \omega/2\pi$ (the doublet to $\lvert\downarrow\downarrow\rangle$).
For $|J| < \Delta\nu$ each line lies at the distance $\omega/2\pi \pm J/2$ from the center $\bar\nu$, which grows with $\omega$.

\textit{Line displacement of a step.} Each step below applies the exact phases to $\lvert\uparrow\uparrow\rangle$ and $\lvert\downarrow\downarrow\rangle$, since each of its factors is an exponential of $H_Z$, of $I_i^zI_j^z$ and of the flip-flop, which annihilates these states.
On the doublet it applies the common phase $\ee^{\ii\pi J\tau/2}$ times a unitary of determinant one with the eigenvalues $\ee^{\mp\ii\phi}$, $\cos\phi = \tfrac12\operatorname{tr}$ of that unitary.
This fixes $\phi$ only up to its sign and multiples of $2\pi$.
At $J = 0$ every step below is $\ee^{-\ii H_Z\tau}$, which on the doublet is $\ee^{-\ii x\sigma_z}$, and we take $\phi$ on the branch that is continuous in the coupling and equals $x$ at $J = 0$; Sec.~\ref{app:pair:steps} shows which solution this is.
An FID computed with a fixed step $\tau$ then has its lines at the positions above with $\omega\tau$ replaced by $\phi$, so each line moves away from $\bar\nu$ by
\begin{equation}
\delta\nu = \frac{\phi - \omega\tau}{2\pi\tau},
\label{eq:app:pair:shift}
\end{equation}
with $\phi$ on that branch; a negative $\delta\nu$ moves the lines toward the center.

\subsection{Three steps on one pair}
\label{app:pair:steps}

A step from $t_0$ to $t_1 = t_0 + \tau$ is $\ee^{-\ii H_Zt_1}\,G\,\ee^{\ii H_Zt_0}$, with $G$ the step's approximation of the interaction-picture propagator $\tilde U(t_1)\tilde U(t_0)^{-1}$, since $U(t) = \ee^{-\ii H_Zt}\tilde U(t)$.

\textit{Exact-pair step.} Here $G = \ee^{\ii H_Zt_1}\ee^{-\ii(H_Z + H_e)\tau}\ee^{-\ii H_Zt_0}$ [Eq.~\eqref{eq:appB:exactpair}, with $H_Z^{(e)} = H_Z$ for a lone pair], and the step is
\begin{equation}
\ee^{-\ii H_Zt_1}\,G\,\ee^{\ii H_Zt_0} = \ee^{-\ii(H_Z + H_e)\tau},
\label{eq:app:pair:exactpair}
\end{equation}
the exact propagator: $\phi = \omega\tau$ and $\delta\nu = 0$ at every step.

\textit{Trotter step.} Here $G = \exp[-\ii\tau\tilde H_e(t_{\mathrm m})]$ with $t_{\mathrm m} = t_0 + \tau/2$, and $\tilde H_e(t_{\mathrm m}) = \ee^{\ii H_Zt_{\mathrm m}}H_e\ee^{-\ii H_Zt_{\mathrm m}}$ gives $G = \ee^{\ii H_Zt_{\mathrm m}}\ee^{-\ii\tau H_e}\ee^{-\ii H_Zt_{\mathrm m}}$.
With $t_1 - t_{\mathrm m} = t_{\mathrm m} - t_0 = \tau/2$ the step is
\begin{equation}
S_{\mathrm T} = \ee^{-\ii H_Z\tau/2}\,\ee^{-\ii\tau H_e}\,\ee^{-\ii H_Z\tau/2},
\label{eq:app:pair:trotterstep}
\end{equation}
the same for every $t_0$.
On the doublet, $\ee^{-\ii H_Z\tau/2} = \ee^{-\ii(x/2)\sigma_z}$ and, by Eq.~\eqref{eq:app:pair:Hd} without its offset term, $\ee^{-\ii\tau H_e} = \ee^{\ii\pi J\tau/2}\ee^{-\ii y\sigma_x}$.
So $S_{\mathrm T} = \ee^{\ii\pi J\tau/2}\,\ee^{-\ii(x/2)\sigma_z}\ee^{-\ii y\sigma_x}\ee^{-\ii(x/2)\sigma_z}$.

\textit{Averaged step.} Here $G = A = \exp[-\ii\int_{t_0}^{t_1}\tilde H_e(t)\,\dd t]$. With the midpoint $t_{\mathrm c} = t_0 + \tau/2$,
\begin{equation}
\begin{split}
\int_{t_0}^{t_1}\ee^{2\pi\ii\Delta\nu t}\,\dd t &= \ee^{2\pi\ii\Delta\nu t_{\mathrm c}}\,\frac{\ee^{\ii\pi\Delta\nu\tau} - \ee^{-\ii\pi\Delta\nu\tau}}{2\pi\ii\Delta\nu}\\
&= \tau\,\ee^{2\pi\ii\Delta\nu t_{\mathrm c}}\operatorname{sinc}x.
\end{split}
\end{equation}
By Eq.~\eqref{eq:app:pair:conj} at $t = t_{\mathrm c}$ and $\tfrac12(I_i^+I_j^- + I_i^-I_j^+) = I_i^xI_j^x + I_i^yI_j^y$, the integral of Eq.~\eqref{eq:multistep:rot} is $\tau\,\ee^{\ii H_Zt_{\mathrm c}}H_e[s]\ee^{-\ii H_Zt_{\mathrm c}}$, with $s = \operatorname{sinc}x$ and $H_e[s] = 2\pi J[I_i^zI_j^z + s(I_i^xI_j^x + I_i^yI_j^y)]$.
Then $A = \ee^{\ii H_Zt_{\mathrm c}}\ee^{-\ii\tau H_e[s]}\ee^{-\ii H_Zt_{\mathrm c}}$, and the step is Eq.~\eqref{eq:app:pair:trotterstep} with $H_e$ replaced by $H_e[s]$, the coupling frozen at the midpoint with its flip-flop scaled by $s$.
On the doublet $H_e[s] = -\pi J/2 + \pi Js\,\sigma_x$, so $S_{\mathrm A} = \ee^{\ii\pi J\tau/2}\,\ee^{-\ii(x/2)\sigma_z}\ee^{-\ii ys\,\sigma_x}\ee^{-\ii(x/2)\sigma_z}$.

\textit{Eigenvalue phases.} Both steps have the form $\ee^{\ii\pi J\tau/2}\,\ee^{-\ii(x/2)\sigma_z}\ee^{-\ii b\sigma_x}\ee^{-\ii(x/2)\sigma_z}$, with $b = y$ (Trotter) or $b = ys$ (averaged).
By cyclicity of the trace, and since $\sigma_z$, $\sigma_x$ and $\sigma_z\sigma_x = \ii\sigma_y$ are traceless,
\begin{equation}
\begin{split}
\cos\phi &= \tfrac12\operatorname{tr}\big[(\cos x - \ii\sin x\,\sigma_z)(\cos b - \ii\sin b\,\sigma_x)\big]\\
&= \cos x\cos b.
\end{split}
\label{eq:app:pair:halftrace}
\end{equation}
With $b = y$ and $\phi = \omega_{\mathrm{eff}}\tau$ this is Eq.~\eqref{eq:multistep:cos}.

\textit{The branch.} For $\sin x \ne 0$, $|\cos x\cos b| < 1$, so no solution of Eq.~\eqref{eq:app:pair:halftrace} is a multiple of $\pi$.
On each open interval $(j\pi, (j+1)\pi)$ the cosine is strictly monotonic and takes every value in $(-1, 1)$ once, so Eq.~\eqref{eq:app:pair:halftrace} has exactly one solution there.
As $J$ grows from zero, the branch of Sec.~\ref{app:pair:setup} starts at $x$ and cannot cross a multiple of $\pi$; it is therefore the solution in the interval $(k\pi, (k+1)\pi)$ that contains $x$.
For the averaged step at $\sin x = 0$, $b = 0$ and $\phi = x$.
For the Trotter step at $x = n\pi$ we take the limit of the solution in $(n\pi, (n+1)\pi)$ as $x$ decreases to $n\pi$, the value approached from longer steps, $n\pi + \arccos(\cos y)$; for $|J|\tau \le 1$ this is $n\pi + |y|$.
For $x = n\pi + \zeta$ with $0 < \zeta < \pi$, write the solution in $(n\pi, (n+1)\pi)$ as $\phi = n\pi + \eta$ with $0 < \eta < \pi$; then $\cos\phi = (-1)^n\cos\eta$ and $\cos x = (-1)^n\cos\zeta$, so Eq.~\eqref{eq:app:pair:halftrace} gives $\cos\eta = \cos\zeta\cos y$ and $\eta = \arccos(\cos\zeta\cos y)$, which tends to $\arccos(\cos y)$ as $\zeta \to 0$ because $\arccos$ is continuous on $[-1, 1]$.
Since $\arccos(\cos y) = |y|$ for $|y| \le \pi$ and $|y| = \pi|J|\tau$, the limit is $n\pi + |y|$ for $|J|\tau \le 1$.

\subsection{Displacement to second order}
\label{app:pair:second}

Write $\phi = x + \delta$ on the branch of Sec.~\ref{app:pair:steps}, so that $\delta \to 0$ as $y \to 0$.
Expanding $\cos(x + \delta) = \cos x - \delta\sin x - \tfrac12\delta^2\cos x + O(\delta^3)$ and $\cos b = 1 - \tfrac12b^2 + O(b^4)$, Eq.~\eqref{eq:app:pair:halftrace} becomes
\begin{equation}
\delta\sin x + \tfrac12\delta^2\cos x = \tfrac12b^2\cos x + O(b^4, \delta^3).
\end{equation}
Where $|\delta| \ll 2|\tan x|$ the term in $\delta^2$ is small against the term in $\delta$, and $\delta = \tfrac12b^2\cot x$ to leading order.
The exact phase is $\omega\tau = (x^2 + y^2)^{1/2} = x + y^2/(2x) + O(y^4/x^3)$, so $\phi - \omega\tau = \tfrac12b^2\cot x - y^2/(2x)$ to second order.
Since $y^2/(2x) = \pi J^2\tau/(2\Delta\nu)$, dividing by $2\pi\tau$ turns $y^2/(2x)$ into $J^2/(4\Delta\nu)$ in Eq.~\eqref{eq:app:pair:shift}.

\textit{Trotter step} ($b = y$). Then $\tfrac12y^2\cot x = (y^2/2x)\,x\cot x$, and
\begin{equation}
\delta\nu_{\mathrm T} = \frac{J^2}{4\Delta\nu}\,(x\cot x - 1).
\label{eq:app:pair:trotter}
\end{equation}
The condition $|\delta| \ll 2|\tan x|$ reads $\tfrac12y^2|\cot x| \ll 2|\tan x|$, that is $|y| \ll 2|\tan x|$; near $x = n\pi$, where $\tan x \simeq x - n\pi$, it needs $\pi|J|\tau$ small against twice the distance of $x$ from $n\pi$, and Eq.~\eqref{eq:app:pair:trotter} has poles there.
For small steps $x\cot x - 1 = -x^2/3 + O(x^4)$ and $\delta\nu_{\mathrm T} \simeq -(\pi^2/12)\,J^2\Delta\nu\,\tau^2$: the lines move toward the center.

\textit{Averaged step} ($b = ys$). With $s^2\cot x = (\sin x\cos x)/x^2 = \sin(2x)/(2x^2)$, $\tfrac12y^2s^2\cot x = (y^2/2x)\operatorname{sinc}2x$, and
\begin{equation}
\delta\nu_{\mathrm A} = \frac{J^2}{4\Delta\nu}\,(\operatorname{sinc}2x - 1).
\label{eq:app:pair:avg}
\end{equation}
Here the condition of the expansion reads $(y^2/2x)|\operatorname{sinc}2x| \ll 2|\tan x|$, that is $|y\cos x| \ll 2x$, which $\alpha \ll 1$ meets at every step.
Since $\delta$ and $\tan x$ vanish together at $x = n\pi$, Sec.~\ref{supp:pair:avg} shows from Eq.~\eqref{eq:app:pair:halftrace} directly that, for $\alpha^2 < 2D_0$, that is $|J|/\Delta\nu < \nTAvgAlphaMax$, with the constant $D_0$ defined below, Eq.~\eqref{eq:app:pair:avg} holds at every step on the branch of Sec.~\ref{app:pair:steps}, with an error at most a constant times $\alpha^2J^2/(4\Delta\nu)$, the constant independent of the step.
Here $D_0 = \operatorname{sinc}\tfrac12\,(\cos\tfrac12 - \tfrac12)$, and $D_0 > 0$ because $\tfrac12 < \pi/3$.
For small steps $\operatorname{sinc}2x - 1 = -2x^2/3 + O(x^4)$, so $\delta\nu_{\mathrm A} \simeq -(\pi^2/6)\,J^2\Delta\nu\,\tau^2$, twice the Trotter displacement and in the same direction.
For long steps, $\Delta\nu\,\tau \gg 1$, $\operatorname{sinc}2x \to 0$ and $\delta\nu_{\mathrm A} \to -J^2/(4\Delta\nu)$: the step averages the flip-flop away, and the lines lose the second-order shift $J^2/(4\Delta\nu)$ that the flip-flop gives them in the exact evolution.

\subsection{Aliasing steps}
\label{app:pair:alias}

\begin{figure}[tbp]
\includegraphics[width=0.92\columnwidth]{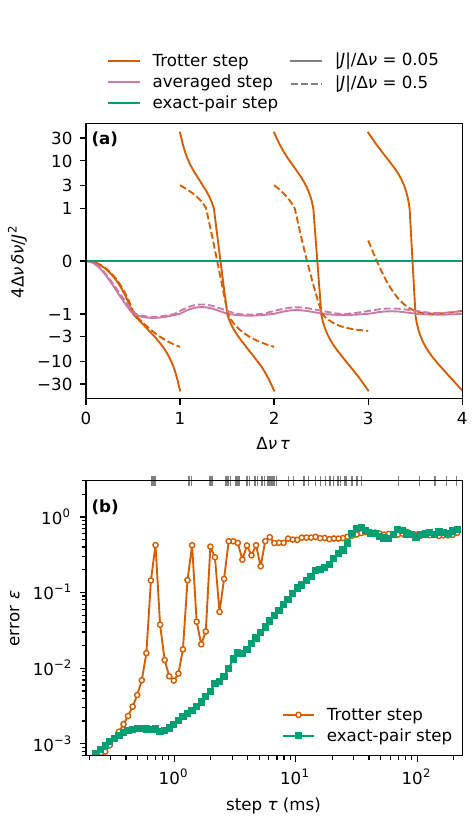}
\caption{Sampling a rotating flip-flop of a weakly coupled pair errs most at steps that are multiples of $1/\Delta\nu$; on the difluoroheptane these steps are set by proton pairs.
(a)~Displacement $\delta\nu$ of the lines of one homonuclear pair, in units of $J^2/(4\Delta\nu)$, against $\Delta\nu\,\tau$ from 0 to \nTFigSixDnuTauMax, for the Trotter step [exact solution of Eq.~\eqref{eq:multistep:cos}] and the averaged step, both on the branch continuous in the coupling (Sec.~\ref{app:pair:steps}), at $|J|/\Delta\nu = \nTFigSixAlphaSmall$ (weak) and \nTFigSixAlphaLarge{} (strong); the exact-pair step gives $\delta\nu = 0$.
Curves, named as in the legend: Trotter step, averaged step and exact-pair step; solid lines for $|J|/\Delta\nu = \nTFigSixAlphaSmall$, dashed lines for \nTFigSixAlphaLarge.
The curves have no jumps where $\omega\tau$ passes a multiple of $\pi$.
The vertical axis is linear between $-1$ and 1 and logarithmic outside.
The jumps of the Trotter curve at $\Delta\nu\,\tau = n$ are derived in Sec.~\ref{app:pair:alias}.
(b)~Error $\varepsilon$ of the $^{19}$F free-induction decay of the difluoroheptane at \nTField~T against a fixed step $\tau$, for first-order Trotter and exact-pair steps.
The Trotter step applies the factors of the homonuclear pairs in lexicographic order of the spin indices, then the heteronuclear $I^zI^z$ factors.
Every point uses one step length for all time points of the FID; $\varepsilon$ is the per-state error of Appendix~\ref{app:ladder}, averaged over \numword{\nLStates} random initial states, without a fitted factor and not the error $E$ of Sec.~\ref{sec:system}.
Ticks along the top mark $|\Delta\nu|\,\tau = n$ for $n = 1$ to 10 for the coupled proton pairs of unequal offsets, whose offset differences fall in three groups, \nTPairDnuHigh~kHz, \nTPairDnuMid~kHz and \nTPairDnuLow~Hz.}
\label{fig:alias}
\end{figure}

At $\Delta\nu\,\tau = n$, a positive integer, $x = n\pi$ and $\cos x = (-1)^n$.
For the Trotter step Eq.~\eqref{eq:app:pair:halftrace} gives $\cos\phi = (-1)^n\cos y = \cos(n\pi \pm y)$, so $\phi = n\pi \pm y$ up to multiples of $2\pi$.
On the branch of Sec.~\ref{app:pair:steps}, $\phi = n\pi + \arccos(\cos y)$, the value approached from longer steps.
For $|J|\tau \le 1$, that is $n|J| \le \Delta\nu$, this is $\phi = n\pi + |y|$, that is $\omega_{\mathrm{eff}} = \phi/\tau = \pi(\Delta\nu + |J|)$, since $n\pi/\tau = \pi\Delta\nu$ and $|y|/\tau = \pi|J|$.
By Eq.~\eqref{eq:app:pair:shift}, for $|J|\tau \le 1$,
\begin{equation}
\delta\nu_{\mathrm T} = \frac{|J|}{2} - \frac{J^2}{4\Delta\nu} + O(J^4),
\label{eq:app:pair:alias}
\end{equation}
first order in $J$.
Approached from shorter steps, $x = n\pi - \zeta$ with $0 < \zeta < \pi$, the solution in $((n-1)\pi, n\pi)$ is $\phi = n\pi - \eta$ with $0 < \eta < \pi$; then $\cos\phi = (-1)^n\cos\eta$ and $\cos x = (-1)^n\cos\zeta$, so $\cos\eta = \cos\zeta\cos y$, and $\phi$ tends to $n\pi - \arccos(\cos y)$ as $\zeta \to 0$.
For $|J|\tau \le 1$ this is $n\pi - |y|$, where $\delta\nu_{\mathrm T} = -|J|/2 - J^2/(4\Delta\nu) + O(J^4)$, so the Trotter displacement jumps by $|J|$ at $\Delta\nu\,\tau = n$.
In Fig.~\ref{fig:alias}(a), at $|J|/\Delta\nu = \nTFigSixAlphaLarge$, this holds at $n = 1$ and 2; at $n = 3$ the jump is $|J|/3$, and at $n = 4$ there is none.
For the averaged step $s = \sin(n\pi)/(n\pi) = 0$: the averaged flip-flop vanishes, and on the doublet the step is the offset rotation times a phase,
\begin{equation}
S_{\mathrm A} = \ee^{\ii\pi J\tau/2}\,\ee^{-\ii x\sigma_z},
\label{eq:app:pair:avgalias}
\end{equation}
so $\phi = x$ and $\delta\nu_{\mathrm A} = -J^2/(4\Delta\nu) + O(J^4)$, second order in $J$: the averaged step does not alias at first order.

At $\Delta\nu\,\tau = n$ the sampled flip-flop phase advances by a multiple of $2\pi$ from one step to the next, so the step no longer sees the offset difference.
The Trotter jump is aliasing, and it is known.
Reference~\cite{Chinni2022} analyzed large Trotter errors near steps at which the one-step map without the perturbation has degenerate eigenvalues, Ref.~\cite{Kargi2025} traced stable regions of Trotterized dynamics to steps whose sampling frequency comes close to a frequency of the dynamics and freezes its contribution, and long-time-step methods for oscillatory differential equations lose accuracy at steps near multiples of a normal-mode period~\cite{GarciaArchilla1998}.
In magic-angle spinning NMR the analog is rotational resonance of homonuclear spin pairs in rotating solids~\cite{Levitt1990RR}.

In an NMR Hamiltonian only some couplings rotate.
Heteronuclear couplings and couplings of isochronous spins commute with $H_Z$ and do not rotate, so at first order in the couplings only coupled homonuclear pairs of unequal offsets alias.
At that order a molecule's aliasing steps $\tau = n/\Delta\nu$ follow from these pairs' offset differences alone, and they shrink as $1/B_0$.
In the difluoroheptane every such pair joins two protons.
The protons are not observed, yet their pairs set the steps at which the $^{19}$F error of Trotter steps peaks [Fig.~\ref{fig:alias}(b)].
A Trotter step must therefore keep clear of steps set by proton offset differences of up to \nTPairDnuMax~kHz at \nTField~T, although the observed fluorine spectral width is small.
With $M$ steps per time point the step $\tau = t_k/M$ grows over the time points of the FID, so a long acquisition time crosses these steps.

\subsection{Bound of the averaged step}
\label{app:pair:bound}

For real $u$, $\operatorname{sinc}u^* \le \operatorname{sinc}u \le 1$, with $u^*$ the first positive root of $\tan u = u$, where $1 - \operatorname{sinc}u^* = \nTSincBound$.
The proof is in Sec.~\ref{supp:pair:bound}.
Hence
\begin{equation}
\begin{gathered}
|\operatorname{sinc}2x - 1| \le \nTSincBound, \\
\text{reached at } \Delta\nu\,\tau = u^*/(2\pi) = \nTSincAt.
\end{gathered}
\label{eq:app:pair:bound}
\end{equation}
At second order in $J/\Delta\nu$, Eq.~\eqref{eq:app:pair:avg} therefore bounds the displacement of the averaged step by $\nTSincBound\,J^2/(4\Delta\nu)$.
Unlike $x\cot x - 1$, the factor $\operatorname{sinc}2x - 1$ has no poles.

\subsection{What the averaged step drops}
\label{app:pair:drops}

Section~\ref{supp:pair:drops} gives the second Magnus term that the averaged step drops.
On a molecule, the factors of pairs that share a spin, and the factors of a pair and the heteronuclear rotations, do not commute; the order of the factors then changes the step at second order in the couplings, for each of the three treatments (Sec.~\ref{sec:multistep:order}).

The exact-pair step and the averaged step are those of Bosse \textit{et al.}~\cite{Bosse2025THRIFT}, and aliasing by a sampled step is known (Sec.~\ref{app:pair:alias}).
Sinc-weighted coupling terms also appear in numerical integrators for quantum dynamics close to the adiabatic limit~\cite{JahnkeLubich2003}.
This appendix gives these errors for an NMR pair: the line displacements, Eqs.~\eqref{eq:app:pair:trotter}, \eqref{eq:app:pair:avg} and \eqref{eq:app:pair:alias}, in terms of the offset difference and the coupling.
Sections~\ref{supp:pair:branch} to~\ref{supp:pair:drops} give further derivations: the branch nearest the exact phase, the proof of the averaged-step displacement, the nearest solution at aliasing steps, the stationary points of the sinc function, and the second Magnus term.

\subsection{The branch nearest the exact phase}
\label{supp:pair:branch}
The branch nearest the exact phase $\omega\tau$ differs from the branch of Sec.~\ref{app:pair:steps} only for $n/(1 + \alpha^2)^{1/2} < \Delta\nu\,\tau < n$, with $n$ a positive integer.
The solution nearest a point $p$ of an interval $(j\pi, (j+1)\pi)$ is the one inside it, $\phi_j$: the nearest solution above $(j+1)\pi$ is the mirror image $2(j+1)\pi - \phi_j$, at the distance $[(j+1)\pi - p] + [(j+1)\pi - \phi_j] \ge |p - \phi_j|$ from $p$, and likewise below $j\pi$.
So the two branches agree when $\omega\tau = x(1 + \alpha^2)^{1/2}$, which is larger than $x$, lies in the interval of $x$, and differ when $x < n\pi < x(1 + \alpha^2)^{1/2}$ for an integer $n$.
Since every solution is $\pm\phi$ modulo $2\pi$, the two branches give the same eigenvalues $\ee^{\mp\ii\phi}$ and differ only in which computed line is paired with which exact line.

\subsection{Proof of the averaged-step displacement}
\label{supp:pair:avg}
With $\cos(x + \delta) - \cos x = -2\sin(x + \delta/2)\sin(\delta/2)$ and $\cos b - 1 = -2\sin^2(b/2)$, Eq.~\eqref{eq:app:pair:halftrace} is equivalent to
\begin{equation}
\sin\!\big(x + \tfrac{\delta}{2}\big)\sin\tfrac{\delta}{2} = \cos x\,\sin^2\tfrac{b}{2}.
\label{eq:app:pair:exactform}
\end{equation}
For the averaged step $b = ys = (y/x)\sin x$, so $|b| = \alpha|\sin x| \le \alpha$; at $\sin x = 0$, $\delta = 0$ (Sec.~\ref{app:pair:steps}).
For $\sin x \ne 0$ write $\delta = \mu\sin x$ and $w = \delta/2$.
With $\sin(x + w) = \sin x\cos w + \cos x\sin w$, $\sin w = w\operatorname{sinc}w$ and $\sin^2(b/2) = \tfrac14\alpha^2\sin^2x\,\operatorname{sinc}^2(b/2)$, Eq.~\eqref{eq:app:pair:exactform} divided by $\tfrac12\sin^2x$ reads
\begin{equation}
\begin{split}
\mu\,D(\mu) &= \tfrac12\alpha^2\cos x\,\operatorname{sinc}^2\tfrac{b}{2},\\
D(\mu) &= \operatorname{sinc}w\,\big(\cos w + \tfrac{\mu}{2}\cos x\,\operatorname{sinc}w\big).
\end{split}
\label{eq:app:pair:fixedpoint}
\end{equation}
For $|\mu| \le 1$, $|w| \le \tfrac12$, so $\operatorname{sinc}w \ge \operatorname{sinc}\tfrac12$, $\cos w \ge \cos\tfrac12$ and $|\tfrac{\mu}{2}\cos x\operatorname{sinc}w| \le \tfrac12$; hence $D(\mu) \ge D_0 = \operatorname{sinc}\tfrac12\,(\cos\tfrac12 - \tfrac12)$, and $D_0 > 0$ because $\tfrac12 < \pi/3$.
The function $g(\mu) = \mu - \tfrac12\alpha^2\cos x\operatorname{sinc}^2(b/2)/D(\mu)$ is then continuous on $[-1, 1]$ with $g(-1) \le -1 + \alpha^2/(2D_0)$ and $g(1) \ge 1 - \alpha^2/(2D_0)$.
For $\alpha^2 < 2D_0$ it changes sign, so Eq.~\eqref{eq:app:pair:fixedpoint} has a solution $\mu_0$, and by the equation itself $|\mu_0| \le \alpha^2/(2D_0)$.
Then $|\delta_0| = |\mu_0\sin x| < |\sin x| \le d$, with $d$ the distance from $x$ to the nearest multiple of $\pi$, so $x + \delta_0$ lies in the interval of $x$ and is $\phi$, the one solution there.
On it $|w| \le \alpha^2/(4D_0)$, so $\operatorname{sinc}w$ and $\cos w$ are $1 + O(\alpha^4)$ and $\tfrac{\mu_0}{2}\cos x\operatorname{sinc}w = O(\alpha^2)$, giving $D(\mu_0) = 1 + O(\alpha^2)$; also $\operatorname{sinc}^2(b/2) = 1 + O(\alpha^2)$, since $|b| \le \alpha$.
Hence $\mu_0 = \tfrac12\alpha^2\cos x\,[1 + O(\alpha^2)]$ and
\begin{equation}
\delta = \tfrac12\alpha^2\sin x\cos x\,[1 + O(\alpha^2)] = \frac{y^2}{2x}\operatorname{sinc}2x\,[1 + O(\alpha^2)],
\end{equation}
since $\tfrac12\alpha^2\sin x\cos x = \tfrac14\alpha^2\sin2x = \tfrac12\alpha^2x\operatorname{sinc}2x$ and $\alpha^2x^2 = y^2$; the terms $O(\alpha^2)$ are bounded by constants times $\alpha^2$ at every $x$.
With $\omega\tau = x(1 + \alpha^2)^{1/2} = x + \tfrac12\alpha^2x + O(\alpha^4x)$ and $\tfrac12\alpha^2x/(2\pi\tau) = J^2/(4\Delta\nu)$, Eq.~\eqref{eq:app:pair:shift} gives
\begin{equation}
\delta\nu_{\mathrm A} = \frac{J^2}{4\Delta\nu}\,\big[\operatorname{sinc}2x - 1 + O(\alpha^2)\big],
\end{equation}
where the $O(\alpha^2)$ collects $\operatorname{sinc}(2x)\,O(\alpha^2)$ from $\delta$ and $O(\alpha^4x)/(\tfrac12\alpha^2x) = O(\alpha^2)$ from $\omega\tau$, both bounded independently of the step.

\subsection{The nearest solution at aliasing steps}
\label{supp:pair:alias}
For $|J|\tau \le 1$, the solution of Sec.~\ref{app:pair:alias} is also the solution nearest the exact phase $\omega\tau = n\pi(1 + \alpha^2)^{1/2} = n\pi + y^2/(2n\pi) + O(y^4)$.
The solutions are $n\pi \pm |y| + 2\pi k$ with $k$ an integer, and $q = \omega\tau - n\pi$ obeys $0 < q < n\pi\alpha = |y|$, because $(1 + \alpha^2)^{1/2} < 1 + \alpha$ for $\alpha > 0$; so $n\pi + |y|$ lies at the distance $|y| - q$ from $\omega\tau$, $n\pi - |y|$ at $|y| + q$, and the solutions with $k \ge 1$ or $k \le -1$ at least at $2\pi - |y| - q$ and $2\pi - |y| + q$, both at least $|y| - q$ for $|y| \le \pi$.

\subsection{Stationary points of the sinc function}
\label{supp:pair:bound}
For $u > 0$, $\sin u < u$, so $\operatorname{sinc}u < 1$ and $|\operatorname{sinc}2x - 1| = 1 - \operatorname{sinc}2x$ is largest where $\operatorname{sinc}2x$ is smallest.
On $u > 0$, $\operatorname{sinc}$ is continuous, tends to 1 as $u \to 0$ and to 0 as $u \to \infty$, and is negative on $(\pi, 2\pi)$, so it takes its smallest value at a stationary point.
The derivative $(u\cos u - \sin u)/u^2$ vanishes only where $\tan u = u$, since where $\cos u = 0$ its numerator is $\mp1$.
On each interval $(k\pi - \pi/2, k\pi + \pi/2)$ with $k \ge 1$, the function $\tan u - u$ has the derivative $\tan^2u \ge 0$, which vanishes only at $u = k\pi$, so it increases strictly from $-\infty$ to $+\infty$ and has exactly one root $u_k$; since $\tan u \le 0 < u$ on $(k\pi - \pi/2, k\pi]$, $u_k$ lies in $(k\pi, k\pi + \pi/2)$.
On $(0, \pi/2)$, $\tan u > u$, so there is no root there.
The stationary points of $\operatorname{sinc}$ are therefore the $u_k$, one in each of these intervals; in particular there is none in $(\pi/2, \pi]$ or in $(3\pi/2, 2\pi]$, where $\tan u \le 0 < u$.
At $u_k$, $\tan u_k = u_k$ gives $\operatorname{sinc}u_k = \cos u_k$ and $\operatorname{sinc}^2u_k = \cos^2u_k = 1/(1 + \tan^2u_k) = 1/(1 + u_k^2)$, so $|\operatorname{sinc}u_k|$ decreases with $k$.
Since $\sin u < 0$ on $(\pi, 3\pi/2)$, $\operatorname{sinc}u_1 < 0$, and the smallest value of $\operatorname{sinc}$ is $\operatorname{sinc}u^*$ with $u^* = u_1$, where $1 - \operatorname{sinc}u^* = \nTSincBound$.

\subsection{The second Magnus term}
\label{supp:pair:drops}
The exponent of $A$ is the first term $\Omega_1 = -\ii\int\tilde H_e\,\dd t$ of the Magnus expansion of the interaction-picture propagator over the step (Sec.~3.1 of the arXiv version, v3, of Ref.~\cite{Bosse2025THRIFT}).
The recursion given there, with the Bernoulli numbers $\mathcal B_0 = 1$ and $\mathcal B_1 = -\tfrac12$, gives $\dd\Omega_1/\dd t = -\ii\tilde H_e(t)$ and $\dd\Omega_2/\dd t = \mathcal B_1[\Omega_1(t), -\ii\tilde H_e(t)]$.
The step built from $\Omega_1 + \Omega_2$ does not depend on its start time $t_0$.
By the definition of $\tilde H_e$, $\tilde H_e(t_0 + t') = \ee^{\ii H_Zt_0}\tilde H_e(t')\ee^{-\ii H_Zt_0}$, so $\Omega_1$ and $\Omega_2$ over $[t_0, t_0 + \tau]$ are those over $[0, \tau]$ conjugated by $\ee^{\ii H_Zt_0}$, and so is the exponential of their sum.
The step $\ee^{-\ii H_Z(t_0 + \tau)}\exp(\Omega_1 + \Omega_2)\,\ee^{\ii H_Zt_0}$ is therefore $\ee^{-\ii H_Z\tau}$ times the exponential over $[0, \tau]$, for every $t_0$, and we take $t_0 = 0$.
With $\Omega_1(t) = -\ii\int_0^t\tilde H_e(t')\,\dd t'$, the second gives
\begin{equation}
\Omega_2 = -\frac12\int_0^\tau\!\dd t\int_0^t\!\dd t'\,\big[\tilde H_e(t), \tilde H_e(t')\big].
\label{eq:app:pair:omega2def}
\end{equation}

On the doublet, Eq.~\eqref{eq:app:pair:conj} with $H_Z = \pi\Delta\nu\,\sigma_z$ gives $\ee^{\ii H_Zt}\sigma_+\ee^{-\ii H_Zt} = \ee^{\ii \varpi t}\sigma_+$, $\varpi = 2\pi\Delta\nu$, and with $\sigma_\pm = (\sigma_x \pm \ii\sigma_y)/2$,
\begin{equation}
\begin{split}
\tilde H_e(t) &= -\tfrac{\pi J}{2} + \pi J\big(\ee^{\ii \varpi t}\sigma_+ + \ee^{-\ii \varpi t}\sigma_-\big)\\
&= -\tfrac{\pi J}{2} + \pi J\big(\cos \varpi t\,\sigma_x - \sin \varpi t\,\sigma_y\big).
\end{split}
\end{equation}
With $[\sigma_x, \sigma_y] = 2\ii\sigma_z$,
\begin{equation}
\begin{split}
\big[\tilde H_e(t), \tilde H_e(t')\big] &= (\pi J)^2\big(\sin \varpi t\cos \varpi t'\\
&\qquad - \cos \varpi t\sin \varpi t'\big)\,2\ii\sigma_z\\
&= 2\ii(\pi J)^2\sin[\varpi(t - t')]\,\sigma_z.
\end{split}
\end{equation}
The double integral is $\int_0^\tau\dd t\int_0^t\dd t'\,\sin[\varpi(t - t')] = \int_0^\tau(1 - \cos \varpi t)\,\dd t/\varpi = (\varpi\tau - \sin \varpi\tau)/\varpi^2$, and with $\varpi\tau = 2x$ and $(\pi J)^2\tau/\varpi = y^2/(2x)$,
\begin{equation}
\Omega_2 = -\ii\theta_2\sigma_z, \qquad \theta_2 = \frac{y^2}{2x}\,(1 - \operatorname{sinc}2x) \ge 0.
\label{eq:app:pair:omega2}
\end{equation}
Bosse \textit{et al.}'s Magnus formulas of higher order keep $\Omega_2$ (the same section of the arXiv version of Ref.~\cite{Bosse2025THRIFT}); the averaged step does not.

\textit{The step with $\Omega_2$.} From the integral above, $\Omega_1 = -\ii[-\pi J\tau/2 + b(\cos x\,\sigma_x - \sin x\,\sigma_y)]$ with $b = ys$.
The step $\ee^{-\ii H_Z\tau}\exp(\Omega_1 + \Omega_2)$ is, on the doublet, $\ee^{\ii\pi J\tau/2}\ee^{-\ii x\sigma_z}\exp\{-\ii[b(\cos x\,\sigma_x - \sin x\,\sigma_y) + \theta_2\sigma_z]\}$.
Since $\ee^{-\ii(x/2)\sigma_z}\sigma_+\ee^{\ii(x/2)\sigma_z} = \ee^{-\ii x}\sigma_+$ and $\cos x\,\sigma_x - \sin x\,\sigma_y = \ee^{\ii x}\sigma_+ + \ee^{-\ii x}\sigma_-$, conjugation by $\ee^{-\ii(x/2)\sigma_z}$ turns the bracket into $b\sigma_x + \theta_2\sigma_z$, and the step is
\begin{equation}
\ee^{\ii\pi J\tau/2}\,\ee^{-\ii(x/2)\sigma_z}\,\ee^{-\ii(b\sigma_x + \theta_2\sigma_z)}\,\ee^{-\ii(x/2)\sigma_z},
\end{equation}
which for $\theta_2 = 0$ is the averaged step.
With $r = (b^2 + \theta_2^2)^{1/2}$ and $\ee^{-\ii(b\sigma_x + \theta_2\sigma_z)} = \cos r - \ii(\sin r/r)(b\sigma_x + \theta_2\sigma_z)$, the half-trace as in Eq.~\eqref{eq:app:pair:halftrace} is
\begin{equation}
\cos\phi = \cos x\cos r - \sin x\,\frac{\theta_2}{r}\sin r.
\label{eq:app:pair:halftrace2}
\end{equation}
Since $\theta_2 = O(y^2)$, $r^2 = b^2 + O(y^4)$, so $\cos r = 1 - \tfrac12b^2 + O(y^4)$ and $(\theta_2/r)\sin r = \theta_2 + O(y^4)$.
The expansion of Sec.~\ref{app:pair:second} then gives $\delta\sin x + \tfrac12\delta^2\cos x = \tfrac12b^2\cos x + \theta_2\sin x + O(y^4)$, so where $|\delta| \ll 2|\tan x|$,
\begin{equation}
\delta = \tfrac12b^2\cot x + \theta_2 = \frac{y^2}{2x}\operatorname{sinc}2x + \frac{y^2}{2x}(1 - \operatorname{sinc}2x) = \frac{y^2}{2x},
\end{equation}
which is $\omega\tau - x$ to second order: $\Omega_2$ moves each line outward by $J^2(1 - \operatorname{sinc}2x)/(4\Delta\nu)$ and cancels Eq.~\eqref{eq:app:pair:avg}.

The cancellation fails where $|\delta| \ll 2|\tan x|$ fails, near $x = n\pi$.
Take the step $x^*$ with $x^* + \theta_2(x^*) = n\pi$, at which the step with $b = 0$, $\ee^{\ii\pi J\tau/2}\ee^{-\ii(x + \theta_2)\sigma_z}$, would rotate about $\sigma_z$ by a multiple of $\pi$; for $b \ne 0$ the step has no single rotation about $\sigma_z$, and Eq.~\eqref{eq:app:pair:halftrace2} is used as it stands.
There $\cos x^* = (-1)^n\cos\theta_2$ and $\sin x^* = -(-1)^n\sin\theta_2$, and Eq.~\eqref{eq:app:pair:halftrace2} becomes
\begin{equation}
\begin{split}
(-1)^n\cos\phi &= \cos\theta_2\cos r + \frac{\theta_2}{r}\sin\theta_2\sin r\\
&= \cos(r - \theta_2) - \Big(1 - \frac{\theta_2}{r}\Big)\sin\theta_2\sin r.
\end{split}
\end{equation}
Here $s = \sin x^*/x^* = -(-1)^n\sin\theta_2/x^*$, so $|b| = |y|\sin\theta_2/x^*$ and $|b|/\theta_2 = O(\alpha)$.
Then $r - \theta_2 = b^2/(2\theta_2)\,[1 + O(\alpha^2)]$, $1 - \theta_2/r = b^2/(2\theta_2^2)\,[1 + O(\alpha^2)]$ and $\sin\theta_2\sin r = \theta_2^2\,[1 + O(\alpha^2) + O(\theta_2^2)]$, since $r = \theta_2\,[1 + O(\alpha^2)]$; as $0 \le 1 - \operatorname{sinc}2x^* < 2$, $\theta_2 < y^2/x^* = \alpha^2x^* \le \alpha^2n\pi$, so the term $O(\theta_2^2)$ is $O(\alpha^2)$ at fixed $n$. Hence
\begin{equation}
\cos(\phi - n\pi) = (-1)^n\cos\phi = 1 - \tfrac12b^2\,[1 + O(\alpha^2)],
\end{equation}
and $\phi = n\pi \pm |b|$ to leading order in $\alpha$.
The exact phase is $\omega\tau = x^* + y^2/(2x^*) + O(y^4) = n\pi + (y^2/2x^*)\operatorname{sinc}2x^* + O(y^4)$, and $\operatorname{sinc}2x^* = -\sin(2\theta_2)/(2x^*) = O(y^2)$, so $\omega\tau = n\pi + O(y^4)$.
With $\theta_2 = y^2/(2x^*) + O(y^4)$, $|b| = |y|^3/(2x^{*2})$ to leading order, and by Eq.~\eqref{eq:app:pair:shift} the lines move by
\begin{equation}
|\delta\nu| = \frac{|y|^3}{2x^{*2}}\,\frac{1}{2\pi\tau} = \frac{|J|^3}{4\Delta\nu^2}
\label{eq:app:pair:resonance}
\end{equation}
to leading order in $\alpha$: the flip-flop left over at $x^*$ aliases at first order in $b$, which is third order in $J$.

\section{Device protocol}\label{app:protocol}

\subsection{Circuits, shots and packing}\label{app:protocol:circuits}
Table~\ref{tab:device} gives the settings of the experiment on the device.
Each circuit starts with a Hadamard gate, a measurement and a second Hadamard gate on each of the \nRProtonWires{} qubits that carry a proton: the measurement leaves each proton along $+z$ or $-z$ at random in every shot, and the second Hadamard gate turns this into $+x$ or $-x$; the fluorines are prepared along $+x$ and $-x$ in paired shot batches, a shot batch being \nRShotsRow{} shots of one circuit with one preparation sign; the reading of each batch enters the signal multiplied by its preparation sign.
The noiseless reference of the circuit is the mean over \numword{\nRRefStates} random initial states; its sampling uncertainty from these states is \nRRefStateErr{} on the retained fraction per time point.
Before the experiment on the device the routed circuits were checked against an exact calculation (Appendix~\ref{app:circuit:compile}).
The shot weights $\exp(-\nRWeightExp\,k/\nRTimePointsLast)$ are the square root of the window of $E$.
In simulations with shot noise alone, made before the data for a candidate circuit, they gave \nRWeightFalseSqrt{} spurious maxima per FID against \nRWeightFalseWin{} with weights equal to the window.
With these weights the simulated FIDs reproduced as many maxima of the exact spectrum as with weights equal to the window, or one more.
The shots of every circuit were divided into scans, each over all time points, so that a change of the device between scans is common to all time points.

We left out gate twirling because, in a separate test before the experiment, IBM's twirled copy of an earlier version of the circuit retained less signal than the untwirled copy.
The twirled copy was also longer and had twice the $\sqrt{X}$ pulses, differences that enter this comparison together with the twirling (Sec.~\ref{supp:protocol:side}).
We did not use read-out correction, which needs extra calibration circuits.
The read-out offset cancels without it: the readings of the two preparation signs, equal in number, enter the signal with opposite signs (Appendix~\ref{app:noise:model}).
The read-out factor $1-p(0|1)-p(1|0)$ of each read-out qubit stays in the signal and in the retained fraction.
In the noise model, $E$ is \nMErr{} with this factor and \nMErrNoRO{} without it (Appendix~\ref{app:noise:all}).

\squeezetable
\begin{table}[tb]
\caption{Settings of the experiment on the device at \nTField~T: scans 1 to 4 and scan~5, with the two baselines that ran in the jobs of scan~5 (Sec.~\ref{sec:device:session}). The rows below the lower inner rule give settings of scans 1 to 4 only. Times are local (UTC+1). Scans at lower field: Table~\ref{tab:lowfield} and Sec.~\ref{app:protocol:lowfield}.}
\label{tab:device}
\begin{ruledtabular}
\begin{tabular}{p{0.27\columnwidth}p{0.29\columnwidth}p{0.34\columnwidth}}
\raggedright Quantity & \raggedright Scans 1--4 & \raggedright Scan 5 \tabularnewline
\colrule
\raggedright Processor & \raggedright IBM Heron r3 (\texttt{ibm\_boston}) & \raggedright the same \tabularnewline
\raggedright Qubits & \raggedright \nRQubits & \raggedright the same \tabularnewline
\raggedright Circuit; CZ gates per circuit, min/\allowbreak mean/\allowbreak max\footnotemark[1] & \raggedright strong-coupling circuit; \nRCZMin/\nRCZMean/\nRCZMax & \raggedright strong-coupling circuit; \nSCZRepeatMin/\nSCZRepeatMean/\nSCZRepeatMax\newline one Trotter step per time point; \nSCZBOneMin/\nSCZBOneMean/\nSCZBOneMax\newline three exact-pair steps per time point; \nSCZBTwoMin/\nSCZBTwoMean/\nSCZBTwoMax \tabularnewline
\raggedright Time points; read-outs & \raggedright \nRTimePoints; X and Y & \raggedright the same \tabularnewline
\raggedright Scans; shots in all & \raggedright \nRPasses; \nRExecAll & \raggedright one per circuit; \nSExecAll{} for the three \tabularnewline
\raggedright Error suppression & \raggedright decoupling pulses; no gate twirling; no read-out correction & \raggedright the same \tabularnewline
\raggedright Device time charged in all (s)\footnotemark[2] & \raggedright \nRChargeAll & \raggedright \nSCharge \tabularnewline
\colrule
\raggedright Time of the scans & \raggedright 07:31 to 10:49 & \tabularnewline
\raggedright Circuits per scan & \raggedright \nRCircuitsPass & \tabularnewline
\raggedright Jobs per scan & \raggedright \nRJobsPass & \tabularnewline
\raggedright Circuit duration (\textmu s)\footnotemark[3] & \raggedright \nRDurMin--\nRDurMax & \tabularnewline
\raggedright Shots per scan & \raggedright \nRExecPass & \tabularnewline
\raggedright Shots & \raggedright shot batches of \nRShotsRow{} shots, \nRRowsMin{} to \nRRowsMax{} shot batches per circuit and scan, weight $\exp(-\nRWeightExp\,k/\nRTimePointsLast)$ & \tabularnewline
\raggedright Repetition delay (\textmu s) & \raggedright \nRDelay & \tabularnewline
\raggedright Device time charged per scan (s)\footnotemark[2] & \raggedright \nRChargePass & \tabularnewline
\end{tabular}
\end{ruledtabular}
\footnotetext[1]{Of the circuits that ran in each column, as compiled on these qubits.}
\footnotetext[2]{IBM resource units times 60~s, from the usage figure of IBM's job metadata.}
\footnotetext[3]{Of the circuits that ran on 1 December, as compiled on these qubits.}
\end{table}

\subsection{Criteria fixed before the scans}\label{app:protocol:rules}
The prediction of the circuit's no-error probability from the device's calibration data (Sec.~\ref{sec:device:protocol}), through an empirical relation whose two parameters come from earlier noise-model FIDs of circuits with \nRLawCZ{} CZ gates on average, gave \nRKeptPredicted{} as the expected retained fraction at the five time points $k=\nREarlyK$.
The relation is the mean of $\exp(c_1 L)$ and $\exp(c_2 L)$, with $L$ the mean over time points of the logarithm of the predicted no-error probability of the circuit, and each $c_i$ set so that the relation gives the retained fraction of one of the two earlier noise-model FIDs from that FID's own $L$.
The circuits run on the device have more gates than those of the noise-model FIDs, so the estimate is an extrapolation of the relation.
Rounded to \nRKeptRef, it set the acceptance band \nRKeptBand{} (\nRBandLow{} to \nRBandHigh{} times the rounded value) within which the first of the three pre-specified analyses, written before the first job was sent, counts the retained fraction of each scan as agreeing with the estimate.
These five time points carry \nRFiveWeight{} of the weight of the retained fraction over all time points.

For scan~5, each circuit's own estimate of the retained fraction was computed from the errors of its gates and idle periods in the calibration data of scan~5 and written down before the scan.
It was \nSKeptEstRepeat{} for the strong-coupling circuit and \nSKeptEstBTwo{} for the three-step circuit of Sec.~\ref{sec:device:session}.
The difference between the two estimates is much smaller than that between the two measured fractions (Sec.~\ref{sec:device:session}).
The protocol fixed the three analyses (the retained fraction at the five time points against the acceptance band above, the line test and the splitting test of Sec.~\ref{sec:system:measure}) with their thresholds and random seeds, the error measure $E$, reported without a classification, and the conditions under which a scan counts; the reference value of the first analysis was set by the procedure of the protocol and written down before the first scan was sent.
Every analysis is computed from the measured FID itself and needs no further device run.
The \nRLinesTotal{} lines of the line test are those isolated maxima of the exact spectrum (above \nRLineFloor{} of the exact peak, with no other maximum above \nRLineNeighbour{} of the exact peak within one linewidth) whose exact height above each neighboring valley is at least \nRLineDepth{} of the exact peak; line and valley positions come from the exact spectrum only.
The line test of Sec.~\ref{sec:system:measure} counts a line as detected when the device spectrum exceeds its values at the two valley positions of the exact spectrum beside the line by more than \nRLineErrors{} bootstrap standard deviations (Sec.~\ref{sec:device:protocol}).
The splitting test calls the splitting of an outer peak resolved when both maxima appear in the device spectrum and in at least \nRSplitNeeded{} of \nRSplitDraws{} redrawn FIDs, each drawn from normal distributions with the per-point standard deviations, independently between time points.
The false-call rates of the two tests were estimated before the scans, on synthetic FIDs of one and of four scans.
A false call is a line detected or a splitting resolved that the signal lacks.
For the line test applied once to one FID, the probability that any of the \nRLinesTotal{} lines is detected falsely is \nFCLineMin{} to \nFCLineMax\%.
This probability was estimated as \nRLinesTotal{} times the one-sided 95\% upper limit of the share of tested differences, over synthetic FIDs with signal, that exceed their noiseless value by more than \nRLineErrors{} bootstrap standard deviations.
The noiseless signal of an earlier circuit of this molecule passes \nFCEarlierLines{} of the \nRLinesTotal{} lines.
On the other two lines the line test made no false detection in \nFCTrials{} synthetic FIDs, \nFCTrialsEarlier{} with that signal and \nFCTrialsNull{} without signal (one-sided 95\% limit \nFCLimit{} per line).
The splitting test resolved no splitting in \nFCTrials{} synthetic FIDs of the same two kinds, which lack it (one-sided 95\% limit \nFCLimit{} per peak).
On other synthetic FIDs without the splitting it resolved a splitting in \nFCSplitFalse{} of \nFCSplitTrials{} trials, and on synthetic FIDs built just below the edge of resolution in \nFCSplitEdge\% of them.
The later scans were started on decisions taken with the results of earlier scans in view (one decision for scan~2, one for scans 3 and 4 together, with scan~4 started after a check of scan~3 gave no reason to stop, and one for scan~5), so the number of scans was not fixed in advance; these rates hold for a fixed number of scans.
A scan counts only if all its jobs finished as in their dry runs on IBM's simulated copy of the device, every file carries its expected hash and the pulse schedules match the circuits as compiled; nothing is left out because of its values.
Two changes to the analysis protocol were made before any device data existed: one set the limits of the acceptance band, one extended the choice of qubits to all candidate groups.
One change to the analysis protocol was made after the first scan had been analyzed and before any data of the second.
It let the scans of that day use the circuits compiled for the first scan.
It kept for these scans the read-out mode of the first scan, in paired shot batches of opposite preparation sign as described above.
It also added two diagnostics and changed procedural steps of the analysis.
It changed no analysis, threshold, seed of an analysis, reference value, qubit or limit.
The tests with uncertainties that include the spread between the scans, the comparisons with the noise model (Appendix~\ref{app:noise}), the two further values without the fit and the estimate of the part of $E$ common to independent scans were defined after the device data.

\subsection{Statistical uncertainties}\label{app:protocol:errors}
With $S_{FF} = \sum_{k\ge1} a_k^2|F_k|^2$, $S_{rr} = \sum_{k\ge1} a_k^2|r_k|^2$ and $S_{Fr} = \sum_{k\ge1} a_k^2 F_k^{*} r_k$, the numerator squared is $|c|^2S_{FF} - 2\,\mathrm{Re}(c^{*}S_{Fr}) + S_{rr}$, smallest at $c = S_{Fr}/S_{FF}$, where it equals $S_{rr} - |S_{Fr}|^2/S_{FF}$.
The denominator squared is $a_0^2|r_0|^2 + S_{rr} = \tfrac14 + S_{rr}$. Hence
\begin{equation}
\begin{split}
E &= \rho\,\sin\theta, \qquad \cos\theta = \frac{|S_{Fr}|}{(S_{FF}S_{rr})^{1/2}},\\
\rho &= \Big(\frac{S_{rr}}{S_{rr}+\tfrac14}\Big)^{1/2} = \nTRho.
\end{split}
\label{eq:Erho}
\end{equation}
Here $\theta$ is the angle between the apodized FID and the reference over points 1 to $N_t-1$, as complex vectors.
The quantity $\rho$ is the share of the apodized reference's norm carried by these points, given that point 0 of every FID equals the reference's value 1.
It depends on the reference and the weights $a_k$ only and is the same for every $E$ on the full-length FID at \nTField~T.
An FID of shot noise alone gives $E=\nRErrNoSignal$ on average after its fitted factor, slightly below $\rho$ because the fitted factor matches the part of the noise that happens to overlap with the reference.
At \nLowFieldHigh~T and \nLowFieldLow~T, the fields of the scans of Sec.~\ref{sec:device:lowfield}, $\rho$ is \nLowRhoHigh{} and \nLowRhoLow{} in this order, and shot noise without signal gives $E=$ \nLowErrNoSignal{} on average at both fields.
The complex factor whose modulus is the retained fraction (Sec.~\ref{sec:system:measure}) maps a circuit's noiseless signal onto its device signal; it is fitted by least squares with the weights $a_k^2$ of Eq.~\eqref{eq:E}.
The retained fraction over all time points is given below as well.
At the five time points the device values in the main text and in this Supplemental Material for the signal of both fluorines together lie between \nLowKeptMethyl{} and \nSKeptBOne.
Section~\ref{sec:device:spectrum} and this appendix also give $E$ with the fixed factor $c = 1$.

Unless a value is marked otherwise, uncertainties are standard deviations of a block bootstrap over the shot index inside each job, with bootstrap blocks of \nRBootBlock{} shot indices shared by all circuits of the job and \nRBootN{} resamples.
Bootstrap blocks of \nRBootBlock{} leave \nRBootBlocksJob{} blocks over the \nRShotsRow{} shot indices of a job; with bootstrap blocks of \nRBootBlockAlt{}, computed beside them, the bootstrap standard deviation of $E$ of the \numword{\nRPPasses} scans is \nRPErrSEFifty.
On synthetic scans the deviations of the signal from its true value were, in root mean square, \nRBootLowOne\% larger than the per-point bootstrap standard deviations for one scan and \nRBootLowFour\% larger for four; the one-scan value is the factor \nSInflate{} of Sec.~\ref{app:protocol:session}.
They contain noise correlated in time within a job, but not changes of the device between jobs or scans, because every time point sits in one job per scan.
Such changes are present.
The retained fraction at the five time points of scans 1 to 4, \nRKeptPasses, has a $\chi^2$ of \nRKeptChi{} on \nRKeptDof{} degrees of freedom against these standard deviations.
The standard deviation of the mean over scans, from their spread, gives \nRKeptFiveSpread{} instead of \nRKeptFiveSE{} for the four-scan value.
Each of these four values lies inside the acceptance band \nRKeptBand{} pre-specified per scan from the estimate \nRKeptPredicted{} (Sec.~\ref{app:protocol:rules}).
All \numword{\nRPPasses} scans together give \nRPKeptEarly~$\pm$~\nRPKeptEarlySE{} at the five time points and \nRPKeptAll~$\pm$~\nRPKeptAllSE{} as the retained fraction over all time points.
The \numword{\nRPPasses} scans differ by more than their bootstrap standard deviations ($\chi^2$ of \nRPChiEarly{} on \nRPChiDof{} degrees of freedom at the five time points); the standard deviation of the mean over scans gives \nRPKeptEarlySpread{} and \nRPKeptAllSpread{} as uncertainties of these two five-scan values.
Of scans 1 to 4, the third retained less signal than the other three: one complex factor fitted over all time points against the mean of the other three, corrected for the noise of that mean, has modulus $\nRPassThreeFactor\pm\nRPassThreeFactorSE$ for it; in the \numword{\nRPPasses}-scan analysis the same factor against the mean of the other four is $\nRPPassFactorFiveMin\pm\nRPPassFactorThreeSE$.
Scan~5 retained more signal than any of scans 1 to 4: the same factor for scan~5 against the mean of the other four scans has modulus $\nRPPassFactorFive\pm\nRPPassFactorFiveSE$ (Sec.~\ref{sec:device:spectrum}).
The device's published calibration time stamp changed between the reads before and right after the first scan.
It changed again between the reads before and right after the fourth scan.
Reads made later placed one stamp inside each of the second, third and fourth scans; the stamp inside the third scan is the one that the reads around the fourth scan had found.
At two of these stamps no published value changed; at the other two, read-out values changed.
By the protocol, such scans are reported as recalibrated during the scan and stay in the device data; no job was left out.
For $E$ the bootstrap standard deviation of the scans together is given with the per-scan values.
For the value without the fit with factor 1, the uncertainty given is the standard deviation of the mean over scans, three times its bootstrap standard deviation over shots.
With the factor 1, scans 1 to 4 give \nRErrNoFitOne~$\pm$~\nRErrNoFitOneSpread{} (bootstrap standard deviation over shots \nRErrNoFitOneShots), large because the device retains about half of the signal (fitted modulus \nRFactor); with $1/\nRKeptPredicted$, the inverse of the estimate written down before the first scan, which estimates the retained fraction at the five time points, not the fitted factor, and uses no device data, they give \nRErrNoFitPrior~$\pm$~\nRErrNoFitPriorSpread{} (\nRErrNoFitPriorShots).
The part of $E$ common to independent scans (Sec.~\ref{sec:device:spectrum}) comes from the products of the residuals of pairs of scans, in which noise independent between scans averages out; it is \nRPFloor{} for all \numword{\nRPPasses} scans and \nRErrFloor~$\pm$~\nRErrFloorSE{} for scans 1 to 4, and it ranges from \nRPFloorPairFourMinOut{} to \nRPFloorPairFourMaxOut{} over pairs among scans 1 to 4 and from \nRPFloorPairFiveMinOut{} to \nRPFloorPairFiveMaxOut{} over pairs with scan~5.
With \nRPassesSixteen{} independent scans like scans 1 to 4, on an unchanged device, $E$ would therefore fall only to about \nRErrSixteen.
Part of the fall of $E$ from \nRErrFour{} to \nRPErr{} is due to scan~5: \numword{\nRPPasses} scans like scans 1 to 4 would give about \nRPFloorExpect.
For comparison with the common part \nRErrFloor{} of scans 1 to 4, the noise model of Sec.~\ref{sec:limits} gives \nMErrNoNoise{} once the statistical noise of its trajectories is removed, and the noiseless circuit gives \nNRecord{} (Appendix~\ref{app:noise:all}).
Table~\ref{tab:errors:all} gives all rows of Table~\ref{tab:errors} with the errors for a fixed factor, the retained fraction, the single scans, two further noiseless baselines and the three circuits that ran in the jobs of scan~5 with the noise-model values of the two baselines; Table~\ref{tab:errors:lowfield} gives those of the scans at lower field.

\squeezetable
\begin{table*}[t]
\caption{All errors of the computed and measured $^{19}$F FIDs against the exact spectrum. $M$: product-formula steps per time point. The indented rows of the first part of the table are the strong-coupling circuit with noise; the last part holds the three circuits that ran in the jobs of scan~5 and the noise-model values of the two baselines. $E$: Eq.~\eqref{eq:E}, one complex factor $c$ fitted over points 1 to $N_t-1$; the two columns beside it fix $c$ instead. Retained fraction: device signal over the noiseless signal of the same circuit, at the five time points $k=\nREarlyK$. Lines: isolated lines of the exact spectrum detected; splittings: splittings of the outer peaks resolved. Noiseless entries count a line as detected when the spectrum is higher at the line than at both valley positions, and a splitting as resolved when both maxima are present; device entries use the tests of Sec.~\ref{sec:system:measure}, which take the uncertainties of the measurement into account, with the pre-specified bootstrap seed; some notes add the counts with other seeds. CZ: two-qubit gates per circuit after routing, range over time points; noiseless entries are routed on the second qubit set (Appendix~\ref{app:circuit:compile}) unless a note says otherwise, and device entries give the counts of the circuits that ran (Table~\ref{tab:device}).}
\label{tab:errors:all}
\begin{ruledtabular}
\begin{tabular}{lcccccccc}
Circuit & $M$ & $E$ & $E$, $c=1$ & $E$, $c=1/\nRKeptPredicted$ & Retained fraction & Lines & Splittings & CZ \\
\colrule
Exact & -- & 0 & 0 & -- & -- & \nNLinesExact & \nNSplitExact & -- \\
Exact-pair step & 1 & \nNOneStepTrace\footnotemark[1] & \nNOneStepTraceUnity\footnotemark[1] & --\footnotemark[2] & -- & \nNLinesOneExact & \nNSplitOneExact & \nNPlainOneCZ \\
Trotter step & 1 & \nNOneStepTrace\footnotemark[1] & \nNOneStepTraceUnity\footnotemark[1] & --\footnotemark[2] & -- & \nNLinesOneTrotter & \nNSplitOneTrotter & \nSCZBOneMin\footnotemark[3] \\
Exact-pair steps, lexicographic order & 3 & \nNPlainThreeCode\footnotemark[4] & \nNPlainThreeCodeUnity & --\footnotemark[2] & -- & -- & -- & \nNPlainThreeCodeCZ \\
Exact-pair steps, grouped palindromic & 3 & \nNPlainThreeBest\footnotemark[4] & \nNPlainThreeBestUnity & --\footnotemark[2] & -- & \nNLinesPlainThreeBest & \nNSplitPlainThreeBest & \nNPlainThreeBuiltCZMin\footnotemark[3] \\
Strong-coupling circuit & 1 & \nNRecord & \nNRecordUnity & --\footnotemark[2] & -- & \nNLinesRecord & \nNSplitRecord & \nNRecordCZmin--\nNRecordCZmax \\
\quad noise model\footnotemark[5] & 1 & $\nMErr\pm\nMErrSE$ & $\nMErrNoFitOne\pm\nMErrNoFitOneSE$ & $\nMErrNoFitPrior\pm\nMErrNoFitPriorSE$ & -- & -- & -- & \nRCZMin--\nRCZMax \\
\quad device, scan 1 & 1 & \nRErrPassOne & \nRErrNoFitOnePassOne & \nRErrNoFitPriorPassOne & \nRKeptPassOne & \nRLinesPassOne\footnotemark[7] & \nRSplitPassOne & \nRCZMin--\nRCZMax \\
\quad device, scan 2 & 1 & \nRErrPassTwo & \nRErrNoFitOnePassTwo & \nRErrNoFitPriorPassTwo\footnotemark[14] & \nRKeptPassTwo & \nRLinesPassTwo\footnotemark[7] & \nRSplitPassTwo & \nRCZMin--\nRCZMax \\
\quad device, scan 3 & 1 & \nRErrPassThree & \nRErrNoFitOnePassThree & \nRErrNoFitPriorPassThree & \nRKeptPassThree & \nRLinesPassThree\footnotemark[7] & \nRSplitPassThree & \nRCZMin--\nRCZMax \\
\quad device, scan 4 & 1 & \nRErrPassFour & \nRErrNoFitOnePassFour & \nRErrNoFitPriorPassFour & \nRKeptPassFour & \nRLinesPassFour\footnotemark[7] & \nRSplitPassFour & \nRCZMin--\nRCZMax \\
\quad device, scan 5 & 1 & $\nRPErrPassFive\pm\nRPErrPassFiveSE$\footnotemark[12] & \nSErrNoFitOneRepeat & --\footnotemark[9] & \nRPKeptPassFive & \nSLines\footnotemark[7] & \nSSplit & \nRCZMin--\nRCZMax \\
\quad device, scans 1--4\footnotemark[6] & 1 & $\nRErrFour\pm\nRErrFourSE$ & $\nRErrNoFitOne\pm\nRErrNoFitOneSpread$ & $\nRErrNoFitPrior\pm\nRErrNoFitPriorSpread$ & $\nRKeptFiveRound\pm\nRKeptFiveSpread$ & \nRLines\footnotemark[13] & \nRSplitFixed & \nRCZMin--\nRCZMax \\
\quad device, scans 1--5\footnotemark[6] & 1 & $\nRPErr\pm\nRPErrSE$ & --\footnotemark[15] & --\footnotemark[15] & $\nRPKeptEarly\pm\nRPKeptEarlySpread$ & \nRPLines & 2 & \nRCZMin--\nRCZMax \\
\colrule
\multicolumn{9}{l}{Jobs of scan~5, one scan of each circuit\footnotemark[8]} \\
\quad strong-coupling circuit & 1 & $\nSErrRepeat\pm\nSErrRepeatSE$ & $\nSErrNoFitOneRepeat\pm\nSErrNoFitOneRepeatSE$ & --\footnotemark[9] & $\nSKeptRepeat\pm\nSKeptRepeatSE$ & \nSLines\footnotemark[7] & \nSSplit & \nSCZRepeatMin--\nSCZRepeatMax \\
\quad one Trotter step & 1 & $\nSErrBOne\pm\nSErrBOneSE$ & $\nSErrNoFitOneBOne\pm\nSErrNoFitOneBOneSE$ & --\footnotemark[9] & $\nSKeptBOne\pm\nSKeptBOneSE$ & --\footnotemark[11] & -- & \nSCZBOneMin \\
\quad\quad noise model\footnotemark[10] & 1 & $\nSModelBOne\pm\nSModelBOneSE$ & -- & -- & -- & -- & -- & -- \\
\quad three exact-pair steps & 3 & $\nSErrBTwo\pm\nSErrBTwoSE$ & $\nSErrNoFitOneBTwo\pm\nSErrNoFitOneBTwoSE$ & --\footnotemark[9] & $\nSKeptBTwo\pm\nSKeptBTwoSE$ & --\footnotemark[11] & -- & \nSCZBTwoMin \\
\quad\quad noise model\footnotemark[10] & 3 & $\nSModelBTwo\pm\nSModelBTwoSE$ & -- & -- & -- & -- & -- & -- \\
\end{tabular}
\end{ruledtabular}
\footnotetext[1]{Value of the trace signal of Eq.~\eqref{eq:multiplet}, the same for both steps (Appendix~\ref{app:onestep-proof}). Estimates from \numword{\nNRandomStates} random initial states give $E = \nNOneExact$ (exact-pair step) and \nNOneTrotter{} (Trotter step), and \nNOneExactUnity{} and \nNOneTrotterUnity{} with $c = 1$; the exact-pair step from \numword{\nRRefStates} states gives $E = \nNOnePlainEight$, and the one-step Trotter circuit of scan~5 gives $E = \nSNoiselessBOne$ without noise (Sec.~\ref{sec:device:session}). Lines and splittings are counted on the estimates from \numword{\nNRandomStates} states.}
\footnotetext[2]{The fixed factor $1/\nRKeptPredicted$ applies to FIDs with device or model noise only.}
\footnotetext[3]{Built on the device qubit set (Appendix~\ref{app:circuit}); in the Trotter row, the count of the circuits built for scan~5, one two-qubit unitary per pair, as in the exact-pair step, with other angles.}
\footnotetext[4]{The pair factors of the first of the three steps cannot change the noiseless trace signal (Appendix~\ref{app:onestep-proof}).}
\footnotetext[5]{The circuits that ran on the device, simulated under the noise model of Sec.~\ref{sec:limits}. The uncertainty of $E$ is the spread over draws of independent noise per time point, with the standard deviations of the mean over noise trajectories. The uncertainties of the two values with a fixed factor come from resampling the noise trajectories (Appendix~\ref{app:noise}).}
\footnotetext[6]{Mean of the scans. The uncertainty of $E$ is one bootstrap standard deviation over shots within jobs; the uncertainties of the columns with a fixed factor and of the retained fraction are standard deviations of the mean over scans; lines are counted with the bootstrap standard deviations (Sec.~\ref{sec:device}).}
\footnotetext[7]{Line and splitting tests of Sec.~\ref{sec:system:measure} on the scan alone; for scan~5, \nSLinesFiveShare{} of \nSDrawSets{} other sets of bootstrap draws give one line fewer.}
\footnotetext[8]{One scan of each circuit on the qubits of \nRDate{}, all three in every job (Sec.~\ref{sec:device:session}). The uncertainty of $E$ is one bootstrap standard deviation over shots within jobs, times the factor of Sec.~\ref{app:protocol:session}; that of the retained fraction is the bootstrap standard deviation without it.}
\footnotetext[9]{With each circuit's own estimate of the retained fraction, computed from the calibration data of scan~5 and written down before the scan (\nSKeptEstRepeat, \nSKeptEstBOne, \nSKeptEstBTwo, for the strong-coupling circuit, the one-step Trotter circuit and the three-step circuit of Sec.~\ref{sec:device:session} in this order), the values are $\nSErrNoFitPriorRepeat\pm\nSErrNoFitPriorRepeatSE$, $\nSErrNoFitPriorBOne\pm\nSErrNoFitPriorBOneSE$ and $\nSErrNoFitPriorBTwo\pm\nSErrNoFitPriorBTwoSE$ in the same order. These uncertainties and those with $c=1$ are bootstrap standard deviations without the factor of Sec.~\ref{app:protocol:session}.}
\footnotetext[10]{Noise model of Sec.~\ref{sec:limits} on the calibration data of \nRDate{}, computed before scan~5; uncertainties from resampling the noise trajectories. For the strong-coupling circuit the model value is that of the first part of the table.}
\footnotetext[11]{The line test of Sec.~\ref{sec:system:measure} counts \nSLinesBOne{} (one Trotter step) and \nSLinesBTwo{} (three exact-pair steps) lines higher than both valley positions by more than \nRLineErrors{} bootstrap standard deviations. The false-call rates of Sec.~\ref{app:protocol:rules} were estimated for other signals, so these counts are not called detected lines. Their noiseless spectra are higher than both valleys at \nSLinesNoiselessBOne{} and \nSLinesNoiselessBTwo{} of the \nSLinesTotal{} lines.}
\footnotetext[12]{Raw bootstrap standard deviation; the part of the table for the jobs of scan~5 below carries the factor of Sec.~\ref{app:protocol:session}.}
\footnotetext[13]{With the pre-specified bootstrap seed; with four of the five other seeds of Sec.~\ref{sec:device:spectrum}, \nRLinesFourSeedsMin, and with the remaining one, \nRLinesFourSeedsMax; with the uncertainties times $\lambda=\nRPassFactor$ from scans 1 to 4, \nRLinesPass{} lines and \nRSplitPass{} splitting (\nRSplitPassSecond{} of \nRSplitDraws{} at \nRPeakRight~Hz).}
\footnotetext[14]{The fitted factor of scan~2 has modulus \nRFitModPassTwo{} and phase \nRFitArgPassTwo{}, close to $1/\nRKeptPredicted$, so the two values agree to four digits.}
\footnotetext[15]{Columns with a fixed factor: scans 1 to 4, singly and together; scan~5 alone with $c = 1$ (with its own estimate: note i).}
\end{table*}

\begin{table*}[tb]
\caption{All errors of the scans at lower field (Sec.~\ref{sec:device:lowfield}; Appendix~\ref{app:lowfield:device}; Sec.~\ref{app:protocol:lowfield}): one scan of each circuit, all three in every job, on the qubits of Table~\ref{tab:device}. $M$: product-formula steps per time point. $E$: Eq.~\eqref{eq:E} against the exact spectrum of the circuit's field, one complex factor fitted; uncertainty: one bootstrap standard deviation over shots within jobs times the factor of Sec.~\ref{app:protocol:session} without changes of the device between jobs. The two columns beside $E$ fix the factor instead: $c=1$, and $c$ the inverse of each circuit's own estimate of the retained fraction, written down before the run (\nLowKeptEstHigh, \nLowKeptEstLow, \nLowKeptEstMethyl{} in the order of the rows); their uncertainties are bootstrap standard deviations without the factor of Sec.~\ref{app:protocol:session}. Retained fraction over all time points; the values at the five time points are in Table~\ref{tab:lowfield}. Lines: lines higher than both valley positions by more than \nRLineErrors{} bootstrap standard deviations, of the lines selected from the exact spectrum of the field; not reported as detected lines, because the false-call rates of Sec.~\ref{app:protocol:rules} were estimated from the synthetic scans of the analysis at \nTField~T only. CZ: two-qubit gates per circuit as compiled, range over the circuits.}
\label{tab:errors:lowfield}
\begin{ruledtabular}
\begin{tabular}{p{0.20\textwidth}cccccccc}
Circuit & Field (T) & $M$ & $E$ & $E$, $c=1$ & $E$, $c=1/\mathrm{est.}$ & Retained fraction (all points) & Lines & CZ \\
\colrule
\raggedright strong-coupling circuit & \nLowFieldHigh & 1 & $\nLowErrHigh\pm\nLowErrHighSE$ & $\nLowFixedOneHigh\pm\nLowFixedOneHighSE$ & $\nLowFixedEstHigh\pm\nLowFixedEstHighSE$ & \nLowKeptAllHigh & \nLowLinesHigh{} of \nLowLinesHighOf & \nLowCZHighMin--\nLowCZHighMax \\
\raggedright strong-coupling circuit & \nLowFieldLow & 1 & $\nLowErrLow\pm\nLowErrLowSE$ & $\nLowFixedOneLow\pm\nLowFixedOneLowSE$ & $\nLowFixedEstLow\pm\nLowFixedEstLowSE$ & \nLowKeptAllLow & \nLowLinesLow{} of \nLowLinesLowOf & \nLowCZHighMin--\nLowCZHighMax \\
\raggedright methyl-coupled variant\footnotemark[1] & \nLowFieldLow & 1 & $\nLowErrMethyl\pm\nLowErrMethylSE$ & $\nLowFixedOneMethyl\pm\nLowFixedOneMethylSE$ & $\nLowFixedEstMethyl\pm\nLowFixedEstMethylSE$ & \nLowKeptAllMethyl & \nLowLinesMethyl{} of \nLowLinesLowOf & \nLowCZMethylMin--\nLowCZMethylMax \\
\end{tabular}
\end{ruledtabular}
\footnotetext[1]{The methyl-coupled variant, the strong-coupling circuit with methyl-coupled outer-pair gates of Sec.~\ref{sec:multistep:lowfield}; it conserves the $z$ components of the two CHF protons and the six methyl protons.}
\end{table*}

\subsection{Choice of qubits, jobs and device time}
\label{supp:protocol}

Before scan~1 the no-error probability of the strong-coupling circuit was predicted from the device's calibration data for every candidate group of \nRQubitCount{} qubits of \texttt{ibm\_boston} (\nRGroups{} groups), as the mean logarithm over \nRPredPoints{} time points, each compiled with its best routing seed; the group with the largest value was used.
The circuits of the experiment on the device were then compiled on that group, each time point with the routing of fewest CZ gates among \nRSeeds{} seeds.
The analysis protocol of Sec.~\ref{app:protocol:rules} had first evaluated this prediction only for a shortlist of groups; a change to the protocol, made before any dry run for scans 1 to 4 and before any device data were taken, extended it to all groups, and the qubits it selected were named before the first scan was sent.

The circuits are dealt at random over \nRJobsPass{} jobs in each of scans 1 to 4 and, in scan~5, over \nSJobs{} jobs shared with the two baselines, anew in every scan, so that a change of the device between jobs falls on different time points in different scans.
Scans 1 to 4 used the circuits compiled for the first scan; the circuits of scan~5 are identical to them gate for gate.
Before each of scans 1 to 4 the device's calibration data were compared with those the circuits were compiled from, a comparison that lets only read-out values change, and they passed it at every read of the session of scans 1 to 4.

Each of scans 1 to 4 was charged \nRChargePass~s (rounded to two decimals), \nRChargeAll~s in all; the jobs of scan~5, shared with the two baselines, were charged \nSCharge~s (Table~\ref{tab:device}).
Charges are IBM resource units times 60~s from the usage figure of IBM's job metadata; each of scans 1 to 4 is within \nRChargeDry~s of its dry runs on IBM's simulated copy of the device.

\subsection{Line and splitting tests with uncertainties that include the spread between scans}\label{app:protocol:spread}
The line and splitting tests use the same per-point bootstrap standard deviations and so leave out the changes between scans.
A scan-to-scan factor $\lambda$ was therefore defined; its definition was written after the data of scans 1 to 4 and before the factor was computed; for \numword{\nRPPasses} scans the same form was used.
For every time point $k\ge1$ and for the real and imaginary parts, the variance between scans of the mean over $P=\nRPPasses$ scans is $v_k=\sum_p(y_{pk}-\bar y_k)^2/[P(P-1)]$, where $y_{pk}$ is scan $p$'s signal and $\bar y_k$ that mean.
With weights $w_k=\exp(-\nRKElevenWeight\,k/\nRTimePointsLast)$, $\lambda^2=\sum_k w_k(v_k^{\mathrm{Re}}+v_k^{\mathrm{Im}})/\sum_k w_k(\sigma_k^{\mathrm{Re}\,2}+\sigma_k^{\mathrm{Im}\,2})$ with $\sigma_k$ the bootstrap standard deviations of the measured FID, and $\lambda=\max(1,\sqrt{\lambda^2})$.
$w_k$ is the square of the window $a_k$ of $E$, so each time point counts as it counts in $E$.
The line test and the splitting test are then repeated with all uncertainties multiplied by $\lambda$, with the pre-specified bootstrap seed and \nRSplitNeeded{} of \nRSplitDraws{} draws required.
The factor is pooled over the time points of the FID because a variance from $P$ scans at one time point has only $P-1$ degrees of freedom, and the gain differences between scans are kept in it.
The result is $\lambda=\nRPLambda$, with both splittings resolved, in \nRPSplitLeftLambda{} and \nRPSplitRightLambda{} of \nRSplitDraws{} draws, and the same \nRPLinesLambda{} of the \nRLinesTotal{} lines detected as with the bootstrap standard deviations alone, with the pre-specified bootstrap seed and with each of the other seeds.
The factors that scale each scan onto the mean of all \numword{\nRPPasses} scans differ (moduli \nRPPassGainsOut, largest for scan~3 and smallest for scan~5), and the one fitted factor on the mean absorbs them; with each scan so scaled $\lambda=\nRPLambdaFlat$, so these differences account for most of the excess over 1.
The two detected lines with the lowest ratios, at $\nRPLineA$~Hz and $\nRPLineB$~Hz, have ratios \nRPLineRatioA{} and \nRPLineRatioB{} against \nRLineErrors{} without $\lambda$ and \nRPLineRatioAf{} and \nRPLineRatioBf{} with it; the count falls by one line only for $\lambda>\nRPLambdaEdge$.
On \numword{\nRPPasses} scans the splitting test was repeated with $\lambda$ and with each of the other seeds of the bootstrap draws; neither changes either result.

\subsection{Lines near the threshold, synthetic scans and counts without a test}\label{app:protocol:counts}
Of the \nRLines{} lines that scans 1 to 4 detect, two lie just above the threshold of \nRLineErrors{} bootstrap standard deviations, at \nRLinesLimitLow{} and \nRLinesLimitHigh{} standard deviations.
Synthetic sets of four scans with shot noise only detect \nRLinesSynthHigh{} lines on average if the device retains \nRKeptSynthHigh{} of the signal at every time point and \nRLinesSynthLow{} if it retains \nRKeptSynthLow; scans 1 to 4 retain \nRKeptAllFour{} over all time points, and their retained fraction scatters between time points by \nRRefDevKept{} beyond its uncertainties; Appendix~\ref{app:noise} analyzes this scatter.
The synthetic sets retain one fraction at every time point and on both fluorines.
Without a pre-specified test, the device spectrum of all \numword{\nRPPasses} scans reproduces \nRPMaxima{} of the \nNLinesTotal{} peaks of the exact spectrum (\nRPMaximaChance{} expected by chance, the mean count with its maxima shifted in frequency) and resolves \nRPPairsResolved{} of the \nNPairsTotal{} close peak pairs of the exact spectrum, \nRPPairsConfirmed{} of them also in at least \nRSplitNeeded{} of \nRSplitDraws{} redrawn FIDs (Sec.~\ref{sec:device:spectrum}).

\subsection{Scan 5 and the two baselines}\label{app:protocol:session}
Every circuit in the jobs of scan~5 had shot batches of \nSShotsRow{} shots, with the same shot batches per time point as scans 1 to 4, so the three circuits had equal shots at every time point.
For scan~5 the strong-coupling circuit was compiled anew on later calibration data and gave the circuits of scans 1 to 4 again, gate for gate; its qubits were chosen by the same ranking over all \nRGroups{} candidate groups on those data, and the qubits of scans 1 to 4 ranked first again.
No qubit group was chosen for the baselines.
The analysis of scan~5 and of its two baselines, criteria included, was fixed in writing before any of their data.
Each circuit's $E$ is computed from its one scan as for the measured FID, with the block bootstrap described in Sec.~\ref{app:protocol:errors} (bootstrap blocks of \nRBootBlock{} shot indices, \nRBootN{} resamples, the pre-specified bootstrap seed) and the same draws for the three circuits of a job.
The uncertainties of $E$ and of the differences $D$ are multiplied by \nSInflate, a factor pre-specified for scan~5: the root mean square of the deviations of the time signal from its true value, in units of its per-point bootstrap standard deviations, on synthetic single scans of the experiment on the device.
These uncertainties are not multiplied by $\lambda$, which comes from the spread between the scans.
For each baseline the analysis finds the strong-coupling circuit closer to the exact spectrum if $D$ exceeds \nSThreshold{} times its uncertainty, the baseline closer if $D$ lies below minus that bound, and is inconclusive otherwise; no analysis compares the two baselines.
The strong-coupling circuit's $E$ of scan~5 is classified as within the scan-to-scan range of scans 1 to 4 if it differs from the mean of their four values by at most \nSThreshold$\sqrt{e^2+s^2}$, with $e$ its uncertainty and $s=\nSFirstSd$ the standard deviation of those four values, and as lower or higher than scans 1 to 4 otherwise.
The strong-coupling circuit's $E$ of scan~5 lies below each of the four values of scans 1 to 4 and within the limit of this criterion, so the criterion classifies it as within their scan-to-scan range.
It differs by \nSDayDiff{} from the mean \nSFirstMean{} of the four scans of \nRDate{} (\nRErrPassOne, \nRErrPassTwo, \nRErrPassThree{} and \nRErrPassFour), less than the limit \nSDayLimit{} set by the uncertainty of $E$ and the standard deviation of those four values.
The limit is wide: the shot noise of a single scan enters it twice, once in the standard deviation of the four values and once in the uncertainty of $E$.
The retained fraction at the five time points was \nSKeptRepeat~$\pm$~\nSKeptRepeatSE{} in scan~5 and \nRKeptPassOne, \nRKeptPassTwo, \nRKeptPassThree{} and \nRKeptPassFour{} in scans 1 to 4.
$E$ depends on it through the shot-noise floor: with the shots per time point fixed, a loss that only scales the noiseless signal is absorbed by the fitted factor but still raises $E$ through that floor.
The experiment on the device was planned as four scans; the number was not binding (Sec.~\ref{app:protocol:rules}).
Scan~5 was first analyzed on its own (the test above, Sec.~\ref{sec:device:session}): it resolves both outer splittings, of which scans 1 to 4 together resolve one, and detects \nSLines{} of the \nRLinesTotal{} lines with the pre-specified bootstrap seed (one fewer in \nSLinesFiveShare{} of \nSDrawSets{} other sets of bootstrap draws), against \nRLinesPassOne, \nRLinesPassTwo, \nRLinesPassThree{} and \nRLinesPassFour{} for scans 1 to 4 with that seed.
The two outer splittings of scan~5 are resolved in \nSSplitResLeft{} and \nSSplitResRight{} of \nRSplitDraws{} redrawn FIDs, where \nRSplitNeeded{} were needed; the counts of a single scan are not compared with those of the mean of all \numword{\nRPPasses} scans.
Scans 1 to 4 together detect \nRLines{} lines with that seed and \nRLinesFourSeedsMin{} with four of the five other seeds of Sec.~\ref{sec:device:spectrum}, \nRLinesFourSeedsMax{} with the remaining one; when the uncertainties include the spread between the four scans, they detect \nRLinesPass{} lines and resolve one splitting.
On \nSDate, with this result known and before any value of the \numword{\nRPPasses} scans together was computed, we decided that all \numword{\nRPPasses} scans form the measured FID of Sec.~\ref{sec:device}.
Neither the analysis pre-specified for scan~5 nor the analysis protocol of scans 1 to 4 provided for a fifth scan in the measured FID.

The time stamp of the device's published calibration data changed once during the scan, inside job \nSRecalJob{} of \nSJobs; none of the published values changed between the reads before and right after the scan.
By the analysis pre-specified for scan~5, which takes this point from the analysis protocol of scans 1 to 4, such a scan is reported as recalibrated during the scan and stays in the data.

Under the noise model of Sec.~\ref{sec:limits}, built from the calibration data of \nRDate{} and computed before scan~5, the strong-coupling circuit, the one-step Trotter circuit and the three-step circuit give $E=\nSModelRepeat\pm\nSModelRepeatSE$, $\nSModelBOne\pm\nSModelBOneSE$ and $\nSModelBTwo\pm\nSModelBTwoSE$, and the differences of the baselines' values from the strong-coupling circuit's are $\nSModelDeltaBOne\pm\nSModelDeltaBOneSE$ and $\nSModelDeltaBTwo\pm\nSModelDeltaBTwoSE$.
For the strong-coupling circuit the model value is that of the circuits of \nRDate, which ran again in scan~5.
The model's values describe the device as calibrated on \nRDate, the day of scans 1 to 4.

\subsection{The scans at lower field}\label{app:protocol:lowfield}
The analysis of the scans at lower field of Sec.~\ref{sec:device:lowfield}, with its thresholds, random seeds, line lists, outer-peak doublets and synthetic scans, was fixed in writing, with the hashes of its input files, before the first job was sent.
All three circuits ran in every one of the \nLowJobs{} jobs, \nLowCircuits{} circuits in all (\nRTimePoints{} time points, two read-outs, three circuits).
They ran on the qubits of Table~\ref{tab:device}, kept by two criteria written before the run: the qubits stay unless a check of the day's calibration data against the earlier data flags one of them (none was flagged), and they stay if, among the \nRGroups{} candidate groups ranked again by the mean logarithm of the predicted no-error probability on the calibration data read before the run, they are first or within \nLowRankMargin{} of the first group.
The ranking scored the strong-coupling circuit of the \nTField~T scans at \nLowRankTimePoints{} of its \nRTimePoints{} time points, a stand-in for the three circuits; the qubits ranked second, \nLowRankDiff{} below the first.
The factor \nSInflate{} on the uncertainties of $E$ and of $D$ was carried over unchanged from scan~5 by the analysis fixed before the run.
Their shots came in shot batches of \nSShotsRow{} shots, \nLowBatchesMin{} to \nLowBatchesMax{} shot batches per time point and circuit for the two read-outs together, in the layout of the circuits at \nTField~T and equal for the three circuits, so that the three had equal shots at every time point.
The jobs were charged \nLowCharge~s of device time.
The calibration data on which the jobs ran carry a time stamp after the jobs were sent and before the first of them ran; they differed from those the circuits were built on only in read-out values.
The \nLowJobs{} jobs ran in \nLowRunMinutes~min.
The lines of the line test were selected from the exact spectrum of each field by the criterion for lines of the analysis at \nTField~T (Sec.~\ref{app:protocol:rules}), the outer-peak doublets by a criterion that generalizes the choice of the two outer-peak doublets at \nTField~T (at each end of the spectrum, the outermost maximum of the exact spectrum and its inner neighbor if they lie less than \nNPairLimit~Hz apart), which at \nTField~T gives the two doublets of Sec.~\ref{sec:device:spectrum}: \nLowLinesHighOf{} lines and two doublets at \nLowFieldHigh~T, \nLowLinesLowOf{} lines and no doublet at \nLowFieldLow~T.
The only noise in the synthetic scans is shot noise.

The checks made after the pre-specified analysis are in Appendix~\ref{app:lowfield:device}.

\subsection{Side tests on the device}\label{supp:protocol:side}
The side tests reported here, all before the experiment on the device, ran an earlier version of the strong-coupling circuit on other qubits of the same device.
Decoupling pulses written into the circuit reduced the phase errors of the two fluorines at the first time point from \nTestPhaseBeforeFirst$^\circ$ to within about \nTestPhaseAfterFirst$^\circ$ in one test and from \nTestPhaseBeforeSecondPlus$^\circ$ and \nTestPhaseBeforeSecondMinus$^\circ$ to about \nTestPhaseAfterSecond$^\circ$ in the other; IBM's twirled copy of the circuit, which was longer and had twice the $\sqrt{X}$ pulses, retained $\nTestTwirl\pm\nTestTwirlSE$ of the untwirled circuit's signal side by side, a loss that cannot be attributed to the twirling alone.
At a repetition delay of \nRDelay~\textmu s the signal was \nTestDelay{} of that at \nTestDelayLong~\textmu s; the comparison rests on one job at each delay, and the phase of the signal also differed between the two jobs.
The smallest cost of the start measurements that these tests could detect is about \nTestStart\%.
In these tests the retained fraction of one compiled circuit moved by \nTestDrift\% between jobs, which is why every circuit of the experiment on the device is in every scan.

\section{Noise-model analyses}
\label{supp:noise}
\label{app:noise}

To see how much of the error of the device spectrum ordinary gate and idle noise can produce, we simulated the circuits run on the device at \nTField~T under a noise model built from the device's calibration data, with nothing in the model fitted to the device data.
The model of Sec.~\ref{app:noise:model} is built from the calibration data read before scan~1 (Appendix~\ref{supp:protocol}).
It is compared with scans 1 to 4, which give $E=\nRErrFour\pm\nRErrFourSE$ (Sec.~\ref{sec:device:spectrum}).
Scan~5 ran on later calibration data; its three circuits are compared with the model in Sec.~\ref{app:noise:baselines}.
Section~\ref{app:noise:all} gives the comparison over the whole FID, Sec.~\ref{app:noise:kept} the comparison per time point, Sec.~\ref{app:noise:sources} the search for a dominant error source or circuit location, Sec.~\ref{supp:noise:weight} the error weight and Sec.~\ref{supp:noise:alltimes} the retained fraction of the model against signal sign, time and gate count.

\subsection{The model}
\label{app:noise:model}

The noise model is built from the calibration data of \texttt{ibm\_boston} read before scan~1.
For CZ, $\sqrt{X}$ and X gates it applies a depolarizing error and thermal relaxation over the gate's length, with a total equal to the calibrated gate error; every delay carries thermal relaxation with the calibrated $T_1$ and $T_2$; all thermal relaxation, in gates and delays, is at zero temperature; z rotations and the start measurements carry no error; the read-out enters as the factor $1-p(0|1)-p(1|0)$ of each read-out qubit.
The offset $p(0|1)-p(1|0)$ of the read-out is not modelled; it cancels because the readings of the two preparation signs, equal in number, enter the signal with opposite signs (Appendix~\ref{app:protocol:circuits}).
Not in the model: coherent gate errors, crosstalk and ZZ coupling between neighbors, leakage, drift, back-action of the start measurements, and changes of the calibration between the scans.
At \numword{\nMCtrlPoints} time points the model without noise reproduces the noiseless signal used by the analysis program: for the model run without noise and without the read-out factor, the model's signal divided by the noiseless signal of the circuit used by the analysis program is \nMCtrl$\,\pm\,$\nMCtrlSE.

All circuits run on the device at \nTField~T were simulated as sent, with start measurements, decoupling pulses and delays, with \nMTraj{} noise trajectories per circuit (\nMTrajFew{} for the one-step Trotter circuit and the three-step circuit of scan~5; Sec.~\ref{app:noise:baselines}), half for each preparation sign, by the state-vector method of Qiskit Aer \nMAer~\cite{JavadiAbhari2024Qiskit}.
The model's total fluorine signal, with the read-out factor applied, is processed exactly like the measured FID: same time points and normalization, window and spectral width, one fitted complex factor, units of the exact peak.
The device bits are not corrected for read-out either.
The processing reproduces the spectra computed by the analysis program and the \nRErrFour{} of scans 1 to 4.

\subsection{Model and device over the whole FID}
\label{app:noise:all}

Processed like the measured FID, the noise-model FID has $E=\nMErr\pm\nMErrSE$, against \nRErrFour{} for scans 1 to 4; with the statistical noise of each FID removed (trajectories in the model, shots on the device) they are \nMErrNoNoise{} and \nRErrFloor, a ratio of $\nMRatio\pm\nMRatioSE$.
The uncertainty of the model's $E$ is the standard deviation of $E$ over \nMErrDraws{} draws.
Each draw adds Gaussian noise to the real and imaginary parts of the signal, independently at every time point, with the standard deviations of the mean over noise trajectories; the factor is refitted and the spectrum recomputed.
The exact reference enters without an uncertainty.
The two FIDs lie closer to each other than either lies to the exact spectrum.
With each FID scaled by the factor fitted for its $E$, the relative $L^2$ distance of the apodized model FID from the measured one is \nMDevDist~$\pm$~\nMDevDistSE{} (uncertainty from the model's noise trajectories and the device's shots).
This distance is the error of Eq.~\eqref{eq:E} with the measured FID as the reference and no further factor.
Their residuals from the exact signal point the same way (cosine \nMCosine{} between the two residuals).
Both numbers include the FIDs' statistical noise.
The model thus gives an error of the same kind as the device's and of about four fifths of its size.
The difference between the two spectra is larger than noise alone as a whole (rms \nMSpecRms{} against \nMSpecRmsNoise), but no single frequency stands out: its largest value is exceeded by noise alone in \nMSpecMax\% of draws.
Without the read-out factor the model's error is \nMErrNoRO, so the read-out contributes little to it.
By its fitted factor the model retains more of the noiseless signal than the device; the ratio device to model is \nMFactorRatio.
Without the fit, with factor 1 and with the factor $1/\nRKeptPredicted$, the inverse of the retained fraction estimated from calibration data before the first scan (Appendix~\ref{app:protocol:rules}), the model gives $\nMErrNoFitOne\pm\nMErrNoFitOneSE$ and $\nMErrNoFitPrior\pm\nMErrNoFitPriorSE$, with uncertainties from resampling the trajectories, against \nRErrNoFitOne{} and \nRErrNoFitPrior{} for scans 1 to 4.

\subsection{Retained fraction per time point}
\label{app:noise:kept}

\begin{figure}[tbp]
\includegraphics[width=\columnwidth]{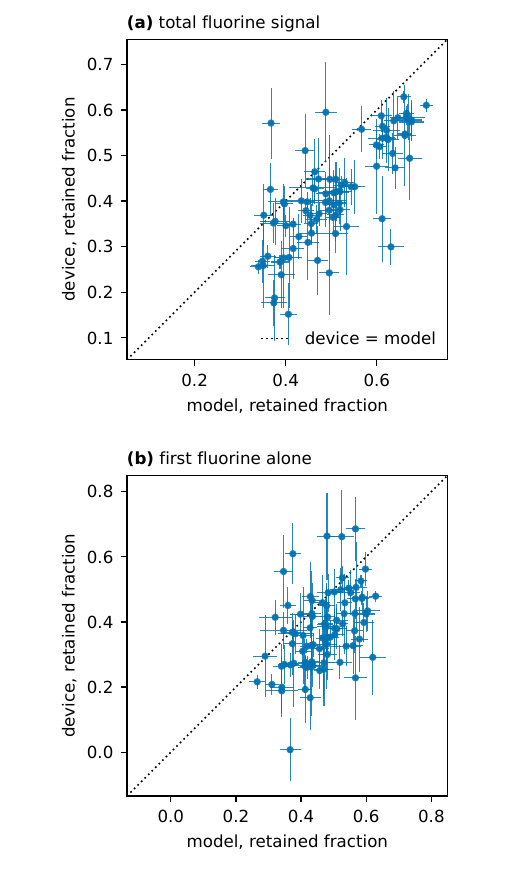}
\caption{Retained fraction of scans 1 to 4 on the device against that of the noise model, on the \nMPoints{} time points with a noiseless signal above \nMSignalCut: (a) the total fluorine signal, (b) the first fluorine alone, $\mathrm F_1$, whose read-out qubit depends on the routing of each time point.
The retained fraction is the signal divided by the noiseless signal of the same circuit; the uncertainties shown are one bootstrap standard deviation over shots (device) and one standard deviation of the mean over noise trajectories (model).
Most points lie below the diagonal; the weighted means in (a) are \nMDevLevel{} for the device and \nMModLevel{} for the model; no fitted line is drawn, and the dotted line marks equal device and model values.
A line $y = a + b\,m$ fitted on a random half of the time points accounts on the other half for \nMVar{} of the device's variance beyond its statistical uncertainties in (a) and \nMVarFirst{} in (b) (medians over random halvings).}
\label{fig:noise:kept}
\end{figure}

Per time point the model follows the device in part.
On the \nMPoints{} time points with a noiseless signal above \nMSignalCut, comparison tests fixed before the run compare the model's retained fraction $m_k$ with the device's $y_k$ (Fig.~\ref{fig:noise:kept}).
Excess variance means the variance between time points beyond the statistical uncertainties.
For the total fluorine signal, a line $y = a + b\,m$ fitted on a random half of the time points and scored on the other half accounts for \nMVar{} (\nMVarRange{} over random splits of the time points) of the excess variance, against at most \nMVarNull{} for shuffled models; the weighted correlation is \nMCorr{} and the slope of the line is $\nMSlope\pm\nMSlopeSE$.
On synthetic data that carry the statistical uncertainties of the device and of the model this statistic reads low: the observed value fits true shares from \nMTrueShare{} and not a share of 1.
For the first of the two fluorines alone the share is \nMVarFirst{} (\nMVarFirstRange), which fits true shares from about a quarter to about seven tenths; for the second spin it is \nMVarSecond.
In the model the two spins follow nearly one pattern over the time points (correlation \nMSpinCorrModel); on scans 1 to 4 they do not (\nMSpinCorrDevice).
At these time points the weighted mean of the retained fraction is $\nMDevLevel\pm\nMDevLevelSE$ on scans 1 to 4 and $\nMModLevel\pm\nMModLevelSE$ in the model.
Projected on the noiseless circuit's signal, scans 1 to 4 retain \nMLevelRatio{} of the noise-model FID's signal, on these time points and on all time points alike; the ratio of the two weighted means, \nMLevelRatioMeans, is another estimator of the same level.

The comparison tests were fixed for these time points before the model was computed at the other time points.
The model was compared with the device on these time points only, with the calibration data read before scan~1 used for scans 1 to 4, and its values at all time points are in Sec.~\ref{supp:noise:alltimes}.

What the model leaves out tends to be alike at neighboring time points: after the fitted multiple of the model is removed from the device's retained fraction, the remainders at time points one step apart correlate at \nMNbrCorr{} for the total fluorine signal, \nMNbrCorrTwo{} for the second fluorine and \nMNbrCorrOne{} for the first; \nMNbrShuf{}, \nMNbrShufTwo{} and \nMNbrShufOne{} of \nMNbrShufN{} random shuffles of the remainders over the time points reach these values.

\subsection{Retained fractions of the three circuits of scan~5}
\label{app:noise:baselines}

The three circuits of scan~5 (Sec.~\ref{sec:device:session}) were simulated under the model on the calibration data read before scan~1 and, with the model built in the same way, on the calibration data of the day of scan~5.
Table~\ref{tab:noise:baselines} gives their retained fractions at the five time points $k=\nREarlyK$, defined as for the device (Appendix~\ref{app:protocol:errors}).
The model's uncertainties are standard deviations from its finite number of noise trajectories: \nMTraj{} per circuit, and \nMTrajFew{} for the one-step Trotter circuit and the three-step circuit on the first set of calibration data.
They cover the sampling of trajectories only.
The device's uncertainties are bootstrap standard deviations over shots and do not include changes of the device between jobs or scans; for the strong-coupling circuit the spread between scans 1 to 4 exceeds them (Appendix~\ref{app:protocol:errors}).
A repeat of the one-step Trotter circuit and the three-step circuit on the first set with \nMTraj{} trajectories gives the retained fractions $\nMKeptARepeat\pm\nMKeptARepeatSE$ and $\nMKeptBRepeat\pm\nMKeptBRepeatSE$, against $\nMKeptA\pm\nMKeptASE$ and $\nMKeptB\pm\nMKeptBSE$ in the table.
On both sets the model gives the strong-coupling circuit and the three-step circuit retained fractions above the measured values, and gives the three-step circuit the larger retained fraction of the two.
For the one-step Trotter circuit, model and measurement differ by less than two standard deviations of their difference.
In the model and on the device the three-step circuit retains more than the strong-coupling circuit at $k=1$ and 2 and less at $k=11$ to 13; without the first time point the differences of the last row of Table~\ref{tab:noise:baselines} become negative as point values, beyond two standard deviations only for the model on the calibration data of the day of scan~5.

\begin{table*}[tb]
\caption{Retained fractions at the five time points $k=\nREarlyK$ of the three circuits of scan~5 (Sec.~\ref{sec:device:session}): noise model on two sets of calibration data, and device. Uncertainties: model, standard deviations from the finite number of noise trajectories; device, bootstrap standard deviations over shots; those of the differences combine the uncertainties of the two circuits as independent.}
\label{tab:noise:baselines}
\begin{ruledtabular}
\begin{tabular}{lccc}
 & Model, calibration data read before scan~1 & Model, calibration data of the day of scan~5 & Device, scan~5 \\
\colrule
Strong-coupling circuit & $\nMKeptR\pm\nMKeptRSE$ & $\nMKeptRLater\pm\nMKeptRLaterSE$ & $\nSKeptRepeat\pm\nSKeptRepeatSE$ \\
One-step Trotter circuit & $\nMKeptA\pm\nMKeptASE$ & $\nMKeptALater\pm\nMKeptALaterSE$ & $\nSKeptBOne\pm\nSKeptBOneSE$ \\
Three-step circuit & $\nMKeptB\pm\nMKeptBSE$ & $\nMKeptBLater\pm\nMKeptBLaterSE$ & $\nSKeptBTwo\pm\nSKeptBTwoSE$ \\
Three-step minus strong-coupling & $\nMKeptDiff\pm\nMKeptDiffSE$ & $\nMKeptDiffLater\pm\nMKeptDiffLaterSE$ & $\nSKeptDiff\pm\nSKeptDiffSE$ \\
\end{tabular}
\end{ruledtabular}
\end{table*}

\subsection{Error sources and single errors}
\label{app:noise:sources}
\label{supp:noise:off}

The model was also used to look for a dominant error source or circuit location (a gate, or a delay of a qubit between two of its consecutive gates); it names none.
The criteria of these runs were fixed before their runs and after the device data.
Most time points of the runs with error sources switched off were chosen for their large share of the device's squared error (next paragraph), so ratios of loss between them are selected values.

On \nMSourcePoints{} time points, the 14 with the largest share of the device's squared error plus $k=1$ and $k=13$, the model was simulated with one error source switched off at a time and with each source alone.
Switching off the CZ errors removes \nMShareCZ{} (\nMShareCZRange) of the part of the loss that one fitted factor common to these \nMSourcePoints{} time points does not remove, the idle errors \nMShareIdle, the one-qubit gate errors \nMShareOne.
The range in parentheses is given by the 5\% and 95\% points of the share over resamples.
The criterion fixed before the run called a source dominant only if the lower end of this range exceeded one half.
It is not met on these time points.
This result depends on single time points.
Without time point $k=1$ the CZ share would be \nMShareCZNoKOne{}, the lower end of its range \nMShareCZNoKOneLow{}, and the criterion would have called the CZ errors dominant.
Without time point $k=35$ the CZ share is \nMShareCZNoKThirtyFive, below one half, and the criterion would not have called them dominant.
Without time point $k=\nMWPointC$ the lower end of the range is \nMShareCZNoKEighteenLow{}, and the criterion would not have called them dominant either.
The criterion stands on the time points as chosen, and no source is named.
In the model, among the first \nMEarlyForty{} time points those with a noiseless signal of at least \nMDropSigCut{} retain \nMDropKeptEarly{} of it up to $k=\nMDropLastEarlyK$ and \nMDropKeptLate{} from $k=\nMWPointC$ on, and time point $k=\nMWPointD$, with a smaller signal, retains \nMDropKeptSixteen{} against \nMDropKeptRoutingLate{} on average at later time points with the same routing; we call this fall the drop of the retained fraction after time point $k=\nMWPointD$.
The drop of the retained fraction after time point $k=\nMWPointD$ follows neither the CZ routing nor the CZ count.

\begin{figure}[tbp]
\includegraphics[width=\columnwidth]{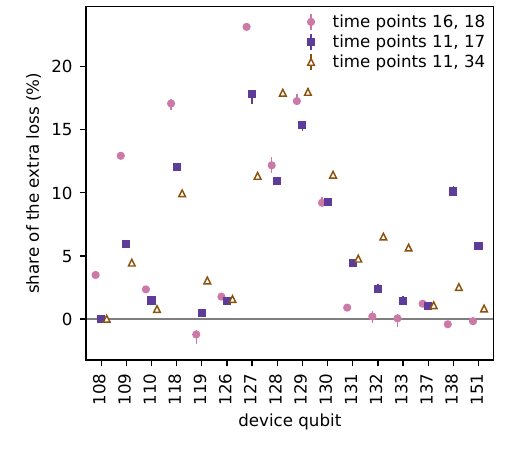}
\caption{Single errors in the noise model: share of the extra loss between the two time points carried by each device qubit, for the three pairs of time points of Sec.~\ref{app:noise:sources}, later minus earlier, so that a negative share means a smaller loss at the later time point, with 5\% and 95\% points over resamples of the start bit strings; no single circuit location (a gate or an idle period) carries the extra loss. The horizontal axis gives the device qubits.
Within each qubit the three series are drawn side by side to keep them apart; the horizontal offset carries no meaning.}
\label{fig:noise:single}
\end{figure}

Every error of the model was inserted alone at each circuit location (two-qubit gates, one-qubit gates, delays) at pairs of time points, and the loss of signal was summed to first order in the error rates.
The loss of a circuit location is the sensitivity of that time point's signal to an error there.
The pairs were time points $k=\nMWPointD$ and $k=\nMWPointC$, $k=\nMWPointA$ and $k=\nMWPointE$, and $k=\nMWPointA$ and $k=\nMWPointB$; within each pair the two circuits have the same sequence of two-qubit gates, so the difference in loss does not come from different two-qubit gates, and the last pair also shares layout and routing, with a large noiseless signal at both.
The criteria fixed before these runs call the loss difference of a pair localized on few qubits if the \numword{\nMLocQubits} qubits with the largest shares carry at least two thirds of it, and localized in part of the circuit if the \numword{\nMLocSlices} of \numword{\nMLocSliceCount} equal slices of the scheduled time with the largest shares carry at least \nMLocSlicePct\% of it.
Each share had to reach its threshold at the lower \nMLocBootPct\% point of a bootstrap over the simulated outcomes of the start measurements, and again when the qubits or slices were chosen on one half of these outcomes and scored on the other.
By these criteria, which count a result only if the pairs agree, no gate and no qubit is named: one of the three pairs is localized in both senses and the other two in neither, and the results for those two change with how a circuit location is assigned to a slice of time.
In all pairs \nMFlip\% of the loss difference between the two time points (the extra loss of Fig.~\ref{fig:noise:single}: the loss at the later time point minus that at the earlier) comes from errors with a Pauli X or Y part, and about half from the two-qubit gates.
No single gate or delay carries more than about \nMPlaceMax\% of that loss difference, no single two-qubit gate more than \nMOneCZ\%, and in the pair with one routing no qubit more than \nMQubitMax\%.
The largest single share is that of one delay; the three consecutive delays of that qubit, separated by one-qubit gates only, together carry \nMIdleStretchLow\% to \nMIdleStretchHigh\% of the loss difference in the first two pairs.
Time points $k=\nMWPointD$ and $k=\nMWPointE$ illustrate the limits of such pairs: their noiseless signals are only \nMSigSixteen{} and \nMSigSeventeen, the signal changes sign between them, and at time point $k=\nMWPointD$ single errors raise the signal on \nMNegSixteen{} of the \nRQubitCount{} qubits.

\subsection{Error weight and the cost of an error}
\label{supp:noise:weight}
The error weight of a circuit is the sum over its circuit locations of the non-identity weight of the location's error channel, about the mean number of Pauli errors per circuit after the start measurements.
Table~\ref{tab:noise:weight} gives it at the time points where it was computed: it is \nMWeight, equal within \nMWeightSpread\%.
The cost of an error, the loss divided by the error weight, ranges from \nMCostMin{} to \nMCostMax{} in the full model at the same time points, a factor of about \nMCostFactor{} at nearly equal error weight.
At these time points the retained fraction therefore follows the cost of an error and not the amount of error.

\begin{table}[tb]
\caption{Error weight of the circuit and cost of an error in the noise model at the time points where the error weight was computed. Cost: the loss of signal divided by the error weight, from the full model.}
\label{tab:noise:weight}
\begin{ruledtabular}
\begin{tabular}{llll}
Time point $k$ & Noiseless signal & Error weight & Cost of an error \\
\colrule
\nMWPointA{} & \raggedright \nMWSigA{} & \nMWWeightA{} & \nMWCostA{} \\
\nMWPointB{} & \raggedright \nMWSigB{} & \nMWWeightB{} & \nMWCostB{} \\
\nMWPointC{} & \raggedright \nMWSigC{} & \nMWWeightC{} & \nMWCostC{} \\
\nMWPointD{} & \nMSigSixteen{} & \nMWWeightD{} & \nMCostMin \\
\nMWPointE{} & \nMSigSeventeen{} & \nMWWeightE{} & \nMCostMax \\
\end{tabular}
\end{ruledtabular}
\end{table}

\subsection{Retained fraction of the model against signal sign, time and gate count}
\label{supp:noise:alltimes}
The model's retained fractions at all time points do not locate the drop of the retained fraction after time point $k=\nMWPointD$ (Sec.~\ref{supp:noise:off}).
\def\praFromTo#1--#2\relax{from $#1$ to $#2$}
A dependence on the sign of the noiseless signal, suggested by the first \nMEarlyForty{} time points, is not found later (difference \nMSignDiff, inside the range \expandafter\praFromTo\nMSignDiffRange\relax); the large-signal time points later in the FID retain \nMLateKept{} and levels near those of the first \nMEarlyForty{} time points recur.
No linear trend with time or with the number of two-qubit gates is resolved.

\section{Noiseless comparison of first-order product formulas}
\label{app:ladder}

The comparison of Sec.~\ref{sec:multistep} runs first-order exact-pair, averaged and Trotter steps (Sec.~\ref{sec:multistep:pair}) on the difluoroheptane at \nTField~T, \nTFieldTwo~T and \nTFieldOne~T, without noise.
This appendix gives the circuits and their budgets (Sec.~\ref{app:ladder:designs}), the scoring by the longest accurate acquisition time (Sec.~\ref{app:ladder:scoring}), the results per field and budget (Sec.~\ref{app:ladder:best}), the comparison of factor orders at small step counts (Sec.~\ref{app:ladder:orders}), the second-order comparison (Sec.~\ref{app:ladder:second}), the caveats at the two lower fields (Sec.~\ref{app:ladder:caveats}), the dependence on the fitted factor with the entries decided near the target (Sec.~\ref{supp:ladder}) and the other molecules screened (Sec.~\ref{app:ladder:molecules}).

\subsection{Product formulas, budgets and variants}
\label{app:ladder:designs}

The three fields were fixed before the runs; at the two lower ones the strong-coupling circuit of Sec.~\ref{sec:onestep:circuit} misses the accuracy target (Sec.~\ref{sec:multistep:lowfield}).
The exact-pair steps, the averaged steps (Appendix~\ref{app:pair:steps}) and the Trotter steps each use one two-qubit factor per coupled pair and step, which takes three two-qubit rotations for each of the \nLPairsHomo{} coupled homonuclear pairs and one for each of the \nLPairsHetero{} fluorine--proton pairs, \nLZZPerStep{} per step before routing.
The budget is counted in two-qubit rotations, $I^zI^z$ rotations up to single-qubit gates, per circuit before routing.
A budget $B$ of two-qubit rotations per circuit therefore fixes $M = \lfloor B/\nLZZPerStep{}\rfloor$: \nLStepsLadder{} steps at \nLBudgetTwoFifty{}, \nLBudgetFiveHundred{}, \nLBudgetThousand{} and \nLBudgetTwoThousand{} rotations.
Second-order steps cost \nLZZPerStepSecond{} rotations per step plus \nLZZPerCircuitSecond{} per circuit, so the same budgets give \nLStepsLadderSecond{} steps.
A longer acquisition time gives narrower lines; with $M$ steps per time point the step $\tau = t_k/M$ grows over the time points of the FID, so a longer acquisition time needs longer steps and crosses the aliasing steps of Sec.~\ref{sec:multistep:pair} (Appendix~\ref{app:pair}).

The exact-pair steps use the same step length at every time point $t_k$, $\tau = t_k/M$.
For Trotter steps we simulate two variants at every field.
The first keeps $M$ steps at every time point.
The second variant, the alias-avoiding Trotter circuits, changes the number of steps at each time point so that the step stays off the aliasing steps of Sec.~\ref{sec:multistep:pair}.
It acts on the active pairs: coupled homonuclear spins with unequal offsets and $|J| \ge \nLActiveJ$~Hz.
A step $\tau$ passes when $|\Delta\nu|\,\tau$ lies at least \nLAliasMargin{} from every positive integer for every active pair.
At $t_k$ the variant takes the largest $M_k$ in $[\lceil M/\sqrt{\nLStepRange}\rceil, M]$ whose step $t_k/M_k$ passes; when none passes it keeps $M$ and marks the point, and $t = 0$ is never moved.
The alias-avoiding Trotter circuits thus never use more than $M$ steps, so they stay within the budget.
Their margin and step range, and the four budgets, were set while the results of an earlier simulation of other exact-pair circuits were known.
At \nTField~T three further Trotter variants were simulated.
The first uses alias-avoiding Trotter circuits with the narrower margin \nLAliasMarginNarrow{} in place of \nLAliasMargin.
The second has no lower end of the step range: at each point it takes the largest $M_k \le M$ whose step passes, and keeps $M$ when none passes.
The third uses alias-avoiding Trotter circuits with another aliasing check of each step: for every active pair $(i,j)$ the interval from $(|\Delta\nu_{ij}| - S_{ij})\tau$ to $(|\Delta\nu_{ij}| + S_{ij})\tau$, with $S_{ij} = \tfrac12\sum_{l \ne i,j}|J_{il} - J_{jl}|$, must lie at least \nLBandMargin{} from every positive integer.

\subsection{Scoring}
\label{app:ladder:scoring}

This comparison asks for the longest acquisition time at which a circuit stays within an accuracy target, not for the error of one whole FID, and it scores each random state against the exact evolution of the same state instead of using $E$; one fitted factor per state and per truncated FID, as in $E$, changes none of its results (\textit{Fitted factor} in Sec.~\ref{app:ladder:best}).
A simulated signal $F$ is scored against a reference $F_{\mathrm{ref}}$ by
\begin{equation}
\begin{split}
\varepsilon &= \frac{\lVert\bm a\odot(F - F_{\mathrm{ref}})\rVert_2}{\lVert\bm a\odot F_{\mathrm{ref}}\rVert_2},\\
a_k &= h_k\,\ee^{-\beta t_k/T}, \quad h_0 = \tfrac12, \quad h_{k\ge1} = 1,
\end{split}
\label{eq:app:ladder:eps}
\end{equation}
the relative $L^2$ error of the apodized signal, with $\odot$ the product point by point and $\Gamma = \beta/(\pi T)$.
The signals $F$ and $F_{\mathrm{ref}}$ are those of one random initial state, the circuit's and the exact evolution's, and $\varepsilon$ is the mean over \numword{\nLStates} such states.
The exact evolution of a single random state differs from the exact trace signal by an error of the same form as $\varepsilon$, the single-state error; the largest single-state error is the largest such value over the states used.
The simulations at lower field of Sec.~\ref{sec:multistep:lowfield} use two further measures.
The first, $\varepsilon_{\mathrm{tr}}$, is Eq.~\eqref{eq:app:ladder:eps} with $F$ the circuit's signal averaged over random initial states and $F_{\mathrm{ref}}$ the exact trace signal, without a fitted factor.
The second, $\bar\varepsilon$, starts from the apodized differences $\bm d_s = \bm a\odot(F_s - F_{\mathrm{ref},s})$ of $N_{\mathrm{st}}$ random initial states $s$, each between the circuit and the exact evolution of the same state, and removes the sampling noise of their mean $\bar{\bm d}$:
\begin{equation}
\bar\varepsilon^{\,2} = \frac{\lVert\bar{\bm d}\rVert_2^2 - \sum_s\lVert\bm d_s - \bar{\bm d}\rVert_2^2/[N_{\mathrm{st}}(N_{\mathrm{st}}-1)]}{\lVert\bm a\odot F_{\mathrm{ref}}\rVert_2^2},
\label{eq:app:ladder:epsbar}
\end{equation}
with $F_{\mathrm{ref}}$ the exact trace signal.

\textit{Target.} Shift every line of the reference by $f\Gamma$, so that $F = F_{\mathrm{ref}}\,\ee^{2\pi\ii f\Gamma t}$.
Then $F - F_{\mathrm{ref}} = F_{\mathrm{ref}}(\ee^{2\pi\ii f\Gamma t} - 1) = 2\pi\ii f\Gamma t\,F_{\mathrm{ref}} + O(f^2)$, and Eq.~\eqref{eq:app:ladder:eps} gives, to first order in $f$,
\begin{equation}
\varepsilon_X(f) = 2\pi f\Gamma\,\langle t^2\rangle_{\bm a}^{1/2}, \qquad \langle t^2\rangle_{\bm a} = \frac{\sum_k|a_kF_{\mathrm{ref}}(t_k)|^2\,t_k^2}{\sum_k|a_kF_{\mathrm{ref}}(t_k)|^2}.
\label{eq:app:ladder:target}
\end{equation}
The accuracy target is $\varepsilon_X(f)$ with $f = \nLTargetFraction{}$, a tenth of a linewidth; $\langle t^2\rangle_{\bm a}$ is computed from the exact thermal trace, so the target depends on no random state.
On the full-length FIDs it is \nTTarget, \nLTargetTwo{} and \nLTargetOne{} at the three fields.
The fraction one tenth was fixed before the simulations of Sec.~\ref{sec:multistep} were made and is not derived from the spectrum.

\textit{Truncated FIDs.} A truncated FID retains the points up to $T' < T$ and is apodized again with $T'$ for $T$ and the same $\beta$; its linewidth is $\Gamma' = \Gamma T/T'$, its error $\varepsilon'$, and its target $\varepsilon_X'$ is Eq.~\eqref{eq:app:ladder:target} with $\langle t^2\rangle_{\bm a}$ computed again on the re-apodized exact trace.
The acquisition times $T'$ of the truncated FIDs lie on the grid
\begin{equation}
T' = T/2^{m/\nLGridDenom{}}, \qquad m = 0, 1, 2, \dots,
\label{eq:app:ladder:grid}
\end{equation}
rounded to a multiple of the dwell time; one unit of $m$ is a grid interval, a factor $2^{1/\nLGridDenom{}}$ in acquisition time.
Before the runs the grid was fixed with quarter-octave steps, every second point of this one; the finer grid was chosen after the results were known, so that acquisition times less than a quarter octave apart are distinguished.
On the quarter-octave grid fixed before the runs the ratio of Sec.~\ref{app:ladder:best} is \nLRatioQuarterMinCell{} to \nLRatioQuarterMaxCell{} (\nLRatioQuarterMin{} to \nLRatioQuarterMax{} rounded).
For one product formula at one budget, the longest accurate acquisition time $T'_{\max}$ is the longest value of $T'$ on the grid at which, and at every shorter grid value, $\varepsilon' \le \varepsilon_X'$.
The gain $\Delta m$ in grid intervals of exact-pair over Trotter steps is $m$ at the Trotter $T'_{\max}$ minus $m$ at the exact-pair $T'_{\max}$; for $\Delta m > 0$ the exact-pair $T'_{\max}$ is longer by the factor $2^{\Delta m/\nLGridDenom{}}$, up to the rounding of the grid.
The acquisition time that resolves a coupling $J$ is the shortest one on the grid with $\Gamma' \le J$.

\subsection{Best simulated Trotter variant per field and budget}
\label{app:ladder:best}

Figure~\ref{fig:ladder} and Table~\ref{tab:ladder} give the longest accurate acquisition times $T'_{\max}$ at \nTField~T, \nTFieldTwo~T and \nTFieldOne~T, at budgets of \nLBudgetTwoFifty{} to \nLBudgetTwoThousand{} two-qubit rotations per circuit.
At every field and budget listed there, the exact-pair steps meet the target over a longer acquisition time than any first-order Trotter circuit simulated within the same budget, by at least \numword{\nLLeadMin} grid intervals.
The exact-pair, averaged and Trotter steps apply the factors in the lexicographic order of Sec.~\ref{app:ladder:orders}; for the exact-pair steps this was checked against the stored signals at \nTField~T.

The first-order averaged steps reach the same $T'_{\max}$ as the exact-pair steps in \numword{\nLAvgEqual} of the \nLAvgCells{} combinations of field and budget, a longer one in \numword{\nLAvgLonger} and a shorter one in \numword{\nLAvgShorter}.
No difference exceeds \numword{\nLAvgDiffGrid} grid interval.
In all but one of the combinations that differ, the error of one of the two circuits lies within \nLNearTargetPct\% of the target at the last acquisition time on the grid that meets the target or at the first that misses it, so a change of the target by \nLNearTargetPct\% would change these counts.
These counts were formed on the grid of Eq.~\eqref{eq:app:ladder:grid}, not on the quarter-octave grid fixed before the runs.

\squeezetable
\begin{table*}[tb]
\caption{Longest accurate acquisition times $T'_{\max}$ of first-order product formulas without noise, at four budgets of two-qubit rotations per circuit and three fields. Exact-pair: exact-pair steps. Averaged: averaged steps (Appendix~\ref{app:pair:steps}). Trotter, alias-avoiding: alias-avoiding Trotter steps (Sec.~\ref{app:ladder:designs}). Trotter, best simulated: Trotter steps, best simulated within the budget, the longest $T'_{\max}$ among the first-order Trotter circuits simulated with at most the budget's rotations, of any variant simulated and any step count up to the budget's. $\Delta m$: $m$ of $T'_{\max}$ in the column Trotter, best simulated minus $m$ of the exact-pair $T'_{\max}$, in grid intervals of the factor $2^{1/\nLGridDenom}$.}
\label{tab:ladder}
\begin{ruledtabular}
\begin{tabular}{llccccc}
$B_0$ & Rotations & Exact-pair & Averaged & Trotter, alias-avoiding & Trotter, best simulated & $\Delta m$ \\
(T) & & (ms) & (ms) & (ms) & (ms) & \\
\colrule
\nTField & \nLBudgetTwoFifty & \nLKeptHighTwoFiftyExact & \nLKeptHighTwoFiftyAvg & \nLKeptHighTwoFiftyTrotPaper & \nLKeptHighTwoFiftyTrotBest\footnotemark[1] & \nLKeptHighTwoFiftyLead \\
 & \nLBudgetFiveHundred & \nLKeptHighFiveHundredExact & \nLKeptHighFiveHundredAvg & \nLKeptHighFiveHundredTrotPaper & \nLKeptHighFiveHundredTrotBest\footnotemark[1] & \nLKeptHighFiveHundredLead \\
 & \nLBudgetThousand & \nLKeptHighThousandExact & \nLKeptHighThousandAvg & \nLKeptHighThousandTrotPaper & \nLKeptHighThousandTrotBest & \nLKeptHighThousandLead \\
 & \nLBudgetTwoThousand & \nLKeptHighTwoThousandExact & \nLKeptHighTwoThousandAvg & \nLKeptHighTwoThousandTrotPaper & \nLKeptHighTwoThousandTrotBest & \nLKeptHighTwoThousandLead \\
\nTFieldTwo & \nLBudgetTwoFifty & \nLKeptTwoTwoFiftyExact & \nLKeptTwoTwoFiftyAvg & \nLKeptTwoTwoFiftyTrotPaper & \nLKeptTwoTwoFiftyTrotBest & \nLKeptTwoTwoFiftyLead \\
 & \nLBudgetFiveHundred & \nLKeptTwoFiveHundredExact & \nLKeptTwoFiveHundredAvg & \nLKeptTwoFiveHundredTrotPaper & \nLKeptTwoFiveHundredTrotBest & \nLKeptTwoFiveHundredLead \\
 & \nLBudgetThousand & \nLKeptTwoThousandExact & \nLKeptTwoThousandAvg & \nLKeptTwoThousandTrotPaper & \nLKeptTwoThousandTrotBest & \nLKeptTwoThousandLead \\
 & \nLBudgetTwoThousand & \nLKeptTwoTwoThousandExact & \nLKeptTwoTwoThousandAvg & \nLKeptTwoTwoThousandTrotPaper & \nLKeptTwoTwoThousandTrotBest\footnotemark[2] & \nLKeptTwoTwoThousandLead \\
\nTFieldOne\footnotemark[3] & \nLBudgetTwoFifty & \nLKeptOneTwoFiftyExact & \nLKeptOneTwoFiftyAvg & \nLKeptOneTwoFiftyTrotPaper & \nLKeptOneTwoFiftyTrotBest & \nLKeptOneTwoFiftyLead \\
 & \nLBudgetFiveHundred & \nLKeptOneFiveHundredExact & \nLKeptOneFiveHundredAvg & \nLKeptOneFiveHundredTrotPaper & \nLKeptOneFiveHundredTrotBest\footnotemark[2] & \nLKeptOneFiveHundredLead \\
 & \nLBudgetThousand & \nLKeptOneThousandExact & \nLKeptOneThousandAvg & \nLKeptOneThousandTrotPaper & \nLKeptOneThousandTrotBest\footnotemark[2] & \nLKeptOneThousandLead \\
 & \nLBudgetTwoThousand & \nLKeptOneTwoThousandExact & \nLKeptOneTwoThousandAvg & \nLKeptOneTwoThousandTrotPaper & \nLKeptOneTwoThousandTrotBest & \nLKeptOneTwoThousandLead \\
\end{tabular}
\end{ruledtabular}
\footnotetext[1]{The longest $T'_{\max}$ here is that of a simulated run with fewer steps than the budget allows and the same step count at every time point: \numword{\nLStepsHighTwoFiftyAny} steps at \nLBudgetTwoFifty{} rotations and \numword{\nLStepsHighFiveHundredAny} steps at \nLBudgetFiveHundred.}
\footnotetext[2]{The best simulated run here keeps the budget's step count at every time point and has a longer $T'_{\max}$ than the alias-avoiding Trotter circuits.}
\footnotetext[3]{At this field the target for the full-length FID is \nLSingleSeed{} times the largest error of a single random state's exact evolution against the exact trace (Sec.~\ref{app:ladder:caveats}).}
\end{table*}

The column ``Trotter, best simulated'' of Table~\ref{tab:ladder} holds, per field and budget, the longest $T'_{\max}$ among the first-order Trotter circuits simulated with at most the budget's rotations: the variants simulated with $M$ steps and the simulated runs with fewer steps.
At \nTField~T, among the variants with $M$ steps, the alias-avoiding Trotter circuits are best or equal to the best at all four budgets; at \nLBudgetTwoFifty{} and \nLBudgetFiveHundred{} rotations runs with fewer steps reach longer $T'_{\max}$ (Table~\ref{tab:ladder}, note a).
A second-order Trotter run of \nLStepsSecondOneT{} steps at \nTFieldOne~T and \nLBudgetFiveHundred{} rotations has a $T'_{\max}$ of \nLKeptOneFiveHundredTrotSecond~ms, longer than that of every first-order Trotter run there; the column holds first-order runs only.
The exact-pair values of $T'_{\max}$ are \nLRatioMinCell{} times longer than the column Trotter, best simulated at \nLRatioMinCellField~T and \nLRatioMinCellBudget{} rotations and \nLRatioMaxCell{} times longer at \nLRatioMaxCellField~T and \nLRatioMaxCellBudget{} rotations, the ends of the range over the table; neither end changes if the second-order run is included.
Against the alias-avoiding Trotter circuits alone the range is \nLRatioPaperDesignMin{} to \nLRatioPaperDesignMax.
The smallest gain $\Delta m$ is \numword{\nLLeadMin} grid intervals in both cases.
The grid of Eq.~\eqref{eq:app:ladder:grid} was refined after the results were known; on the quarter-octave grid fixed before the runs the range is \nLRatioQuarterMinCell{} to \nLRatioQuarterMaxCell{} (Sec.~\ref{app:ladder:scoring}).

Several entries of Table~\ref{tab:ladder} were decided close to the target.
Over the three fields, for \nLNearTarget{} of the \nLNearTargetOf{} runs simulated with the same step count at every time point, and for \nLNearMoved{} of the \nLNearMovedOf{} runs of the alias-avoiding Trotter circuits, the ratio of error to target at the last acquisition time on the grid that meets the target or the first that misses it lies within \nLNearTargetPct\% of 1, so a change of the target or of $\varepsilon$ by that much could move $T'_{\max}$ by one grid interval.
With the target \nLNearTargetPct\% lower or higher the range is \nLRatioTargetLowMin{} to \nLRatioTargetLowMax{} or \nLRatioTargetHighMin{} to \nLRatioTargetHighMax, and in \numword{\nLRatioTargetCellsMoved} combinations of field and budget the ratio changes, each time because one $T'_{\max}$ moves by one grid interval.
Section~\ref{supp:ladder} lists the entries decided near the target.

All of these ratios hold without noise, first order against first order unless stated, and at budgets of \nLBudgetCZMin{} to \nLBudgetCZMax{} routed CZ gates for the exact-pair circuits, \numword{\nLStepsExact} to \numword{\nLStepsMax} steps per time point.
At \nLBudgetTwoFifty{} rotations the exact-pair circuits have \numword{\nLStepsExact} steps per time point, the step count of the baseline of three exact-pair steps in the grouped palindromic order (Sec.~\ref{app:ladder:orders}) that ran on the device (Sec.~\ref{sec:device:session}); the larger budgets lie beyond the gate counts of every circuit run on the device at \nTField~T, and the experiment on the device compares the two product formulas at none of these budgets (Secs.~\ref{sec:multistep:order} and~\ref{sec:device:session}).
These routed counts are those of the circuits at \nTField~T at the last time point, routed on a third set of \nRQubitCount{} qubits of the device; the circuits at the fields of this appendix have the same gates with other angles.
On the second set of Appendix~\ref{app:circuit:compile}, three exact-pair steps in lexicographic order take \nNPlainThreeCodeCZ{} CZ gates (Table~\ref{tab:errors:all}), within the strong-coupling circuit's largest count on that set.
At \nTField~T, Sec.~\ref{sec:multistep:kept} compares the strong-coupling circuit, which meets the target over the full acquisition time, with the exact-pair steps.
The two errors differ in their definition: that of the strong-coupling circuit is the error of its signal averaged over \nLFieldStates{} random initial states, and that of this appendix is the mean of the errors of \numword{\nLStates} initial states (Sec.~\ref{app:ladder:scoring}).

\textit{Fitted factor.} The error $E$ of Sec.~\ref{sec:system} removes one complex factor before it compares signals.
To test whether this changes the comparison, we fitted one complex factor per random state and per truncated FID to the reference of the same state, in two conventions: on the points after the first, with the first point kept, as in $E$, and on all points, the first included with weight $a_0^2$.
The target was left unchanged.
In both conventions no $T'_{\max}$ changes in any of the \nLCells{} combinations of field, budget and kind of circuit, for six kinds of circuit (exact-pair, averaged and alias-avoiding Trotter steps, each at first and second order); in the convention on all points the fitted factor has a modulus between \nLFitAbsMin{} and \nLFitAbsMax{} over all scored runs at their $T'_{\max}$.

\textit{Coupling-resolving acquisition time.} At \nTField~T the acquisition time that resolves the smallest fluorine--proton coupling, \nTJFHmin~Hz, is \nLRecordJ~ms, the acquisition time on the grid with $m = \nLRecordJm{}$.
Exact-pair steps meet the target at every acquisition time up to it from \numword{\nLStepsExact} steps (\nLZZExact{} rotations) on.
The best simulated Trotter variant for this, alias-avoiding Trotter circuits with the narrower margin (Sec.~\ref{app:ladder:designs}), does so from \numword{\nLStepsTrotBest} steps (\nLZZTrotBest{} rotations), a ratio of \nLRotRatio.
The alias-avoiding Trotter circuits first meet it at \nLStepsWindowFirst{} steps and meet it at every computed step count from \nLStepsWindowAll{} on; at \nLStepsWindowFail{} steps, the largest step count computed below \nLStepsWindowAll, they miss it.
We give these counts in rotations before routing: the routed counts of the Trotter rows are exact-pair circuits standing in for them, and the alias-avoiding Trotter circuits run fewer steps at some time points.
The routed count of the \numword{\nLStepsExact} exact-pair steps is \nLBudgetCZMin{} CZ gates.

\subsection{Order of the factors and small step counts}
\label{app:ladder:orders}

In the order of the circuit of Appendix~\ref{app:onestep-proof}, with the block of each step before the fluorine--proton layer, the pair factors of every step after the first can enter the signal; in the palindromic orders below only products of the factors of two consecutive steps can (Appendix~\ref{app:onestep-proof}), and in every order below except the split order the pair factors of the first step stand at the start of the circuit and drop out of the trace signal.

Four orders of exact-pair circuits without the gates of the strong-coupling circuit were computed: the lexicographic order (homonuclear pair factors in lexicographic order of the spin indices, then the fluorine--proton rotations, the same in every step), the palindromic order (every second step reversed), the grouped palindromic order (pairs also sorted by kind) and the split order (half of the fluorine--proton rotations on each side of the pair factors).
With the factors in these orders, \nNStoredPlain{} exact-pair circuits were computed with up to eight steps: the lexicographic order with one to eight steps, the palindromic and the grouped palindromic order with two to eight steps each, and the split order with one to four steps.
At three and four steps per time point the order of the factors within a step moves the error more than the choice of product formula does.
In these orders $E$ on eight random initial states is \nNPlainThreeCode, \nNPlainThreePal, \nNPlainThreeBest{} and \nNPlainThreeSplit{} at three steps and \nNPlainFourCode, \nNPlainFourPal, \nNPlainFourPalg{} and \nNPlainFourSplit{} at four.
Trotter steps, computed in lexicographic order only, give \nNTrotThree{} and \nNTrotFour{} on three random initial states.
On the same three states and in the same order, Trotter steps exceed exact-pair steps by \nNFormulaDiffThree{} at three steps and \nNFormulaDiffFour{} at four; on the eight states above, the four orders of exact-pair steps spread over \nNOrderSpreadThree{} and \nNOrderSpreadFour.
In both palindromic orders only the pair factors of steps 2 and 3, acting as one product, can enter the signal of the four-step circuit, as of the three-step one (Appendix~\ref{app:onestep-proof}).
In the three-step circuits in lexicographic and in grouped palindromic order the pair factors of the first step are one third of all their pair factors.

At each step count the best of these orders was picked with the exact answer at hand.
Up to eight steps, no exact-pair or Trotter circuit computed in any of these orders has $E$ below \nNPlainLowest{} (\numword{\nNPlainLowestSteps} steps, lexicographic order); at four steps the split order gives \nNPlainFourSplit.
The eight-step circuit that reaches \nNPlainLowest{} has \nNBestStoredCZ{} CZ gates routed on the second qubit set.
No device comparison of the two product formulas at a small fixed step count is claimed for this reason.

\subsection{Second order}
\label{app:ladder:second}

The comparison is not uniform at second order: exact-pair steps against alias-avoiding Trotter steps, the gains $\Delta m$ at \nLBudgetTwoFifty{}, \nLBudgetFiveHundred{}, \nLBudgetThousand{} and \nLBudgetTwoThousand{} rotations are \nLLeadSecondHigh{} grid intervals at \nTField~T, \nLLeadSecondTwo{} at \nTFieldTwo~T and \nLLeadSecondOne{} at \nTFieldOne~T.
At \nLBudgetTwoFifty{} rotations each product formula runs one second-order step and both reach the same $T'_{\max}$, so the gain $\Delta m$ there is \nLSecondOrderLead.

\subsection{Caveats at \nTFieldTwo{} and \nTFieldOne~T}
\label{app:ladder:caveats}

The acquisition is the same at the three fields.
At \nTFieldTwo~T the target for the full-length FID is \nLSingleSeedTwo{} times the largest single-state error, and at \nTFieldOne~T only \nLSingleSeed{} times. Since $\varepsilon$ compares a circuit with the exact evolution of the same states, and at \nTFieldOne~T that evolution departs from the trace by up to about the target, results at or near the full-length FID are there at the resolution of $\varepsilon$.
At \nTFieldTwo{} and \nTFieldOne~T the comparison contains only two Trotter variants; the routed counts quoted are those of the \nTField~T circuits, which have the same gates with other angles.

\subsection{Dependence on the fitted factor and entries near the target}
\label{supp:ladder}

In both conventions of Sec.~\ref{app:ladder:best} the one simulated run outside the budgets whose $T'_{\max}$ changes, by one grid interval, is that of first-order exact-pair steps with \nLFitMovedSteps{} steps at \nTField~T.

Among the entries of Table~\ref{tab:ladder}, each of the four columns of acquisition times has entries decided within \nLNearTargetPct\% of the target.
For exact-pair steps the entries are \nTField~T at \nLBudgetThousand{} and \nLBudgetTwoThousand{} rotations and \nTFieldTwo~T at \nLBudgetTwoFifty.
For averaged steps they are \nTField~T at \nLBudgetTwoFifty{} and \nLBudgetTwoThousand{} and \nTFieldOne~T at \nLBudgetFiveHundred.
For the alias-avoiding Trotter circuits they are \nTFieldTwo~T at \nLBudgetThousand{} and \nLBudgetTwoThousand{} and \nTFieldOne~T at \nLBudgetFiveHundred{} and \nLBudgetThousand.
For the column Trotter, best simulated they are \nTField~T at \nLBudgetThousand{} and \nLBudgetTwoThousand{}, \nTFieldTwo~T at \nLBudgetThousand{} and \nTFieldOne~T at \nLBudgetFiveHundred; at the first two of these, more than one variant reaches the same $T'_{\max}$ and one of them, the alias-avoiding Trotter circuits with the narrower margin, lies within \nLNearTargetPct\% of the target.
At \nTField~T and \nLBudgetTwoFifty{} rotations a simulated variant with three steps, which has a shorter $T'_{\max}$ than this entry's, fails within \nLNearTargetPct\% of the target at the next acquisition time on the grid.

\subsection{Other molecules}
\label{app:ladder:molecules}

The comparison uses the difluoroheptane alone; the molecules below were screened as candidates for a second comparison.
Menthol at \nTField~T meets the target at all acquisition times with its weak-coupling spectrum, and at \nTFieldTwo~T it splits into problems of ten spins.
Two phosphorus compounds we screened, a diphosphane and a phosphorus cluster, have no proton--proton couplings, so every proton is exactly a conserved-$z$ proton down to fields far below those of NMR magnets.
Strychnine, sucrose, a naphthopyranone, ethylbenzene and rotenone, with the parameters of the SPINACH examples~\cite{Hogben2011Spinach}, each fall apart into independent parts, the largest with \nLPartsMin{} to \nLPartsMax{} spins.
Camphor stays in one piece only when couplings down to \nLCamphorJ~Hz are kept, and its parameters are computed, not measured.
The $^{19}$F spectra of the 2,3-difluorobutanes reduce to a four-spin core within the target at all three fields.

\section{One step per time point at lower field}
\label{app:lowfield}

This appendix gives the noiseless field scan of Sec.~\ref{sec:multistep:lowfield} in full (Sec.~\ref{app:lowfield:noiseless}) and the device scans at lower field (Sec.~\ref{app:lowfield:device}).

\subsection{Noiseless field scan}
\label{app:lowfield:noiseless}

The simulations at lower field use the gate list of the strong-coupling circuit fixed at \nTField~T, each gate evaluated with the offsets of the lower field and the couplings unchanged; the methyl-coupled variant has its gate list built at each field.
Each circuit's signal, a mean over \nLFieldStates{} random initial states, is scored against the exact trace signal by $\varepsilon_{\mathrm{tr}}$, the relative $L^2$ error of the apodized signal without a fitted factor (Appendix~\ref{app:ladder}), on the FID truncated at every acquisition time $T' = T/2^{m/\nLGridDenom}$ of the grid and apodized again, with the target recomputed for each truncation (Sec.~\ref{sec:multistep:kept}, which instead averages the errors of single states against their own exact evolution).
For the strong-coupling circuit the full-length FID gives the largest ratio of error to target at every field quoted below.
The finite number of states raises each error, the sampling uncertainty of the mean entering in quadrature at \nLNoiseFloorMin{} to \nLNoiseFloorMax{} times the target; with it removed, the ratios at \nTFieldCrossHigh~T and \nTFieldCrossLow~T become \nLDebiasedCrossHigh{} and \nLDebiasedCrossLow{} (bootstrap standard deviation over states \nLDebiasedSD), so neither changes side of the target.

The circuit's error is \nLCircRatioHigh{} times the target at \nTField~T, \nLCircRatioFour{} at \nTFieldFour~T, \nLCircRatioTwo{} at \nTFieldTwo~T and \nLCircRatioOne{} at \nTFieldOne~T; at the two boundary fields it is \nLCircRatioCrossHigh{} and \nLCircRatioCrossLow{} times.
The error of the conserved-$z$ circuit of Sec.~\ref{sec:onestep:circuit} is \nLRedRatioCrossHigh{} and \nLRedRatioCrossLow{} times the target at these two fields (the computed fields are those of Table~\ref{tab:fieldladder}).
With half the linewidth of $\varepsilon_{\mathrm{tr}}$, the target is missed already at \nTFieldFour~T; at \nTFieldTwo~T, with the linewidth unchanged, shorter truncated FIDs meet it.

We compare the circuit with a model in which the two CHF protons and the six methyl protons are conserved-$z$ protons and only the three strongly coupled proton pairs and the two fluorines keep their flip-flops.
The exact signal of this model errs by \nLLabelRatioHigh, \nLLabelRatioFour, \nLLabelRatioTwo{} and \nLLabelRatioOne{} times the target at \nTField, \nTFieldFour, \nTFieldTwo{} and \nTFieldOne~T, and the circuit's distance from it is \nLCircVsModelHigh, \nLCircVsModelFour, \nLCircVsModelTwo{} and \nLCircVsModelOne{} times the target at the same fields: at \nTFieldTwo~T and below the circuit's error is close to the model's, at \nTFieldFour~T the two are comparable, and at \nTField~T the error is the circuit's own.
With the methyl groups as dynamic spins and the CHF protons still conserved-$z$ protons, the model's exact signal errs by \nLDynRatioTwo{} times the target at \nTFieldTwo~T and \nLDynRatioOne{} at \nTFieldOne~T; with each methyl group entering through its total spin, and the total $z$ of every group of spins joined by flip-flops fixed, its largest symmetry block has \nLDynBlockMax{} states.
The coupling ratios of the methyl protons to the outer CH$_2$ protons at these fields are given in Sec.~\ref{sec:multistep:lowfield}.

In the same construction, following the methyl groups means one gate per ethyl group, an outer CH$_2$ pair with its methyl group, conditioned on the $z$ states of its fluorine and its CHF proton.
Standard synthesis of this seven-qubit gate with Qiskit \nLadQiskitVersion~\cite{JavadiAbhari2024Qiskit}, with all pairs of qubits connected, CZ as the two-qubit gate and the methyl qubits first changed to their total-spin basis, gives, before routing, \nLadEthylGateCZOld{} CZ gates per ethyl group at \nTFieldOneQuarter~T at each of the four time points routed below: \nLadEthylBasisCZ{} for the two changes of basis, which depend on neither field nor time, and \nLEthylCoreCZ{} for the gate in the total-spin basis.
This synthesis is the cheapest of the exact constructions we built.
With Qiskit \nQiskitVersion{} the gate in the total-spin basis takes the same \nLEthylCoreCZ{} CZ gates at \nTFieldOneQuarter~T for $t=$ \nLEthylTimeShort{}, \nLEthylGateTime{} and \nLEthylTimeLong{}~s and at \nTFieldOne~T for $t = \nLEthylGateTime$~s, and the change of basis back one CZ gate more, \nLEthylGateCZ{} per ethyl group in all.
A circuit with this gate for each ethyl group, which we call the ethyl-gate circuit, was built and simulated without noise: it meets the target at every computed field from \nTFieldCrossLow~T down to \nTFieldOne~T and misses it at \nLadFieldMiss~T; routed on the device qubits at four time points at \nTFieldOneQuarter~T, with the gate synthesized as above, it takes \nLadEthylCZMin{} to \nLadEthylCZMax{} CZ gates (Table~\ref{tab:fieldladder}).
The strong-coupling circuits that ran on the device have \nRCZMin{} to \nRCZMax{} CZ gates each, for the whole circuit after routing.

Table~\ref{tab:fieldladder} also holds the methyl-coupled variant of Sec.~\ref{sec:multistep:lowfield}.
Each of its effective pair gates is the evolution of an outer CH$_2$ pair conditioned on the $z$ states of its fluorine, its CHF proton and its three methyl protons: for each methyl $z$ state the pair evolves under the block of that state in the Hamiltonian of the pair and its methyl group, which is brought exactly into blocks of fixed methyl $z$ components, less the parts named in the next sentence.
Its effective pair gates leave out the $I^zI^z$ part of the couplings to the methyl group: equal for the two protons of the pair, it commutes with every gate of the circuit and leaves the $^{19}$F signal unchanged; with that part and the offsets of the methyl protons added, the gate's energy levels are exactly those of the pair coupled to its methyl group (by exact block diagonalization, to all orders in these couplings), but its eigenstates keep the methyl $z$ components fixed, so the mixing of methyl states by these couplings is left out.
In the methyl-coupled variant the two CHF protons and the six methyl protons keep their $z$ components, so its signal is a sum over symmetry blocks of at most \nLadMethylBlockMax{} states.
For the ethyl-gate circuit the blocks have at most \nLDynBlockMax{} states; this count takes each methyl group in its total-spin basis, in which the full problem has blocks of up to \nTBlockMax{} states.
So the signal of either circuit is computed classically at a lower cost than that of the full problem.
We applied the exclusion of Sec.~\ref{sec:multistep:lowfield} to the gates of a circuit, without looking at its signal.
The strong-coupling circuit has no spin with a conserved $z$ component and was kept, although its signal is within \nNLabelMax{} of that of the conserved-$z$ circuit of Sec.~\ref{sec:onestep:circuit}.

\begin{table*}[tb]
\caption{One-step circuits at lower field, without noise: the two circuits that meet the target at lower field than the strong-coupling circuit have more two-qubit gates, and both keep the $z$ components of some protons. Each row is a one-step circuit of Sec.~\ref{sec:multistep:lowfield}; the error is $\varepsilon_{\mathrm{tr}}$ of Sec.~\ref{app:lowfield:noiseless}, the mean signal of \nLFieldStates{} random initial states against the exact trace signal without a fitted factor, given in parentheses as a multiple of the accuracy target of the field. Meets the target at: the lowest computed field down to which the circuit meets the target at every computed field; first miss at: the next computed field. Conserved-$z$ protons: protons whose $z$ component the circuit conserves. CZ: two-qubit gates per circuit after routing, range over the circuits. Computed fields: first row \nTField, \nTFieldNine{} and \nTFieldSeven~T, \nTFieldFour{} to \nTFieldTwo~T in steps of a factor $2^{1/8}$, and \nTFieldOne, \nTFieldHalf{} and \nTFieldQuarter~T; second row \nTFieldCrossLow, \nTFieldTwoSix{}, \nTFieldTwo, \nTFieldOneHalf{} and \nTFieldOneQuarter~T; third row \nTFieldCrossLow, \nTFieldOneHalf, \nTFieldOneQuarter, \nTFieldOne, \nLadFieldMiss{} and \nLadFieldLow~T.}
\label{tab:fieldladder}
\begin{ruledtabular}
\begin{tabular}{p{0.30\textwidth}p{0.11\textwidth}p{0.15\textwidth}p{0.13\textwidth}p{0.15\textwidth}}
\raggedright One-step circuit & \raggedright Conserved-$z$ protons & \raggedright Meets the target at (T) & \raggedright First miss at (T) & \raggedright CZ gates per circuit \tabularnewline
\colrule
\raggedright strong-coupling circuit (\nNGates{} gates) & \raggedright 0\footnotemark[3] & \raggedright \nTFieldCrossHigh{} (\nLCircRatioCrossHigh) & \raggedright \nTFieldCrossLow{} (\nLCircRatioCrossLow) & \raggedright \nRCZMin--\nRCZMax\footnotemark[1] \tabularnewline
\raggedright methyl-coupled variant & \raggedright \nLadMethylZ & \raggedright \nTFieldOneHalf{} (\nLadMethylRatioOneHalf) & \raggedright \nTFieldOneQuarter{} (\nLadMethylRatioOneQuarter) & \raggedright \nLowCZMethylMin--\nLowCZMethylMax\footnotemark[1] \tabularnewline
\raggedright exact gate for each ethyl group & \raggedright \nLadEthylZ & \raggedright \nTFieldOne{} (\nLadEthylRatioOne) & \raggedright \nLadFieldMiss{} (\nLadEthylRatioMiss) & \raggedright \nLadEthylCZMin--\nLadEthylCZMax\footnotemark[2] \tabularnewline
\end{tabular}
\end{ruledtabular}
\footnotetext[1]{As compiled for the device on the qubits of Table~\ref{tab:device}: first row at \nTField, \nLowFieldHigh{} and \nLowFieldLow~T, second row at \nLowFieldLow~T.}
\footnotetext[2]{Routed on the same qubits (mapped to the qubit connections of the device, with swaps) at four time points at \nTFieldOneQuarter~T, without the further steps that compiled the circuits that ran (native gates, decoupling pulses, start measurements).}
\footnotetext[3]{0 in the circuit; \numword{\nNLabelProtons} in the conserved-$z$ circuit, the circuit without its weak flip-flop and methyl gates, whose removal changes the noiseless signal by at most \nNLabelMax{} at \nTField~T (Sec.~\ref{sec:onestep:circuit}).}
\end{table*}

At \nTFieldQuarter~T the exact signal of the model with the CHF and methyl protons as conserved-$z$ protons errs by \nLLabelRatioQuarter{} times the target, and exact-pair steps without the gates of the strong-coupling circuit meet the target from \nLLowFieldSteps{} steps per time point on among the step counts computed (\nLLowFieldRatioSteps{} times the target at \nLLowFieldSteps{} steps; with \nLLowFieldStepsBelow{} steps, \nLLowFieldRatioBelow{} times).
This simulation scored \nLLowFieldStates{} random initial states by $\bar\varepsilon$ (Appendix~\ref{app:ladder}), not by $\varepsilon_{\mathrm{tr}}$: the mean of their differences from the exact evolution of the same states, with the sampling noise of that mean removed.
By an estimate of the routed count, \nLLowFieldSteps{} such steps take about \nLLowFieldFactor{} times the \nRCZMax{} CZ gates of the largest strong-coupling circuit that ran on the device.

\subsection{Device scans at lower field}\label{app:lowfield:device}
This section holds the checks made after the pre-specified analysis of the device scans at \nLowFieldHigh~T and \nLowFieldLow~T (Sec.~\ref{sec:device:lowfield}), the synthetic scans they use, and the line and splitting tests; the settings of the pre-specified analysis, fixed before the first job was sent, are in Appendix~\ref{app:protocol:lowfield}.
The scans, the fitted factor and the reference spectra are described in Sec.~\ref{sec:device:lowfield}.

The device errors are in Sec.~\ref{sec:device:lowfield}, Table~\ref{tab:lowfield} and Table~\ref{tab:errors:lowfield}; without noise the methyl-coupled variant, which conserves the $z$ components of \numword{\nLadMethylZ} protons, has the lower error at \nLowFieldLow~T, \nLowNoiselessMethyl{} against \nLowNoiselessLow, and the strong-coupling circuit has \nLowNoiselessHigh{} at \nLowFieldHigh~T.
The variant lacks the \nNWeakGates{} weak flip-flop gates and the \nNMethylGates{} methyl gates of the strong-coupling circuit (Sec.~\ref{sec:multistep:lowfield}).

The synthetic scans of the pre-specified analysis are each circuit's noiseless signal times one constant retained fraction plus shot noise of the same shots.
They were made at the retained fractions estimated before the run (\nLowKeptEstHigh{} and \nLowKeptEstLow{} for the strong-coupling circuit at \nLowFieldHigh~T and \nLowFieldLow~T, \nLowKeptEstMethyl{} for the variant) and at those measured.
Of \nLowSynthScans{} synthetic scans at each set of retained fractions, the outcome of the pre-specified comparison of Sec.~\ref{sec:device:lowfield}, the strong-coupling circuit closer, occurred in \nLowSynthCloserPre{} at the retained fractions estimated before the run (\nLowSynthUnresolvedPre{} unresolved) and in \nLowSynthCloserMeas{} at the measured ones (\nLowSynthUnresolvedMeas{} unresolved), the variant closer in none.
At the estimated fractions the comparison was not expected to read the variant as closer, although its noiseless signal is the more accurate.

Checks made after the pre-specified analysis reject the model of the synthetic scans for all three device signals, so the shot-noise counts above are a statement about that model only.
At the retained fractions measured at the five time points, \nLowSynthScans{} synthetic scans give a mean $E$ of \nLowSynthErrLow{} (standard deviation \nLowSynthErrLowSD) for the strong-coupling circuit at \nLowFieldLow~T and \nLowSynthErrMethyl{} (\nLowSynthErrMethylSD) for the variant at \nLowFieldLow~T, against the measured \nLowErrLow{} and \nLowErrMethyl, and in \nLowSynthScansHigh{} synthetic scans \nLowSynthErrHigh{} (\nLowSynthErrHighSD) for the strong-coupling circuit at \nLowFieldHigh~T, against the measured \nLowErrHigh; the model gives a mean $D$ of \nLowSynthDiffAbs{} (standard deviation \nLowSynthDiffSD) against the measured \nLowDiffAbs.
The lower retained fraction of the variant alone can therefore produce the outcome $D>\nSThreshold\,s$ of Sec.~\ref{sec:device:lowfield}, but in that model not the size of the measured $D$.
The weighted sum of squared residuals of each device signal from its noiseless signal times one fitted complex factor is \nLowResidHigh, \nLowResidLow{} and \nLowResidMethyl{} times its value expected from the per-point standard deviations, for the strong-coupling circuit at \nLowFieldHigh~T, the strong-coupling circuit at \nLowFieldLow~T and the variant at \nLowFieldLow~T in this order.
At the five time points the variant retained \nLowKeptSpinZeroMethyl{} of the noiseless signal on one fluorine and \nLowKeptSpinOneMethyl{} on the other; the two fluorines are read on different qubits.
Without noise the two fluorines carry nearly equal halves of its signal.
The strong-coupling circuit retained \nLowKeptSpinZeroLow{} and \nLowKeptSpinOneLow{} at \nLowFieldLow~T and \nLowKeptSpinZeroHigh{} and \nLowKeptSpinOneHigh{} at \nLowFieldHigh~T, with the same fluorine first in each case.
Without noise the fluorine with retained fraction \nLowKeptSpinZeroMethyl{} carries between \nLowSpinShareMin{} and \nLowSpinShareMax{} of the circuit's signal at these points and the other the rest (mean of \nLowSpinStates{} random initial states, the circuit as built before compilation), and with each fluorine's own noiseless signal as reference the two retained fractions are unchanged at three digits; the difference is therefore not in the noiseless circuit.

The pre-specified line and splitting tests of Sec.~\ref{sec:system:measure} were applied at each field to the lines and outer-peak doublets selected from the exact spectrum of that field (Appendix~\ref{app:protocol:lowfield}).
The line test counts \nLowLinesHigh{} of \nLowLinesHighOf{} lines for the strong-coupling circuit at \nLowFieldHigh~T, and \nLowLinesLow{} and \nLowLinesMethyl{} of \nLowLinesLowOf{} for it and for the variant at \nLowFieldLow~T.
Synthetic scans give the mean counts \nLowLinesNullHighExact, \nLowLinesNullLowExact{} and \nLowLinesNullMethylExact{} without signal and \nLowLinesSynthHigh{} (range \nLowLinesSynthHighMin{} to \nLowLinesSynthHighMax), \nLowLinesSynthLow{} and \nLowLinesSynthMethyl{} at the estimated retained fractions, and the device counts at \nLowFieldHigh~T and of the variant lie below the means at the estimated retained fractions.
At \nLowFieldLow~T the exact spectrum has no outer-peak doublet by the criterion for doublets of Appendix~\ref{app:protocol:lowfield}; at \nLowFieldHigh~T each outer peak is a doublet.
In the spectrum computed to first order in the proton--proton couplings, setting the fluorine--fluorine coupling to zero leaves one maximum at each end, so to that order the doublets come from the fluorine--fluorine coupling.
For the peaks at $-\nLowDoubletLeftAbs$~Hz and \nLowDoubletRight~Hz both maxima are present in the device spectrum and in all \nLowDoubletResamples{} redrawn FIDs of the splitting test [Fig.~\ref{fig:lowfield}(d), (e)]; synthetic scans give this in \nLowDoubletSynthLeft{} and \nLowDoubletSynthRight{} of \nLowSynthScans{} at the estimated retained fraction and in \nLowDoubletNullLeft{} and \nLowDoubletNullRight{} without signal.
The false-call rates of these tests were estimated from the synthetic scans of the analysis at \nTField~T only (Appendix~\ref{app:protocol:rules}), so these counts and doublets are not reported as detected lines or resolved splittings.
The \nLowLinesLowOf{} lines at \nLowFieldLow~T are not the \nRLinesTotal{} lines at \nTField~T, and line counts of different circuits or fields are not compared.

\end{document}